\pdfoutput=1
\documentclass[12pt,a4paper,twoside,openright]{report}  

\usepackage{erasmus}

\thesistitle{Application of the FLIPEC, free-boundary, 2D equilibrium code to the interpretation of tokamak discharges with plasma flows and anisotropy}
\studentname{Sergio García Herreros}
\thesisdate{June 8, 2024}

\singlesupervisor{Luis Raúl Sánchez\\Universidad Carlos III de Madrid}

\begin{document}

\maketitle

\cleardoublepage 
\markboth{}{} 

\chapter*{Abstract}

The calculation of MHD equilibrium configurations for tokamak plasmas is routinely performed for these fusion devices. Such calculations are usually performed under the assumption of negligible plasma flows and isotropic pressure. Nevertheless, plasma flows have been reported in various tokamaks, originating from external (NBI heating, biasing, etc.) or internal  sources (transport barriers, intrinsic rotation). On the other hand, equilibrium reconstructions have shown that pressure anisotropy can be present during heating processes using sources like NBI or ICRH. My research focuses on these two phenomena.

First, making use of the free-boundary code, FLIPEC, I present a study of the impact of toroidal flows on the plasma equilibrium for the KSTAR tokamak. Toroidal flows cause a decrease in plasma current and volume, as well as an outward displacement of the plasma and the X-point. Active control of the plasma current prevents volume loss and the vertical displacement of the X-point. A simple model for the toroidal force balance has been devised and checked, predicting the outward displacement based on the toroidal sonic Mach number $M_t^{c_s}$. Different rotation profiles have been studied, especially to investigate the rotation reversal observed in KSTAR and other tokamaks.

Then, work to expand FLIPEC's capabilities has been started. Theoretical progress has been made to reach a curvilinear form of the Grad-Shafranov-Bernoulli system of equations with anisotropic pressure. This new system has been adapted for FLIPEC and its implementation has commenced to allow for future anisotropy studies.

\textbf{Keywords}: ideal MHD, plasma flows, anisotropy, Grad-Shafranov equation, free boundary.

\textbf{Glossary:}

\begin{itemize}
    \item ITER: International Thermonuclear Experimental Reactor.
    \item DEMO: DEMOnstration power plant.
    \item MHD: MagnetoHydroDynamics.    
    \item NBI: Beutral Beam Injection.
    \item TCV: Tokamak à Configuration Variable.
    \item ECRH: Electron Cyclotron Resonance Heating.
    \item ICRH: Ion Cyclotron Resonance Heating. 
    \item KSTAR: Korean Superconducting Tokamak Advanced Research.
    \item FLIPEC: Free fLow Iterative Plasma Equilibrium Code.
    \item G.S.B. system: Grad-Shafranov-Bernoulli system.
\end{itemize}

\cleardoublepage 
\markboth{Contents}{}
\tableofcontents

\cleardoublepage 
\chapter{Introduction}
\begin{footnotesize}

\section{Background and motivation for the project}

Climate change and the global energy crisis require new forms of energy. Renewable energies like solar or wind power are a good alternative, but they are weather-dependent and need other forms of energy to securely satisfy the energy demand \cite{Freidberg}. In this context, nuclear fusion offers an alternative. In general, nuclear energy is more efficient than other forms of energy, since it takes advantage of Einstein's famous relation $E=mc^2$, to turn small mass defects in nuclear reactions into large amounts of energy. Put into context, the energy that can be generated fusing 2.5 grams of Deuterium (D) and Tritium (T) (isotopes of hydrogen) is equivalent to burning 143 barrels of oil or 28 tons of coal. Furthermore, nuclear reactions have the advantage of not releasing any green-house gases, so they do not contribute to global warming and climate change \cite{Freidberg}. 

\begin{multicols}{2}

There are two types of nuclear reactions: fission and fusion. Fission consists in splitting a heavy nucleus like Uranium into smaller nuclei to release energy. Fusion is the contrary, joining two small nuclei into a single more-stable one to release energy. The binding energy of an atom is what characterizes which type of reaction will take place. As shown in figure \ref{fig:intro1}, nuclear reactions always go towards maximizing the binding energy. Hence, heavy nuclei move towards the left with fission reactions, while light nuclei move towards the right with fusion reactions.

Nuclear fission relies on chain-reactions and leaves radioactive residues \cite{Freidberg}. The first implies that fission reactions grow exponentially and need to be carefully controlled to avoid accidents. The second indicates that radioactive waste needs long-term storage and can be harmful for human beings and other organisms. Furthermore, the fuel is limited on Earth, making fission a non-renewable source of energy \cite{Freidberg}.

\columnbreak

\begin{figure} [H]
    \centering
    \includegraphics[width=0.50\textwidth]{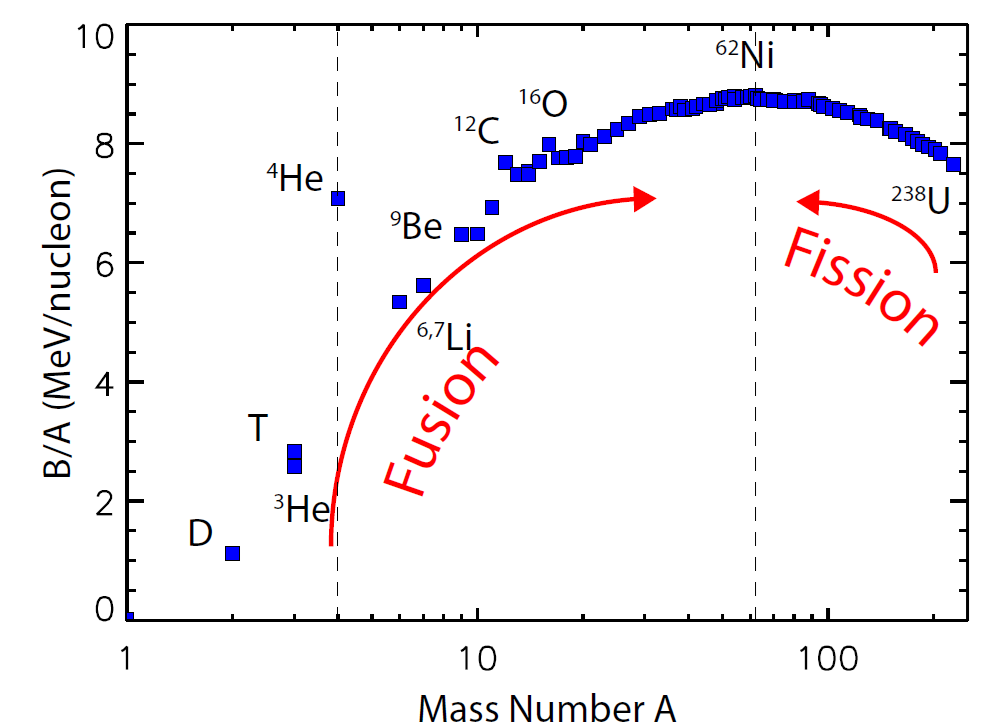}
    \caption{Binding energies for different nuclei. Borrowed from \cite{IPP}.}
    \label{fig:intro1}
\end{figure}

\end{multicols}

On the other hand, fusion generates light nuclei which are not radioactive. It does not rely on chain-reactions and is thus safer. Lastly, its fuel is considered to be virtually unlimited on Earth, thus making it a renewable source of energy \cite{Freidberg}. Then, the question is: why is nuclear fusion not widely extended as an energy source?

The answer requires a scientific and a technical explanation. Firstly, fusion reactions are not easy to accomplish. Two positively charged nuclei need to come close enough to overcome the repulsive Coulomb barrier in order for fusion to happen. For this, one needs to provide the nuclei with enough energy, but even then, there is only a certain probability that the reaction will happen. As shown in figure \ref{fig:intro2}, this probability is given by the reaction cross section. The choice of the reaction for a fusion device aims to achieve the highest possible cross section at the lowest possible center of mass energy. The clear winner from figure \ref{fig:intro2} is the D-T reaction.

\begin{multicols}{2}

\begin{figure} [H]
    \centering
    \includegraphics[width=0.48
    \textwidth]{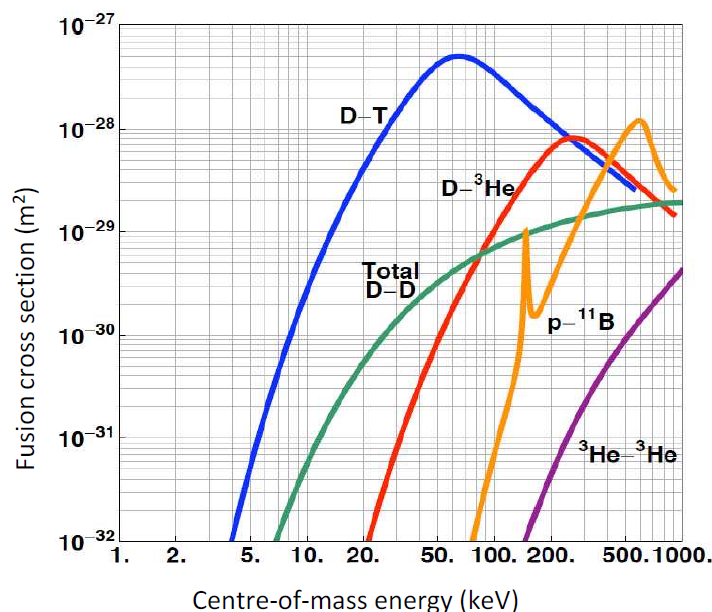}
    \caption{Fusion reaction cross sections. Borrowed from \cite{IPP}.}
    \label{fig:intro2}
\end{figure}

\columnbreak

The D-T reaction produces 17.56 MeV of energy that are distributed between the products as:

\begin{equation}
    ^2_1D+^3_1T \rightarrow ^4_2He (3.5\; \text{MeV}) + ^1_0 n (14.1 \;\text{MeV}).
\end{equation}

The maximum cross section is found at 100 keV, but thanks to tunneling effect, fusion reactions can be expected at 10 keV \cite{Wesson}. Taking this as a thermal energy, 10 keV is equivalent to a temperature of around 10 million Kelvins \cite{Chen}. At these temperatures, any substance will have reached the fourth state of matter: plasma. A common definition for this state is: \textit{a plasma is a quasineutral gas of charged and neutral particles which exhibits collective behaviour} \cite{Chen}.

\end{multicols}

A hot plasma (like the thermonuclear ones) is considered to be fully ionized. This means that the electrons are no longer tied to the nuclei, which makes plasma susceptible to electromagnetic forces. Plasmas are generally studied within kinetic or fluid theories. Particularly, this work will focus on the fluid theory of magnetohydrodynamics or MHD.

Since the objective is to achieve a net energy gain, the rate of the nuclear reactions needs to be high enough. For this, Lawson's criterion is generally used \cite{Lawson}. This criterion states that the triple product between the temperature, the number density $n$ and the confinement time $\tau$ needs to be higher than a certain value:

\begin{equation}
    nT\tau_E \geq \frac{12 k_B}{E_{reaction}}\frac{T^2}{\langle \sigma v \rangle}.
\end{equation}

Otherwise known as the ignition condition, it depends on the energy of the reaction $E_{reaction}$, the temperature and the velocity-averaged cross section $\langle \sigma v \rangle$. The temperature is set by the reaction cross-section. The density needs to be as high as possible without surpassing Greenwald's limit \cite{Freidberg} and the confinement time also needs to be as high as possible. The idea is that, even if the fusion reaction does not occur at first, if the particles are confined in space long enough, they will eventually fuse. For D-T reactions, Lawson's criterion has a minimum (and is therefore easier to achieve) at $T=15 keV$, which is around 150 million °C, ten times hotter than the Sun \cite{Wesson, Lawson}. 

\begin{figure} [H]
    \centering
    \includegraphics[width=\textwidth]{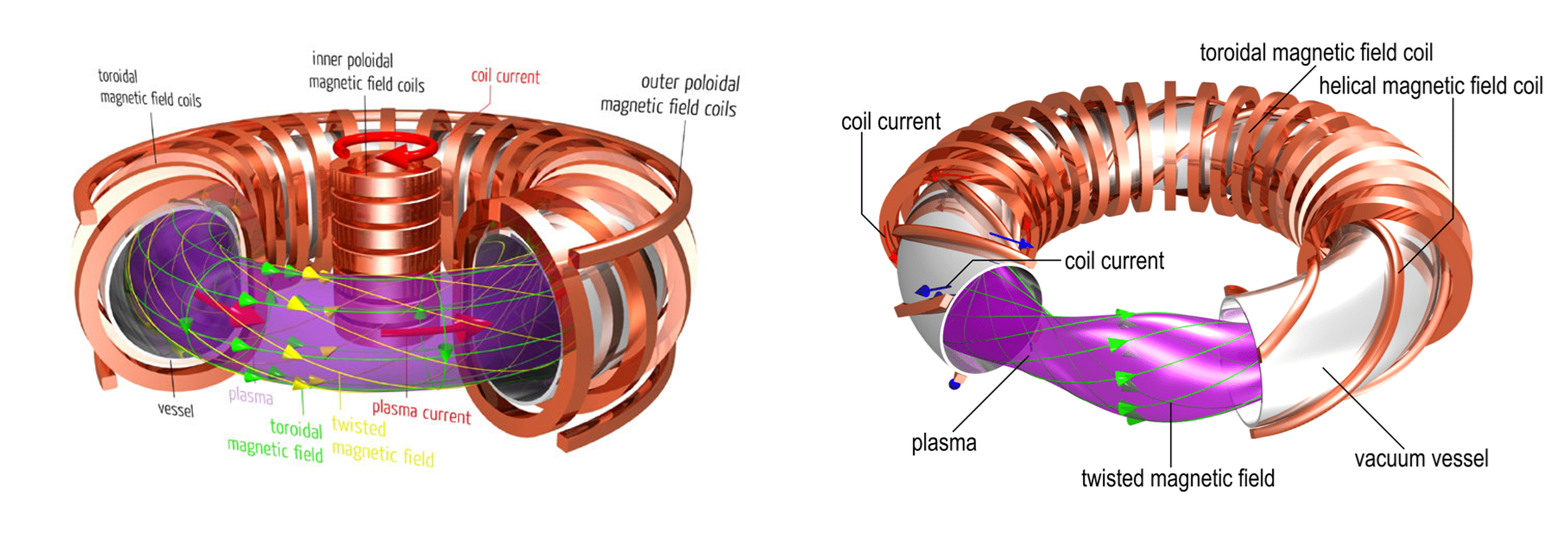}
    \caption{\footnotesize{Comparison between a tokamak (left) and a stellarator (right). Extracted from \cite{phdthesis} and \cite{phdthesis2}.}}
    \label{fig:intro3}
\end{figure}

On the technical front, one way to confine a plasma is by using magnetic fields. Certain magnetic field topologies can effectively confine the charged particles in a plasma in order to achieve nuclear reactions. The two most widely spread concepts are the tokamak and the stellarator as seen in \ref{fig:intro3}. In order to prevent end losses, a toroidal shape is chosen for the magnetic field lines. But in order to confine the particles, the lines also need to be hellically twisted, adding what is known as a poloidal component to the magnetic field. In tokamaks, this is achieved by driving a current inside the plasma using the transformer effect \cite{Freidberg}. Stellarators achieve field line bending thanks to shaped coils instead and do not need to drive a plasma current \cite{Freidberg}. This work will be focused completely on tokamaks.

Tokamaks present many technical difficulties, and much research is carried on different tokamaks worldwide with the objective of making nuclear fusion a reliable source of clean and renewable energy. Particularly, the ITER (International Thermonuclear Experimental Reactor) project in the south of France aims to be the last experimental tokamak, after which other projects like DEMO will start producing and putting energy into the grid \cite{Freidberg}. 

In this context, the calculation of MHD equilibria plays an important role in plasma control and diagnostic interpretation. The study of these equilibria is often performed under the assumption of negligible plasma flows. However, significant plasma flows can be established in a number of experimental situations such as neutral beam heating (NBI), external biasing or the development of transport barriers \cite{flows, Torija1, Torija2}. Even without external torque sources like NBI, toroidal rotation can be induced in what is known as 'intrinsic rotation' \cite{kstar1}. This is expected to be important in future devices where, due to their larger size, the external torque sources will not be sufficient to induce large flows. As first reported in TCV \cite{TCV}, this intrinsic rotation can lead to a rotation reversal. This implies that the rotation of the plasma core changes direction with respect to the edge of the plasma.

Another common assumption in the calculation of MHD equilibria is that pressure is isotropic. This is generally true, but pressure anisotropy can arise during heating scenarios when using NBI or electron and ion resonance heating (ECRH and ICRH) \cite{Hole2}. This usually refers to a difference in the pressure parallel ($p_\parallel$) and perpendicular ($p_\perp$) to the magnetic field. As fusion devices become larger, so do their heating systems, thus there is a growing interest in studying the effect of pressure anisotropy on fusion plasmas \cite{Hole2, Zwingmann}.

\section{Objectives and approach}

This work has the double objective of studying the impact of plasma flows and pressure anisotropy on MHD equilibria. This is a theoretical and computational project, so the study will be carried out with numerical codes aided by theory and experimental observations.

Regarding the study of plasma flows, a specific tokamak has been chosen: KSTAR. The Korean tokamak has reported the presence of strong toroidal flows and rotation reversal \cite{kstar1,kstar2}. Hence, it provides the perfect real-life example to study, since any obtained results can be compared with experimental results. Thanks to a collaboration between KSTAR, ITER and Universidad Carlos III we have access to experimental results and information from KSTAR which will be used throughout the project.

In order to carry out this research, a numerical code was developed in Universidad Carlos III, FLIPEC, which is capable of calculating MHD equilibria with plasma flows \cite{Torija1}. There were existing codes already capable of this like FLOW for example \cite{FLOW}. However, they always work in fixed boundary, which means that the plasma shape and position within the tokamak are prescribed and cannot change. On the contrary, FLIPEC is a free-boundary code, which allows for novel analysis of the movement of the plasma and the evolution of its boundary \cite{Torija1}. This code does not require many computational resources and can be run in a laptop.

Additionally, as an extension of the Master Thesis, it was decided to study pressure anisotropy. FLIPEC does not account for this effect, so the first task was to carry out a theoretical study on pen and paper in order to modify the equilibrium equations to include this anisotropy. Thereafter, the modified equations need to be carefully implemented on FLIPEC in order to study the effect of pressure anisotropy.

The Master Thesis will be structured in the following way. First, a theoretical framework will be presented with all the relevant information needed to understand the project. Secondly, chapter 3 will be dedicated to the study of plasma flows on the KSTAR tokamak. Then, chapter 4 deals with the theoretical work related to pressure anisotropy and its implementation on FLIPEC. Lastly, chapter 5 will show the conclusions of the study and discuss future work.

\end{footnotesize}

\cleardoublepage 
\chapter{Theoretical framework}
\begin{footnotesize}
\section{The MHD equations}
This work lies within the framework of magnetohydrodynamics, or MHD for short. This theory studies the behaviour of electrically conducting fluids, usually focused on plasmas. More specifically, the subject is magnetized fusion plasmas, which are generally considered to be fully ionized and have high values of density and temperature for the plasma state. 

Single-fluid MHD is a fluid theory, in other words, it is derived averaging over the distribution function $f(v)$ coming from a kinetic theory. Thus, it does not capture single-particle motion but considers the bulk motion of the plasma instead. It is called 'single-fluid' because a fully ionized plasma has two species: ions and electrons. Nevertheless, this theory considers a linear combination of the quantities from both species to reduce the plasma to a single fluid \cite{Chen}. For a hydrogen plasma ($Z=1$), the density, velocity and current density are given by:

\begin{equation*}
    \rho \equiv n_i m_i + n_e m_e \; \; , \; \; \vec{v}\equiv \frac{1}{\rho} (n_i m_i \vec{v}_i + n_e m_e \vec{v}_e) \; \; \text{and} \; \;  \vec{J}\equiv e (n_i \vec{v}_i - n_e \vec{v}_e),
\end{equation*}

where $m_i$ and $m_e$ are the ion and electron masses, respectively. Considering the plasma approximation ($n\approx n_i \approx n_e$) \cite{Chen}, they can be further simplified to

\begin{equation}
    \rho \approx n (m_i+m_e)
    \label{density}
\end{equation}

\begin{equation}
    \vec{v} \approx \frac{m_i \vec{v}_i+m_e \vec{v}_e}{m_i+m_e}
    \label{velocity}
\end{equation}

\begin{equation}
     \vec{J} \approx ne(\vec{v}_i - \vec{v}_e).
     \label{currentdensity}
\end{equation}

Note crucially that, due to the large difference between the proton and electron masses, the plasma current is mainly given by the electron motion while the plasma velocity is mainly given by the ions which carry most of the inertia. This means that, macroscopically, a plasma can have a current and still be approximately at rest.

In this single-fluid framework, the MHD equations are the following \cite{Freidberg}:

\begin{multicols}{2}

\begin{equation}
    \text{Continuity:    } \frac{\partial \rho}{\partial t}+\nabla \cdot (\rho \vec{v})=0
    \label{continuity}
\end{equation}

\begin{equation}
    \text{Momentum:    } \rho\frac{D\vec{v}}{Dt}=\vec{J}\times \vec{B} -\nabla p
    \label{momentum}
\end{equation}

\columnbreak

\begin{equation}
    \text{Ohm's law:    } \vec{E}+\vec{v}\times \vec{B}=0
    \label{ohm}
\end{equation}

\begin{equation}
    \text{Ampere's law:    } \mu_0 \vec{J}=\nabla \times \vec{B}
    \label{ampere}
\end{equation}

\begin{equation}
    \text{B-divergence:    } \nabla \cdot \vec{B}=0.
    \label{divergence}
\end{equation}

\end{multicols}

Here, $\vec{B}$ is the magnetic field, $p$ is the pressure and $\vec{E}$ is the electric field. The convective derivative is denoted by $D/Dt=\partial/\partial t + \vec{v}\cdot \nabla$. In general, Ohm's law should include a resistive term on the right-hand side $\eta \vec{J}$. However, the resistivity $\eta$ in plasmas is known to decrease with temperature as $\eta \propto T^{-3/2}$ \cite{Freidberg}. Since the plasmas considered in this work are hot, the ideal MHD framework is adopted, thus neglecting the role of resistivity.

The MHD system of equations requires one further equation for closure. Here, two different closure possibilities will be presented: single adiabatic and double adiabatic closure.

\begin{itemize}
    \item \textbf{Adiabatic closure}
\end{itemize}

By considering the third moment of the distribution function, one can obtain the energy equation for MHD \cite{Freidberg}:

\begin{equation*}
    \frac{3}{2}n \left(\frac{\partial}{\partial t}+ \vec{v}\cdot \nabla\right)T+p\nabla \cdot \vec{v} + \nabla \cdot \vec{q} =0.
\end{equation*}

Considering the adiabatic case $\vec{q}=0$, and rearranging by using the continuity equation, one reaches

\begin{equation*}
     \frac{\partial }{\partial t}\left(\frac{p}{\rho^\gamma}\right)+ \vec{v}\cdot \nabla \left(\frac{p}{\rho^\gamma}\right)=0
\end{equation*}

with $\gamma$ the heat capacity ratio or adiabatic index $\gamma=5/3$. Often times in literature, the quantity $p/\rho^\gamma$ is referred to as the entropy $S$ \cite{Torija1}, and the closure equation is called the entropy equation:

\begin{equation}
    \text{Entropy:    } \frac{D S}{Dt}=\frac{\partial S}{\partial t}+ \vec{v}\cdot \nabla S=0.
    \label{entropy}
\end{equation}
 
\begin{itemize}
    \item \textbf{Double adiabatic closure or C.G.L. closure}
\end{itemize}

The double adiabatic closure is also known as the C.G.L. closure due to its authors (Chew, Goldberger and Low) \cite{Chew}. This closure also considers the adiabatic case ($\vec{q}=0$) but it considers a more general case where the pressure is not an isotropic scalar but rather a tensor. In particular, it is assumed that, since the magnetic field establishes a preferred direction in space, the pressure will be different in the parallel and perpendicular directions to the magnetic field. The pressure tensor $\textbf{P}$ is given by \cite{Chew}

\begin{equation*}
    \textbf{P}=p_{\parallel} \vec{b}  \vec{b} + p_{\perp}(\textbf{Id}-\vec{b}  \vec{b}),
\end{equation*}

where $\vec{b}$ is a unit vector in the direction of the magnetic field. The tensor can be diagonalized into a base where its components are

\begin{equation*}
    \textbf{P}_{ij}=
    \begin{pmatrix}
    p_{\perp} & 0 & 0\\
    0 & p_{\perp} & 0\\
    0 & 0 & p_{\parallel}
    \end{pmatrix}.
\end{equation*}

Nevertheless, the magnetic field lines are curved in general, hence, it is not convenient to search for the base where $\textbf{P}$ is diagonal. Instead, one can rewrite the tensor as

\begin{equation}
    \textbf{P}=p_{\perp}\textbf{Id}+\frac{p_{\parallel}-p_{\perp}}{B^2}\vec{B}\vec{B}=p_{\perp}\textbf{Id}+\sigma \vec{B} \vec{B}
    \label{pressuretensor}
\end{equation}

where $\sigma$ measures the difference between parallel and perpendicular pressure, in other words, it is a measure of the pressure anisotropy. Introducing this pressure tensor will modify the momentum equation, but it will be treated in chapter 4. 

Comparing with the adiabatic closure, since the pressure is no longer a scalar, equation \ref{entropy} no longer applies. In substitution, two invariants can be found in order to give closure to the MHD equations.

From the conservation of the first adiabatic invariant, the magnetic moment $\mu$, it follows that the quantity  $S_1=p_\perp/\rho B$ is globally conserved leading to \cite{Chew}

\begin{equation}
    \frac{D S_1}{D t}=\frac{D}{Dt} \left(\frac{p_\perp}{\rho B}\right)=0.
    \label{s1}
\end{equation}

Then, from the conservation of the second adiabatic invariant, the longitudinal invariant, it follows that the quantity $S_2=p_\parallel B^2/\rho^3$ is also globally conserved \cite{Chew}

\begin{equation}
    \frac{D S_2}{D t}=\frac{D}{Dt} \left(\frac{p_\parallel B^2}{\rho^3}\right)=0.
    \label{s2}
\end{equation}

Therefore, in the double adiabatic closure, there are two invariants with their respective equations that help achieve closure of the MHD equations.

\section{Grad-Shafranov equation}

\begin{multicols}{2}

\begin{figure} [H]
    \centering
    \includegraphics[width=0.48\textwidth]{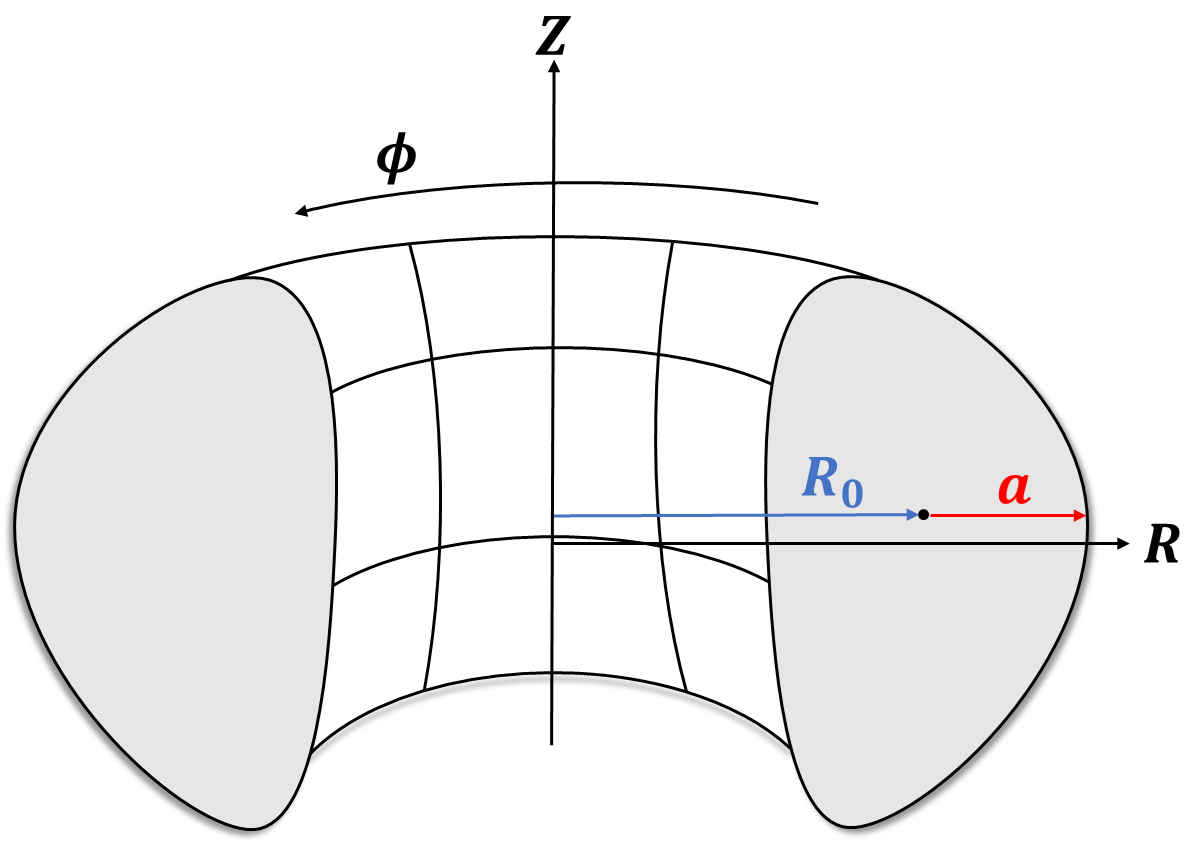}
    \caption{Poloidal cross section in a tokamak. The major and minor radii are shown in blue and red, respectively.}
    \label{fig:1}
\end{figure}

\columnbreak

Tokamaks as fusion devices present a simplicity advantage against stellarators since they are axisymmetric. This means that one can reduce a 3D problem to a 2D problem by only considering a poloidal cross section of the tokamak, like the one shaded in grey in figure \ref{fig:1}.

This work will be focused on equilibrium situations and not on the time evolution of the plasma. Furthermore, it is always easier to work with scalar rather than vector quantities like the ones in the MHD equations. In this section, the axisymmetry will be exploited to recast the equilibrium MHD equations into a single differential equation expressing the force balance in the plasma: the Grad-Shafranov equation \cite{Shafranov}.

The cylindrical coordinate system $(R,\phi,Z)$ is adopted. The radial, toroidal and vertical directions are defined as displayed in figure \ref{fig:1}.
 
\end{multicols}

From the MHD system, only the momentum equation \ref{momentum}, Ampere's law \ref{ampere} and the B-divergence condition \ref{divergence} are required. Mathematically, the equilibrium condition implies that all \textbf{time derivatives are to be neglected} $(\partial_t=0)$ and the same goes for the \textbf{toroidal derivatives} $(\partial_\phi=0)$ thanks to the axisymmetry condition. Furthermore, a stationary plasma is assumed $(\vec{v}=0)$ which leads to the following momentum equation

\begin{equation}
    \vec{J}\times\vec{B} = \nabla p
    \label{momentum1}
\end{equation}

which shows that the pressure gradient is balanced thanks to the Lorentz force. The force balance will be further explored in section 3.4. Now, the strategy is to separate the magnetic field into its poloidal and toroidal contributions: $\vec{B}=\vec{B}_p+B_\phi \vec{u}_\phi$ \cite{Hameiri}. The poloidal magnetic field $\vec{B_p}$ can be expressed in terms of the stream function $\psi=\psi(R,Z)$, which is closely related to the poloidal magnetic flux $\psi_p=\psi_p(R,Z)$. If one defines a washer-like surface like the one in figure \ref{fig:flux}, which is fixed on $Z=0$ and extends from $R_1$ to $R_2$, then the poloidal magnetic flux is defined as \cite{Freidberg2} 

\begin{equation*}
    \psi_p= \int_{0}^{2\pi} \, d\phi \int_{R_1}^{R_2} R B_Z(R,0) \, dR = 2\pi \psi
\end{equation*}

where $R_1$ is centered on the magnetic axis, so both $\psi_p$ and $\psi$ are 0 at the core of the plasma. From this equation, the stream function $\psi$ is simply proportional to the poloidal magnetic flux $\psi_p$. Note that this is a scalar quantity that will become the protagonist of the equations.

\begin{multicols}{2}

The usual definition of $\psi$ is meant to automatically satisfy the zero-divergence condition on $\vec{B}$:

\begin{equation*}
    \frac{\partial \psi}{\partial Z}=-R B_R   \; \; ; \; \; \frac{\partial \psi}{\partial R}= R B_Z.
\end{equation*}

Then, the magnetic field can be rewritten as

\begin{equation}
    \vec{B}=\nabla \psi \times \nabla \phi +B_\phi \vec{u}_\phi=\nabla \psi \times \nabla \phi + F \nabla \phi
    \label{magneticfield}
\end{equation}

where the function $F=RB_\phi$ was defined. The poloidal field is thus given by $\vec{B}_p=\nabla \psi \times \nabla \phi$. Note crucially that, due to how the $\nabla$ operator works in cylindrical coordinates, one can always write $\nabla \phi=\vec{u}_\phi/R$ for the unit vector in the toroidal direction.

\columnbreak

\begin{figure} [H]
    \centering
    \includegraphics[width=0.43\textwidth]{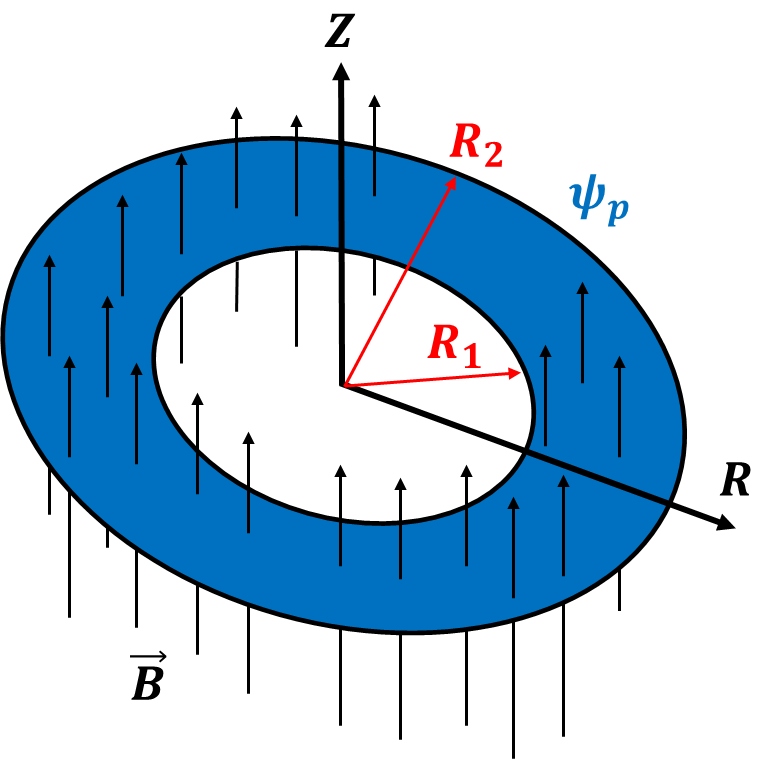}
    \caption{Poloidal magnetic flux $\psi_p$.}
    \label{fig:flux}
\end{figure}

\end{multicols}

The current density $\vec{J}$ is expanded using Ampere's law as 

\begin{equation}
    \vec{J}= \frac{1}{\mu_0}\nabla \times \vec{B}=\frac{1}{\mu_0} \left(-\frac{\partial B_\phi}{\partial Z}, \; \frac{\partial B_R}{\partial Z}-\frac{\partial B_Z}{\partial R}, \; \frac{1}{R}\frac{\partial}{\partial R}(RB_\phi)\right).
    \label{J}
\end{equation}

At this point, the general procedure to obtain the Grad-Shafranov equation consists in taking three projections of the momentum equation \ref{momentum1} over the toroidal direction given by $\nabla \phi$, the magnetic field direction given by $\vec{B}$ and the poloidal direction given by $\nabla \psi$ \cite{Hameiri}.

For the \textbf{first projection}, the toroidal component of the momentum equation is considered:

\begin{equation*}
    \nabla \phi \cdot (\vec{J}\times\vec{B} = \nabla p) \; \; , \; \; J_ZB_R - J_R B_Z = \frac{1}{R}\frac{\partial p}{\partial \phi}=0.
\end{equation*}

The right-hand side goes to zero thanks to axisymmetry (the toroidal component of all gradients will be 0). Then, the left-hand side can be rewritten using the previous expressions for $\vec{B}$ and $\vec{J}$ as

\begin{equation*}
    \frac{1}{\mu_0}\frac{\partial \psi}{\partial R} \frac{\partial B_\phi}{\partial Z}  - \frac{1}{\mu_0}\frac{1}{R}\frac{\partial \psi}{\partial Z} \frac{\partial}{\partial R}(R B_\phi)=\frac{1}{\mu_0}\frac{1}{R}\frac{\partial \psi}{\partial R} \frac{\partial F}{\partial Z}  - \frac{1}{\mu_0}\frac{1}{R}\frac{\partial \psi}{\partial Z} \frac{\partial F}{\partial R}=\frac{1}{\mu_0}\left(\nabla \psi \times \nabla F \right) \cdot \nabla \phi=0
\end{equation*}

where the function $F=RB_\phi$ was defined. This last condition implies that the gradient of $\psi$ and $F$ are parallel. This indicates that $F$ is what is known as a flux function $F=F(\psi)$.

The \textbf{second projection} over $\vec{B}$ simply yields

\begin{equation*}
     \vec{B} \cdot (\vec{J}\times\vec{B} = \nabla p) \; \; , \; \; 0=\vec{B} \cdot \nabla p
\end{equation*}

which, after expanding the magnetic field, leads to 

\begin{equation*}
    (\nabla \psi \times \nabla \phi) \cdot \nabla p + F \cancel{\nabla \phi \cdot \nabla p}=0 \; \; , \; \; (\nabla \psi \times \nabla \phi) \cdot \nabla p = 0.
\end{equation*}

Finally, using the circular shift property of the triple product \ref{circularshift}  from the appendix one reaches

\begin{equation*}
    (\nabla \psi \times \nabla p) \cdot \nabla \phi =0.
\end{equation*}

Thus, the pressure is another flux function $p=p(\psi)$.

Lastly, the \textbf{third projection} over the poloidal direction first requires a modification of the $\vec{J}\times \vec{B}$ term. The toroidal component of the current $J_\phi$, can be written in terms of $\psi$ as

\begin{equation}
    J_\phi=  \frac{1}{\mu_0 R} \left(-\frac{\partial^2 \psi}{\partial Z^2}-R\frac{\partial}{\partial R} (\frac{1}{R}\frac{\partial \psi}{\partial R}) \right)=- \frac{R}{\mu_0} \nabla \cdot \left(\frac{\nabla \psi}{R^2}\right)
    \label{Jphi}
\end{equation}

which ultimately yields the following result for \ref{J}

\begin{equation*}
    \vec{J}=-\frac{R^2}{\mu_0} \nabla \cdot \left(\frac{\nabla \psi}{R^2}\right) \nabla \phi +\frac{1}{\mu_0} \nabla F \times \nabla \phi.
    \label{current}
\end{equation*}

The Lorentz force can be expanded as

\begin{equation*}
    \vec{J}\times \vec{B}=\frac{1}{\mu_0} (R^2 \nabla \cdot \left(\frac{\nabla \psi}{R^2}\right) \nabla \phi + \nabla F \times \nabla \phi)\times (\nabla \psi \times \nabla \phi + F\nabla \phi)=
\end{equation*}

\begin{equation*}
\begin{aligned}
    =\frac{1}{\mu_0} \left(-R^2 \nabla \cdot \left(\frac{\nabla \psi}{R^2}\right) \right. \cancelto{\frac{\nabla \psi}{R^2}}{(\nabla \phi \times (\nabla \psi \times \nabla \phi))} + \cancelto{(\nabla F \cdot (\nabla \psi \times \nabla \phi))\nabla \phi}{(\nabla F \times \nabla \phi)\times (\nabla \psi \times \nabla \phi)} \\
    \left.+F\cancelto{-\frac{\nabla F}{R^2}}{(\nabla F \times \nabla \phi)\times \nabla \phi}  \right)
\end{aligned}
\end{equation*}

where the triple and quadruple vector products were worked out according to the expressions 
\ref{cuadruple}, \ref{tripleproduct1} and  \ref{tripleproduct2} in the appendix. The Lorentz force finally yields

\begin{equation}
    \vec{J}\times \vec{B}=\frac{1}{\mu_0} \left(- \nabla \cdot \left(\frac{\nabla \psi}{R^2}\right) \nabla \psi - \frac{\nabla F^2}{2R^2} + (\nabla F \cdot (\nabla \psi \times \nabla \phi))\nabla \phi\right).
    \label{JcrossB}
\end{equation}

Performing the projection over $\nabla \psi$ now leads to 

\begin{equation*}
    \nabla \psi \cdot (\vec{J} \times \vec{B} = \nabla p),
\end{equation*}

\begin{equation*}
    -\frac{1}{\mu_0} \nabla \cdot \left(\frac{\nabla \psi}{R^2}\right) |\nabla \psi|^2 -\frac{\nabla F^2}{2\mu_0 R^2}\cdot \nabla \psi = \nabla p \cdot \nabla \psi.
\end{equation*}

The final step is to group all terms as a factor of $|\nabla \psi|^2$. This can be done by applying the chain rule on the flux functions, e.g. the pressure: $\nabla p \cdot \nabla \psi=\partial p /\partial \psi |\nabla \psi|^2$. Hence, the Grad-Shafranov equation is finally reached

\begin{equation}
    \boxed{R^2 \nabla \cdot \left( \frac{\nabla \psi}{R^2} \right) = -\mu_0 R^2 p'(\psi) -\frac{1}{2} (F^2 (\psi))'}
    \label{gradshafranov}
\end{equation}

where from now on, the derivatives with respect to $\psi$ will simply be denoted by $'$. As mentioned before, the advantage of the Grad-Shafranov equation is that it is a scalar equation. It is an elliptic partial differential equation which requires the prescription of two flux functions: $p$ and $F$. An interesting result that is extracted from this equation is the existence of nested magnetic flux surfaces, as shown in figure \ref{fig:2}. These surfaces overlap with the isopressure surfaces, since pressure is a flux function.

\pagebreak

\begin{multicols}{2}

\begin{figure} [H]
    \centering
    \includegraphics[width=0.44\textwidth]{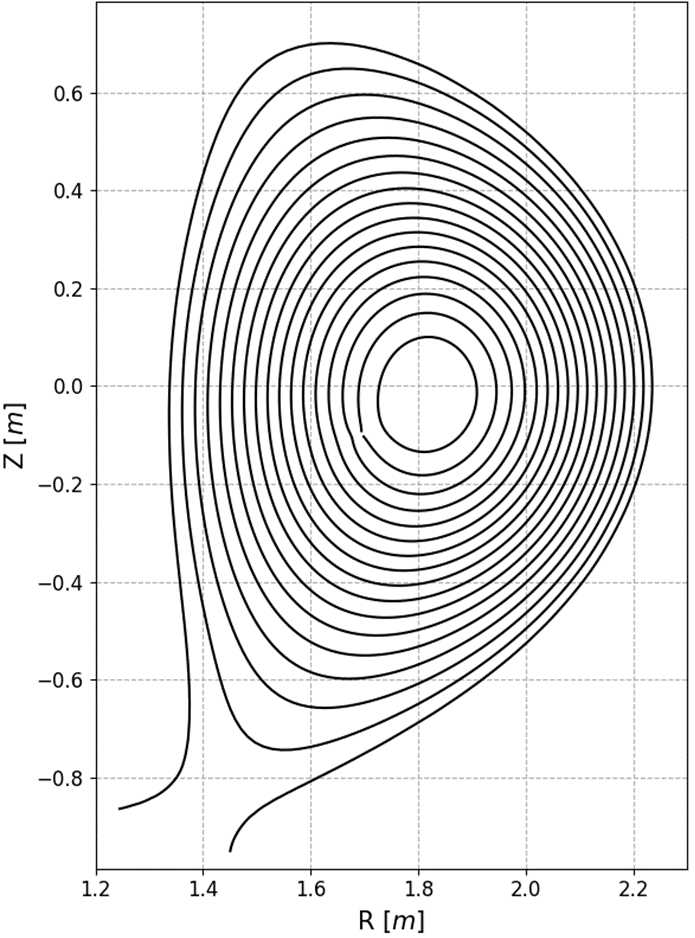}
    \caption{Nested magnetic flux surfaces.}
    \label{fig:2}
\end{figure}

\columnbreak

\begin{figure} [H]
    \centering
    \includegraphics[width=0.44\textwidth]{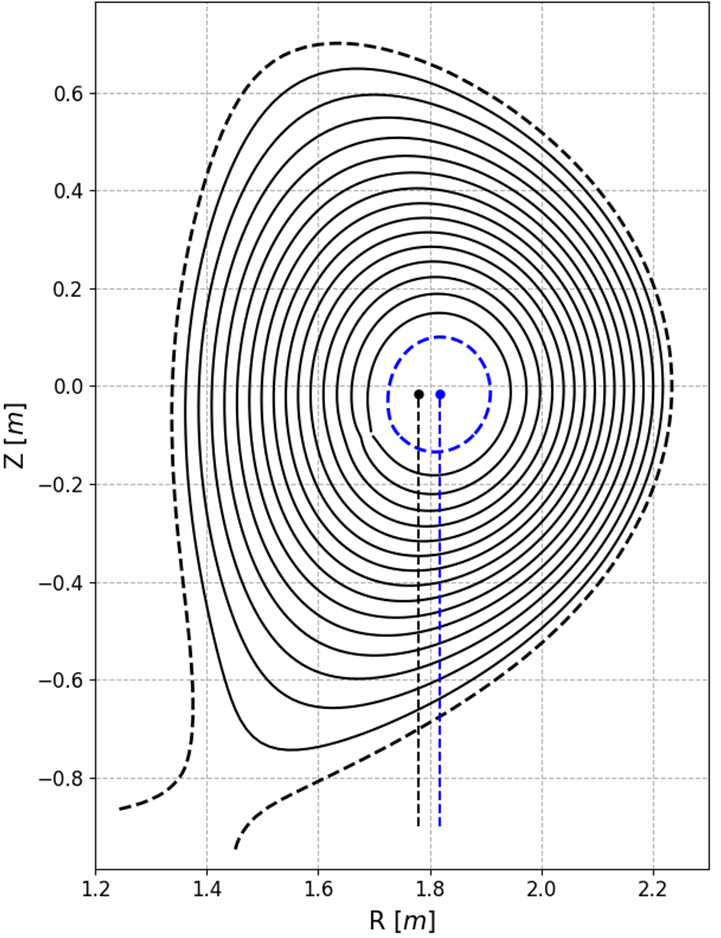}
    \caption{\footnotesize{The Shafranov shift is given by the difference between the center of the dashed contours.}}
    \label{fig:shafranov shift}
\end{figure}

\end{multicols}

These nested surfaces present a phenomenon known as the Shafranov shift, where the inner flux surfaces are displaced radially outward with respect to the outer surfaces as shown in figure \ref{fig:shafranov shift}. This is caused by a combination of the particle pressure and the magnetic pressure. The displacement of the center of the flux surfaces increases the magnetic tension in the outer side, balancing the other two \cite{Freidberg, Wesson}.

These three projections make the general method to find the Grad-Shafranov equation presented \cite{Freidberg2}. As it will be shown in the following section, it can also be used to derive the equations when plasma flows are present \cite{Hameiri}.

\section{Grad-Shafranov-Bernoulli system of equations}

In the previous section, a stationary plasma with no flows was assumed. This section considers a more general case where $\vec{v}\neq 0$, which means there are three more variables to be calculated and, thus, one more equation is needed: Ohm's law given by \ref{ohm}. On top of this, the adiabatic closure \ref{entropy} will also be used. As far as the momentum equation is concerned, the convective term is now retained: 

\begin{equation}
    \rho (\vec{v}\cdot \nabla)\vec{v}+\nabla p = \vec{J} \times \vec{B}.
    \label{momentum2}
\end{equation}

Following the same procedure as before, the first step is to separate the velocity into its poloidal and toroidal components

\begin{equation}
    \vec{v}=\frac{1}{\rho}\nabla \chi \times \nabla \phi +v_\phi \vec{u}_\phi= \frac{1}{\rho}\nabla \chi \times \nabla \phi + \frac{F_v}{\rho}\nabla \phi
    \label{velocity1}
\end{equation}

where $\chi=\chi(R,Z)$ is the poloidal velocity stream function, $v_\phi$ is the toroidal speed and $F_v$ is defined as $F_v=\rho R v_\phi$ similarly to $F$ for the magnetic field.

The general procedure is to be followed now, nevertheless, since one also needs to consider Ohm's law, the same three projections need to be done over it before going over the momentum equation.

\pagebreak

\begin{itemize}
    \item Projections over Ohm's law
\end{itemize}

\textbf{1) Firstly, projecting Ohm's law over $\nabla \phi$} to demonstrate that $\chi$ is a flux function:

\begin{equation*}
    \nabla \phi \cdot \vec{E} + \nabla \phi \cdot (\vec{v} \times \vec{B})=0,
\end{equation*}

\begin{equation*}
    -\nabla \phi \cdot \nabla \Phi + \nabla \phi \cdot (\vec{v} \times \vec{B})=0
\end{equation*}

where $\Phi$ denotes the electric potential. Since $\nabla \phi$ only has a toroidal component, and $\nabla \Phi$ does not due to axisymmetry, the first term vanishes. The second term can be further developed as:

\begin{equation*}
    \nabla \phi \cdot \left[(\frac{1}{\rho} \nabla \chi \times \nabla \phi +  v_\phi \vec{u}_\phi)) \times (\nabla \psi \times \nabla \phi + B_\phi \vec{u}_\phi)) \right]=0
\end{equation*}

\begin{equation*}
    \nabla \phi \cdot \left[\frac{1}{\rho} (\nabla \chi \times \nabla \phi) \times (\nabla \psi \times \nabla \phi) +\frac{B_\phi}{\rho}(\nabla \chi \times \nabla \phi)\times \vec{u}_\phi + v_\phi \vec{u}_\phi \times (\nabla \psi \times \nabla \phi) + v_\phi B_\phi \vec{u}_\phi \times \vec{u}_\phi   \right]=0
\end{equation*}

where the second and third terms vanish since they are perpendicular to $\nabla \phi$ and the last one is also zero by definition of vector product. The first term can be expanded using relation \ref{cuadruple}, leading to

\begin{equation*}
    -\frac{1}{\rho R^2} (\nabla \chi \cdot (\nabla \phi \times \nabla \psi))=0
\end{equation*}

and finally, using the circular shift property of the triple product yields:

\begin{equation}
    \nabla \phi \cdot (\nabla \chi \times \nabla \psi)=0.
\end{equation}

Thus, this is a flux function and one can write $\chi=\chi(\psi)$.

\vspace{5pt}

\textbf{2) Secondly projecting Ohm's law over $\vec{B}$} to demonstrate that the electric potential $\Phi$ is also a flux function:

\begin{equation*}
    \vec{B} \cdot \vec{E} + \vec{B} \cdot (\vec{v} \times \vec{B})=0.
\end{equation*}

The second term automatically vanishes, and the only thing left is:

\begin{equation*}
    \nabla \Phi \cdot (\nabla \psi \times \nabla \phi) +B_\phi \nabla \Phi \cdot \vec{u}_\phi=0
\end{equation*}

where the last term vanishes, again thanks to axisymmetry. Finally, using the circular shift 

\begin{equation}
    \nabla \phi \cdot (\nabla \Phi \times \nabla \psi)=0
\end{equation}

which implies that $\Phi=\Phi(\psi)$.

\vspace{5pt}

\textbf{3) Thirdly projecting over $\nabla \psi$} to obtain an expression for the electric potential which will be useful in the following sections:

\begin{equation*}
    \nabla \psi \cdot \vec{E} + \nabla \psi \cdot (\vec{v} \times \vec{B})=0,
\end{equation*}

\begin{equation*}
    -\nabla \psi \cdot \nabla \Phi + \nabla \psi \cdot \left[\frac{1}{\rho} (\nabla \chi \times \nabla \phi) \times (\nabla \psi \times \nabla \phi) +\frac{B_\phi}{\rho}(\nabla \chi \times \nabla \phi)\times \vec{u}_\phi + v_\phi \vec{u}_\phi \times (\nabla \psi \times \nabla \phi) + \cancelto{0}{v_\phi B_\phi \vec{u}_\phi \times \vec{u}_\phi }  \right]=0
\end{equation*}

\begin{equation*}
    -\Phi' |\nabla \psi|^2 -\frac{1}{\rho} (\nabla \chi \cdot (\nabla \phi \times \nabla \psi)) \cancelto{0}{\nabla \phi \cdot \nabla \psi}-\frac{B_\phi}{\rho}(\nabla \psi \times \vec{u}_\phi)\cdot (\nabla \chi \times \nabla \phi)+v_\phi (\nabla \psi \times \vec{u}_\phi)\cdot (\nabla \psi \times \nabla \phi)=0
\end{equation*}

where in the last step the chain rule was used to write $\Phi'$ and axisymmetry allowed to cancel the second term. Now, since $\nabla \psi$ and $\nabla \chi$ are parallel, the last two terms are parallel, so one can simply focus on their norms and write

\begin{equation*}
    -\Phi' |\nabla \psi|^2 -\frac{B_\phi}{\rho R}|\nabla \psi|^2 \chi' +\frac{v_\phi}{R} |\nabla \psi|^2=0
\end{equation*}

\begin{equation}
    \Phi'=\frac{1}{R} \left( v_\phi -\frac{\chi' B_\phi}{\rho} \right)
    \label{potential}
\end{equation}

where an expression relating the derivative of the electric potential with the toroidal velocity and the derivative of $\chi$ was finally obtained.

\begin{itemize}
    \item Entropy
\end{itemize}

Using the last expression for the derivative of the electric potential, the velocity can be rewritten in terms of the magnetic field. First, one needs to search for $\vec{B}$ by making use of the chain rule:

\begin{equation*}
    \vec{v}=\frac{1}{\rho}\nabla \chi \times \nabla \phi +v_\phi \vec{u}_\phi=\frac{1}{\rho} \chi' \nabla \psi \times \nabla \phi \pm \frac{\chi'}{\rho}B_\phi \vec{u}_\phi +v_\phi \vec{u}_\phi
\end{equation*}

\begin{equation*}
    \vec{v}=\frac{\chi'}{\rho}\left(\nabla \psi \times \nabla \phi + B_\phi \vec{u}_\phi \right) +\cancelto{R \Phi'}{(v_\phi -\frac{\chi'}{\rho}B_\phi)}\vec{u}_\phi.
\end{equation*}

This finally yields

\begin{equation}
    \vec{v}=\frac{\chi'}{\rho}\vec{B}+R\Phi'\vec{u}_\phi.
    \label{velocity2}
\end{equation}

Here the first term goes both in the poloidal and toroidal directions while the second gives a purely toroidal flow. An interesting result that can be extracted from this equation is that magnetically confined axisymmetric plasmas cannot have poloidal flows without toroidal flows. 

From the entropy equation \ref{entropy} and using definition \ref{velocity2}, it is easy to see that entropy is also a flux function,

\begin{equation*}
    \vec{v} \cdot \nabla S = \frac{\chi'}{\rho} \vec{B} \cdot \nabla S + R\Phi' \cancelto{0}{\vec{u}_\phi \cdot \nabla S}=0 
\end{equation*}

where the last term cancels thanks to axisymmetry. From here one retrieves

\begin{equation}
    \vec{B}\cdot \nabla S=0
    \label{entropy2}
\end{equation}

which will be crucial later on. Using definition \ref{magneticfield} for the magnetic field yields

\begin{equation*}
    (\nabla \psi \times \nabla \phi) \cdot \nabla S + B_\phi \cancelto{0}{\vec{u}_\phi \cdot \nabla S}=0
\end{equation*}

and again thanks to axisymmetry and circular shift one obtains

\begin{equation*}
    \nabla \phi \cdot(\nabla \psi \times \nabla S)=0
\end{equation*}

which means that the entropy is another flux function $S=S(\psi)$.

\begin{itemize}
    \item Projections over the momentum equation
\end{itemize}

The projections over the momentum equation entail numerous but basic algebraic manipulations which will not be of much interest to the reader. For this reason, only the most important points of the derivation will be explained.

\textbf{1) Projection over $\nabla \phi$}. Similar to the stationary case, one will obtain a flux function from this projection. Such function is a generalized version of the earlier flux function $F$ and is given by

\begin{equation}
    \boxed{K(\psi)=RB_\phi-\mu_0R\chi'v_\phi}.
    \label{K1}
\end{equation}

Note crucially that in a case with no flows ($\chi=v_\phi=0$) $K$ simplifies to $F$. Another useful formulation of this flux function can be reached after defining the Alfven poloidal Mach number. Let us remind the reader that the Alfven speed is defined as

\begin{equation*}
    v_{Alfven}=\frac{B}{\sqrt{\mu_0 \rho}}
\end{equation*}

so the poloidal Alfven speed can be defined similarly as

\begin{equation*}
    v_{Alf-p}=\frac{B_p}{\sqrt{\mu_0 \rho}}.
\end{equation*}

The Mach number will be the ratio between this speed and the poloidal speed, defined as:

\begin{equation*}
    v_p=\left|\frac{\chi'}{\rho}\cancelto{B_p}{(\nabla \psi \times \nabla \phi)}\right|=\frac{\chi'}{\rho} B_p,
\end{equation*}

finally leading to

\begin{equation}
    M_p^2=\frac{v_p^2}{v_{Alf-p}^2}=\frac{\mu_0 (\chi')^2}{\rho}.
    \label{mach}
\end{equation}

This way, one can rewrite the flux function $K$ as:

\begin{equation}
    K(\psi)=(1-M_p^2)R B_\phi-\mu_0R^2\chi'\Phi'.
    \label{K2}
\end{equation}

\textbf{2) Projection over $\vec{B}$}. The relation \ref{entropy2} for the entropy will be useful for this projection since it allows introducing any desired term multiplied by $\vec{B}\cdot \nabla S$. The identity \ref{directionalderivative2} is also needed to expand the convective term $(\vec{v}\cdot\nabla)\vec{v}$ as

\begin{equation*}
    \vec{B}\cdot \left(\rho \nabla \left(\frac{v^2}{2} \right)   -\rho \vec{v}\times (\nabla \times\vec{v}) + \nabla p= \vec{J} \times \vec{B}\right).
\end{equation*}

The general objective for this projection is to gather all terms inside a gradient that is multiplied by the magnetic field ($\vec{B} \cdot \nabla (...)$). The end result is another flux function $H$, often referred to as Bernoulli's function \cite{Torija1,Hameiri}:

\begin{equation}
     \boxed{H(\psi) = \frac{\chi'^2(\psi)}{2\rho^2}B^2 - \frac{R^2 \Phi'^2(\psi)}{2} +\frac{\gamma }{\gamma -1} \rho^{\gamma-1} S (\psi)} 
    \label{bernoulli}
\end{equation}

which can be though of as a constraint to be satisfied by the quantities in the right-hand side \cite{Torija1}.

\textbf{3) Projection over $\nabla \psi$}: 

\begin{equation*}
    \left(\rho \nabla \left( \frac{v^2}{2} \right) + \nabla p \right) \cdot \nabla \psi -(\rho \vec{v}\times (\nabla \times\vec{v}))\cdot \nabla \psi = (\vec{J} \times \vec{B})\cdot \nabla \psi.
\end{equation*}

This projection requires a careful manipulation of the three terms grouped above. The $\vec{J} \times \vec{B}$ term will be given by \ref{JcrossB} and for the first term involving the gradient of pressure one needs to make use of the Bernoulli equation. As it was the case for the stationary situation, the strategy is to write all the terms as a factor of $|\nabla \psi|^2$. After some algebra, the modified Grad-Shafranov equation yields

\begin{equation}
    \boxed{\frac{1}{\mu_0}\nabla \cdot \left( (1-M_p^2) \frac{\nabla \psi}{R^2}\right)= -\frac{B_\phi}{\mu_0 R} K'(\psi) - \vec{v}\cdot \vec{B} \chi''(\psi)- \rho H'(\psi)- \rho R v_\phi \Phi''(\psi)+\frac{\rho^\gamma}{\gamma -1} S'(\psi)}.
    \label{gradshafranov2}
\end{equation}

This is still an elliptic PDE, but note crucially that if $M_p>1$ it will change into a hyperbolic PDE \cite{Torija1,Hameiri}. The differential operator is the same, but the right-hand side is completely modified, since both the pressure and $F$ are no longer flux functions. In fact, there is a total of five flux functions to be prescribed in this case: electrostatic potential $\Phi(\psi)$, the stream function $\chi(\psi)$, Bernoulli's function $H(\psi)$, the entropy $S(\psi)$ and $K(\psi)$. Furthermore, it is important to stress that in the presence of plasma flows, the Grad-Shafranov equation is not solvable on its own. One first needs to solve Bernoulli's equation to find an estimate for the density. Thus, the problem now consists in solving a system of coupled equations known as the Grad-Shafranov-Bernoulli system \cite{Torija1}.

\section{The numerical code: FLIPEC}

The cornerstone which allowed this whole investigation to be performed is the numerical solver FLIPEC, which stands for: Free fLow Iterative Plasma Equilibrium Code. This code was developed in Fortran by the group in Universidad Carlos III de Madrid. There already exist different numerical codes capable of solving the GSB system presented in the previous section, like FINESSE \cite{FINESSE} or FLOW \cite{FLOW}. However, these codes are what is known as 'fixed plasma boundary' codes, which means it is not possible to study any displacement of the plasma inside the vacuum vessel. On the contrary, FLIPEC is a free-plasma-boundary code \cite{Torija1,Torija2} which enabled novel research capabilities. In this section, an overview of the code algorithms and capabilities will be given. For a more detailed explanation, the reader can go to the original paper by Fernandez-Torija et al. \cite{Torija1}.

Strictly speaking, FLIPEC is mathematically a fixed boundary code. As depicted in figure \ref{fig:3}, the computational domain delimited by the red circle is fixed. However, this domain is bigger than the plasma itself, so it can move freely inside of it. Therefore, when it comes to the plasma, it is effectively a free-boundary solver. 

\begin{multicols}{2}

FLIPEC as a solver for the GSB system needs an initial equilibrium solution and the prescription of 5 flux functions. The initial solution is obtained by coupling the code with two other renowned codes: VMEC \cite{VMEC} and MAKEGRID \cite{D.A.}. VMEC is a well known ideal MHD solver for general 3D problems, and it provides the initial guess for the stream function $\psi$ for the plasma part of the domain. MAKEGRID is a tool from the STELLOPT stellarator optimization suite that calculates the vacuum field created by a set of external coils. Thus, it contributes to the initial solution for the vacuum part of the domain (between the plasma and the red contour in figure \ref{fig:3}).

In addition to an initial guess for $\psi$, VMEC and MAKEGRID also provide part of the flux functions. The 5 flux functions presented in section 2.3 are unintuitive and thus not suitable for input at user level. For that reason, FLIPEC prescribes them in terms of other 5 auxiliary functions, which are easier to work with. These are listed in table \ref{table:1}.

\columnbreak

\begin{figure} [H]
    \centering
    \includegraphics[width=0.45\textwidth]{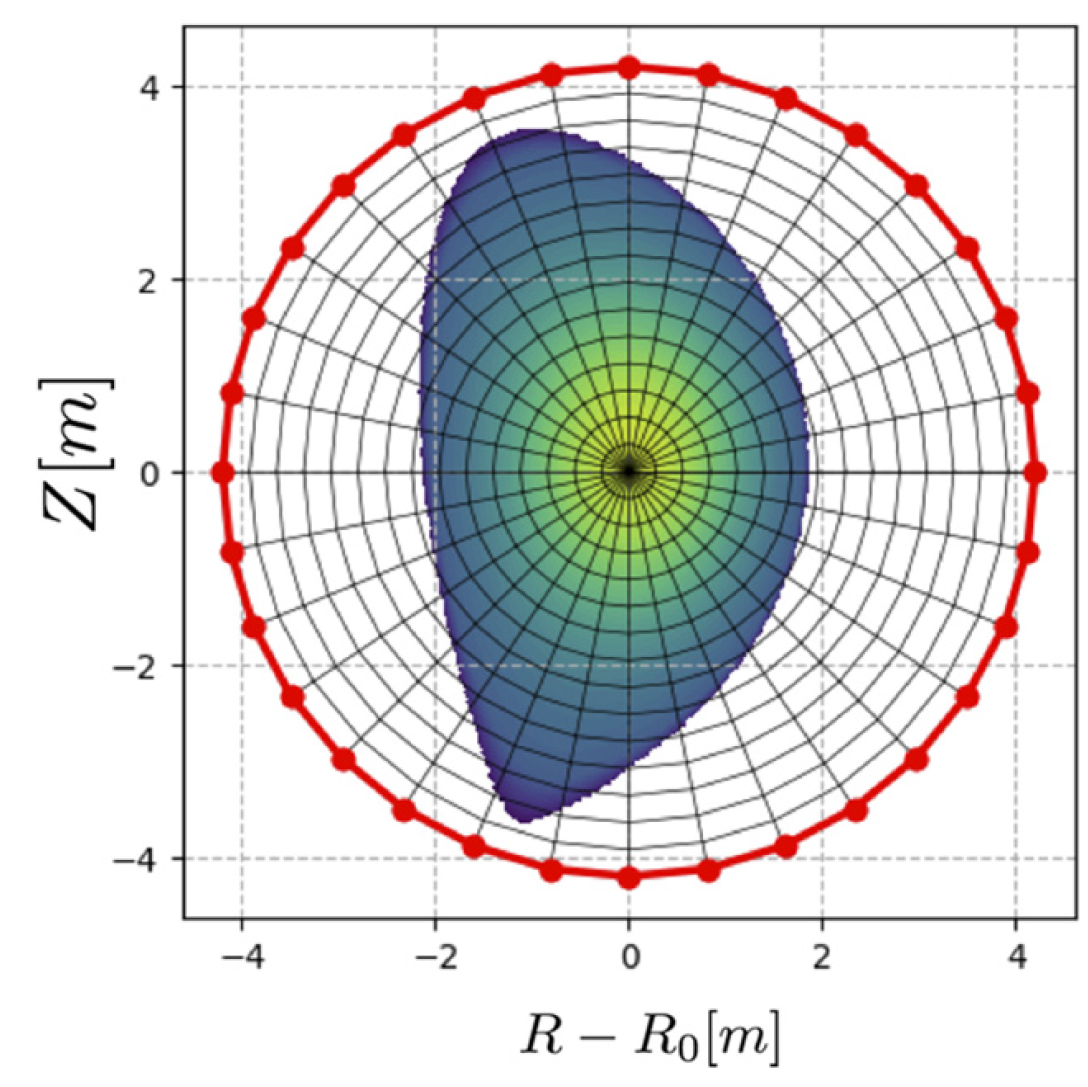}
    \caption{FLIPEC's computational domain. Extracted from \cite{Torija1}.}
    \label{fig:3}
\end{figure}

\end{multicols}

\begin{table}[H]
\centering
\begin{tabular}{||c l ||} 
 \hline
 \footnotesize{Auxiliary functions} & \footnotesize{Physical meaning} \\ [0.5ex] 
 \hline\hline
 \footnotesize{$P(\psi)$} & \footnotesize{Isotropic pressure}  \\ 
 \footnotesize{$B_0(\psi)$} & \footnotesize{Toroidal component of the magnetic field} \\
 \footnotesize{$D(\psi)$} & \footnotesize{Density} \\
 \footnotesize{$M_{t}^{c_s}(\psi)$} & \footnotesize{Toroidal sonic Mach number} \\
 \footnotesize{$M_{p}^{c_s}(\psi)$} & \footnotesize{Poloidal sonic Mach number} \\[1ex] 
 \hline
\end{tabular}
\caption{Physical meaning of the auxiliary functions.}
\label{table:1}
\end{table}

\begin{table}[H]
\centering
\begin{tabular}{||c l ||} 
 \hline
 \footnotesize{Flux function} & \footnotesize{Definition} \\ [0.5ex] 
 \hline\hline
 \footnotesize{$\chi'(\psi)$} & \footnotesize{$\sqrt{\gamma P(\psi) D(\psi)}\left(\frac{M_p^{c_s}(\psi)}{B_0(\psi)}\right)$}  \\ 
 \footnotesize{$\Phi'(\psi)$} & \footnotesize{$\sqrt{\gamma \frac{P(\psi)}{D(\psi)}}\left(\frac{M_t^{c_s}(\psi)-M_p^{c_s}(\psi)}{R_0}\right)$} \\
 \footnotesize{$K(\psi)$} & \footnotesize{$R_0 B_0(\psi)$} \\
 \footnotesize{$S(\psi)$} & \footnotesize{$\frac{P(\psi)}{D^\gamma(\psi) }$} \\
 \footnotesize{$H(\psi)$ }& \footnotesize{$\gamma \frac{P(\psi)}{D(\psi)} \left( \frac{1}{\gamma-1}+M_p^{c_s}(\psi)M_t^{c_s}(\psi)-\frac{(M_t^{c_s}(\psi))^2}{2}\right)$} \\[1ex] 
 \hline
\end{tabular}
\caption{Prescription of the flux functions in terms of the auxiliary functions.}
\label{table:2}
\end{table}

VMEC and MAKEGRID provide $P(\psi)$, $B_0(\psi)$ and $D(\psi)$. These are then related to the flux functions using the prescriptions listed in table \ref{table:2}. This choice used in FLIPEC was originally used by Guazzotto et al. for FLOW \cite{FLOW}. The other two auxiliary functions $M_t^{c_s}$ and $M_p^{c_s}$ are defined by the user. FLIPEC already contains a number of prepared profiles for both the toroidal and poloidal flow. Figure \ref{fig:4} depicts the gaussian fall after plasma (gf), the quadratic fall (qf) and the gaussian plateau (pe) profiles as an example. 

\begin{figure} [H]
    \centering
    \includegraphics[width=0.75\textwidth]{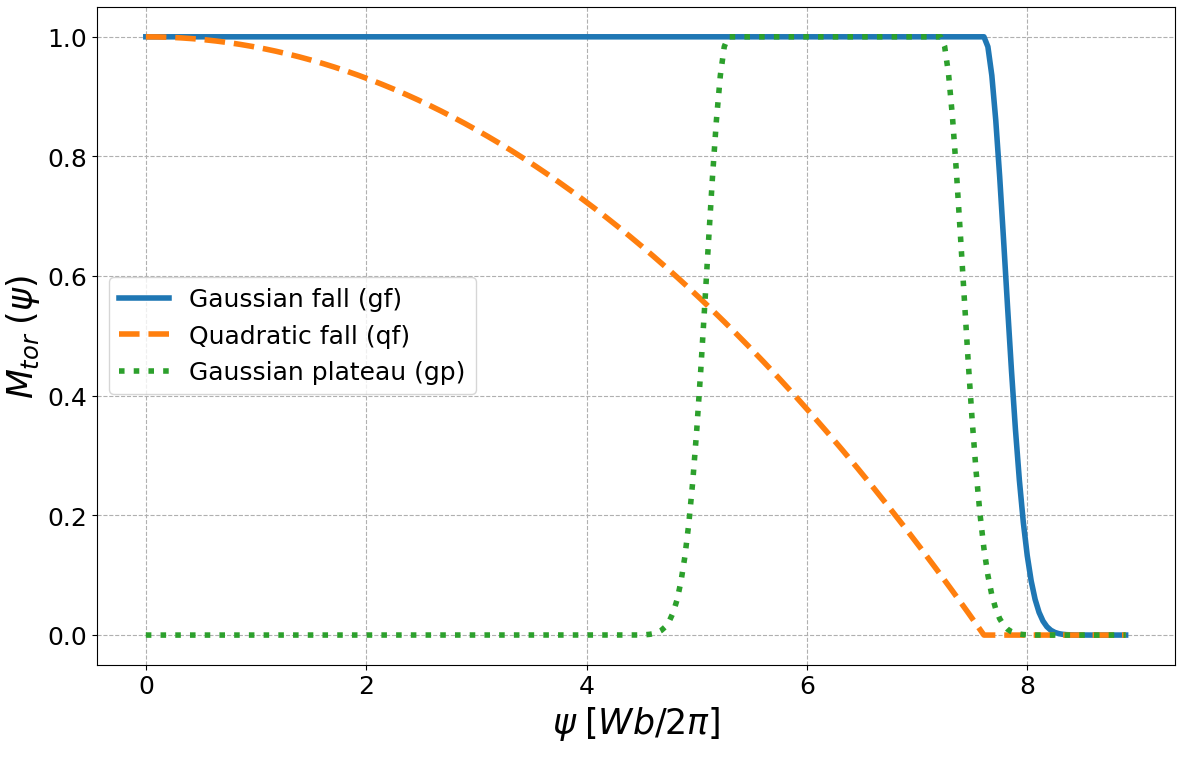}
    \caption{FLIPEC's normalized toroidal Mach number profiles.}
    \label{fig:4}
\end{figure}

The code uses toroidal coordinates, $(r,\theta,\xi)$ since they are more convenient for the grid depicted in \ref{fig:3}. These are related to the cylindrical coordinates as $R=R_0+r\; \text{cos} \; \theta, \; Z=r \; \text{sin}\;  \theta$ and $\phi=-\xi$ \cite{Torija1,Torija2}. The radial coordinate is solved using finite differences and a spectral Fourier representation is used in the $\theta$ direction \cite{Torija1}. 

The solver needs a boundary condition $\psi(r_b,\theta)$ at the edge of the domain (in red in figure \ref{fig:3}) which is a function of the poloidal angle. Note crucially that the domain's edge needs to lie in between the plasma and the external coils of the tokamak. The boundary condition accounts for the contribution from both the plasma and the external coils thanks to the vacuum solution obtained from MAKEGRID, and it requires the calculation of the magnetic vector potential $\vec{A}$ \cite{Torija1,Torija2}. 

Once the auxiliary functions and the initial guess $\psi_0(r,\theta)$ have been provided, Bernoulli is solved first to provide an estimate for the density. The estimate is used  in the Grad-Shafranov equation to find an improved estimate of the stream function $\psi^{(1)}(r,\theta)$. This result is introduced into Bernoulli to obtain an improved density value, and the process is repeated iteratively until convergence is reached (meaning that the difference between two consecutive iterations $\psi^{(k)}$ and $\psi^{(k+1)}$ is small enough) \cite{Torija1,Torija2}.

Focusing again on the domain's edge, a circle can be unpractical if one wishes to simulate very indented geometries, such as a spherical tokamak. For that purpose, the authors of FLIPEC decided to implement \textbf{curvilinear coordinates} in order to allow different shapes for the computational domain \cite{Torija2}. This implies the change from the usual cylindrical coordinates $(R,Z)$ to the general $(u_1,u_2)$ coordinates in the poloidal plane, which will also involve the calculation of the metric tensor \textbf{g}. After careful manipulation one can reach the same equations presented in section 2.3 in curvilinear coordinates which are very similar to their form in cylindrical coordinates:

\begin{equation}
    \text{Electric potential:    }\Phi '= \frac{B^3}{\rho} \chi ' - v^3
\end{equation}

\begin{equation}
    \text{Flux function K:    }K= -B_3 + \mu_0 \chi ' v_3
\end{equation}

\begin{equation}
    \text{Bernoulli's function:   } H=\frac{\chi'^2 }{2R^2\rho^2 } \textbf{B}\cdot \textbf{B} - \frac{R^2 \Phi'^2}{2}+\frac{\gamma}{\gamma-1} \rho^{\gamma-1} S
\end{equation}

Grad-Shafranov: 

\begin{equation}
    \left(\frac{R^2}{\sqrt{\textrm{g}}}\right) \frac{\partial}{\partial u_i} \left( (1-M_p^2)  \frac{\sqrt{\textrm{g}}}{R^2} \textrm{g}^{ij} \frac{\partial \psi}{\partial u_j}\right) +\mu_0 \rho R^2 \left( H'-\frac{\rho^{\gamma-1}}{\gamma-1}S'-v_3 \Phi'' + \frac{\textbf{v}\cdot \textbf{B}}{\rho} \chi'' \right)-B_3 K'=0.
\end{equation}

Figure \ref{fig:5} shows an example where a circular domain would not fit between the plasma and the external coils in the case of the spherical tokamak NSTX. A more detailed explanation on curvilinear coordinates can be found in \cite{Torija2} but they will hardly be used to the extent of this work.

Contrary to codes like FLOW or FINESSE, a problem that FLIPEC needs to deal with is the onset of vertical instability. It is well known that for elongated plasmas, a vertical instability appears in the direction of the elongation \cite{Freidberg, verticalinstability}. FLIPEC uses Picard iterations, which can move away from unstable equilibria. Thus, a \textbf{vertical stabilization scheme} was implemented to maintain the vertical position of the plasma, similar to experimental methods. A pair of up-down symmetric coils are introduced outside the control domain and their current is adjusted to push the plasma and prevent the instability \cite{Torija2}. The scheme is given by

\begin{equation}
    I_{fb}^{(n)}=\text{sign}(Z_{fb})I_p^{(n-1)}C_Z (Z_{control}^{(n-1)}-Z_{target})
    \label{verticalstabilization}
\end{equation}

\begin{figure} [H]
    \centering
    \includegraphics[width=\textwidth]{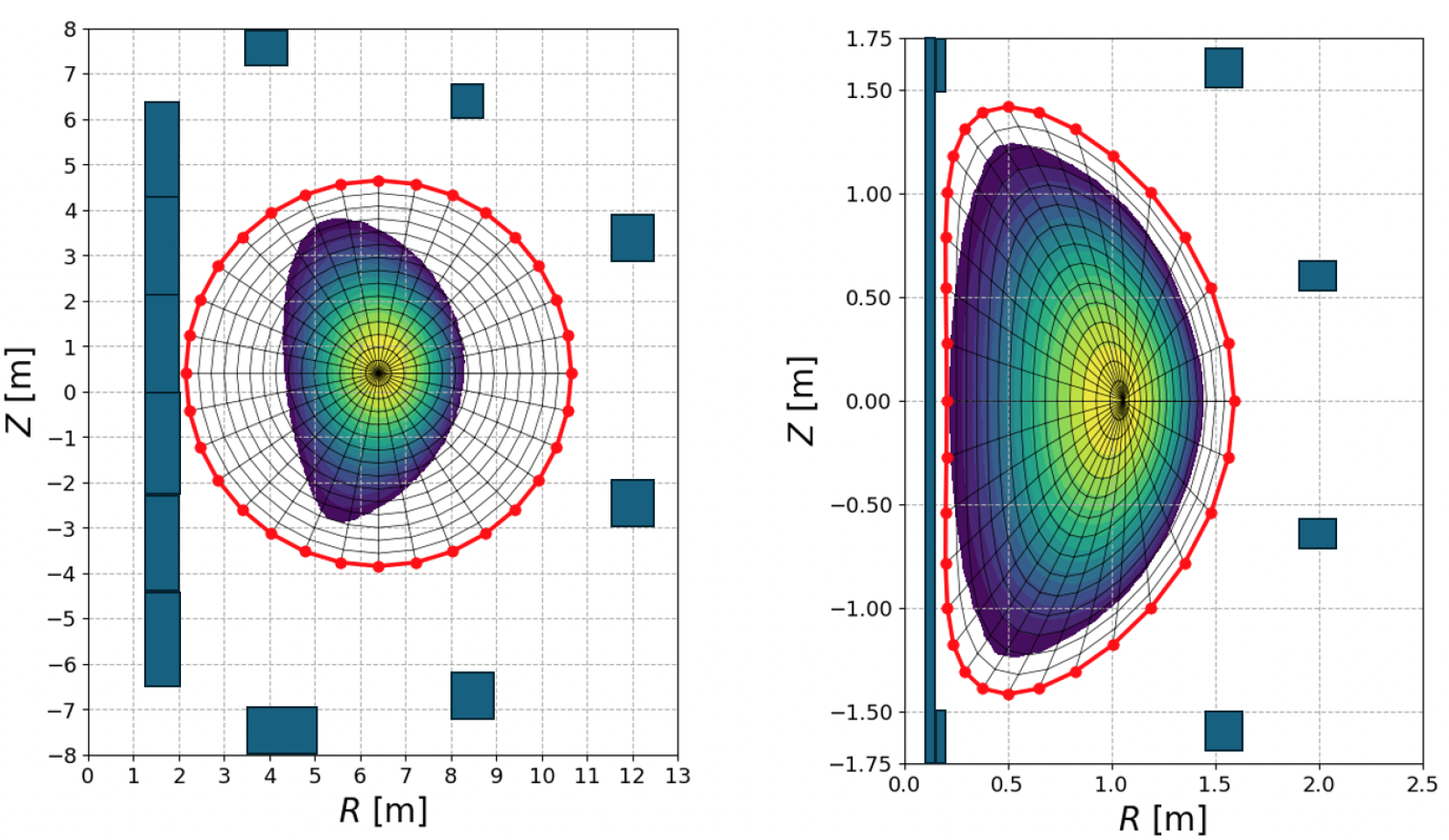}
    \caption{\footnotesize{Example of different computational domains exhibiting the advantage of adopting curvilinear coordinates to keep the domain between the plasma and the external coils. Left: ITER (tokamak). Right: NSTX (spherical tokamak). Extracted from  \cite{Torija2}.}}
    \label{fig:5}
\end{figure}

where $I_{fb}$ is the current in the feedback coils, $Z_{fb}$ is the location of the feedback coils, the constant $C_Z$ regulates the strength of the correction, $Z_{control}$ is the monitored quantity and $Z_{target}$ is the desired value for the monitored quantity. $I_p$ is the plasma current obtained by integrating over the plasma cross section of the current density

\begin{equation*}
    I_p=\int_{A} \vec{J}_p \cdot \vec{n} \,dS_A.
\end{equation*}

The control variable that is monitored in FLIPEC is the vertical coordinate of the effective current center, defined as

\begin{equation*}
    Z_{ec}=\frac{1}{I_p} \int_{A} Z \vec{J}_p \cdot \vec{n} \,dS_A.
\end{equation*}

The constant $C_Z$ shall be adjusted when dealing with different machines. For ITER, the scheme was found to work well for $C_Z$ around $0.3$.

Lastly, another common practice in fusion devices is active control of certain parameters. In particular, FLIPEC has a \textbf{current targeting scheme} which allows controlling $I_p$ throughout the iterations to keep it close to a certain target value selected by the user \cite{Torija2}. The plasma current was selected since the authors of FLIPEC showed in \cite{Torija1} that it is a quantity particularly sensitive to plasma flows. The targeting scheme uses the auxiliary function $B_0(\psi)$ presented in table \ref{table:1} as the control knob \cite{Torija2}:

\begin{equation}
    B_0^{(k)}(\psi)=\left[-C_{I_p}\left(\frac{I_{target}}{I_p^{(n-1)}} -1\right)+1\right]B_0^{(k-1)}(\psi)
    \label{currentcontrol}
\end{equation}

where $I_{target}$ is the desired value of the current and $I_p^{(n-1)}$ is the current value in the previous Picard iteration. Note that $k$ is a different index which counts the number of scalings performed on $B_0$ \cite{Torija2} since the current targeting scheme does not act on every iteration. An example will be provided in section 3.3.

\section{Current control and X-point position}

In tokamaks, it is common practice to shape the plasma into an elongated D-shape with an X-point at the bottom. The X-point is simply a point where the magnetic field is zero. Shaping the plasma has a number of advantages like increasing the confinement time for example. In particular, creating an X-point creates two separate regions for the plasma, which separates the hot core plasma from the divertor region in the bottom. This plays a crucial role in minimizing damage to the walls since the plasma touching the divertor is much cooler, and it also allows exhaust of the helium ashes that appear as a product of the D-T fusion reactions.

The creation of the X-point relies on the poloidal field coils. Current carrying coils create a circular magnetic field around them. Two coils carrying the same current in the same direction will create a magnetic field that cancels out halfway through the line connecting them. In the case of a tokamak, the plasma current is responsible for creating the poloidal magnetic field, so one can think about it as a sort of 'effective' coil. If one of the poloidal field coils like the PF6 in figure \ref{fig:6} carries a current in the same direction, then somewhere along the line between the plasma's current center and the poloidal coil, an X-point will be created. The position of the X-point will be determined by both the plasma current $I_p$ and the current in the poloidal field coil $I_{PF}$. 

This section presents a back-of-the-envelope calculation to estimate the position of the X-point. This is done using Ampere's law \ref{ampere}

\begin{multicols}{2}

\begin{equation*}
    \mu_0 \vec{J} = \nabla \times \vec{B}.
\end{equation*}

Integrating over a circle positioned on the current center yields

\begin{equation*}
    \iint_S \mu_0 \vec{J} \,dS = \iint_S \nabla \times \vec{B} \,dS= \oint_\Gamma \vec{B} \,d\vec{\Gamma}
\end{equation*}

where Stoke's theorem has been used. For the plasma current, this leads to 

\begin{equation*}
    \mu_0 I_p = 2\pi d_c B_p,
\end{equation*}

and for the poloidal field coil

\begin{equation*}
    \mu_0 I_{PF}=2 \pi d_{PF} B_{PF}.
\end{equation*}

Here, $d_c$ is the distance between the plasma's current center and the X-point and $d_{PF}$ is the distance between the X-point and the PF coil. At the X-point the field will vanish so $B_p=B_{PF}$, which finally results in

\columnbreak

\begin{figure} [H]
    \centering
    \includegraphics[width=0.5\textwidth]{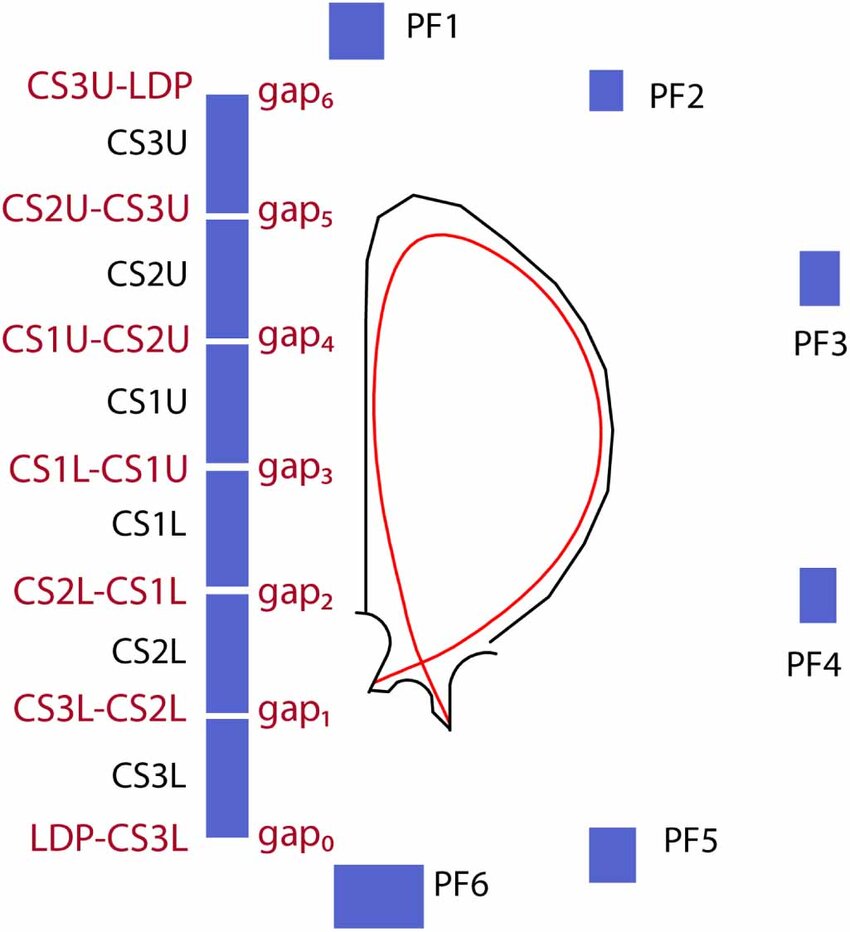}
    \caption{ITER's cross section including the position of the external coils: poloidal field coils (PF) and central solenoid units (CSU). Extracted from \cite{ITERcoils}.}
    \label{fig:6}
\end{figure}

\end{multicols}

\begin{equation}
    \frac{I_p}{d_c}\approx \frac{I_{PF}}{d_{PF}}.
    \label{xpoint}
\end{equation}

Since the sum $d_c+d_{PF}$ will remain constant, a decrease in plasma current will lead to a decrease in $d_c$. Thus, it is expected that losing plasma current will lead to a displacement in the X-point. This would mean that the power flux is no longer deposited in the divertor region, which could have fatal consequences for the first wall materials. It is also expected that active current control will help to maintain the X-point fixed.

\end{footnotesize}

\cleardoublepage 
\chapter{Toroidal flows on the KSTAR tokamak}
\begin{footnotesize}

\section{Working on FLIPEC}

In this section, I will go over the modifications I implemented myself on FLIPEC on a computational level. I will summarize them briefly since this is a physics project.

FLIPEC as a code runs on Fortran90 and is divided into several modules. At the moment of starting this Master Thesis, FLIPEC was still not a fully integrated code. This means that one of the modules was written on MATLAB, so this module needed to be run separately, and then its results were used by the rest of the modules. The module at hand was the initial solution module. It is in charge of preparing FLIPEC's initial solution from the separate solutions of VMEC (for the plasma) and MAKEGRID (for vacuum). My first task in this project was to help the team in Universidad Carlos III to integrate the code by translating this module from MATLAB to Fortan90.

\begin{figure} [H]
    \centering
    \includegraphics[width=0.95\textwidth]{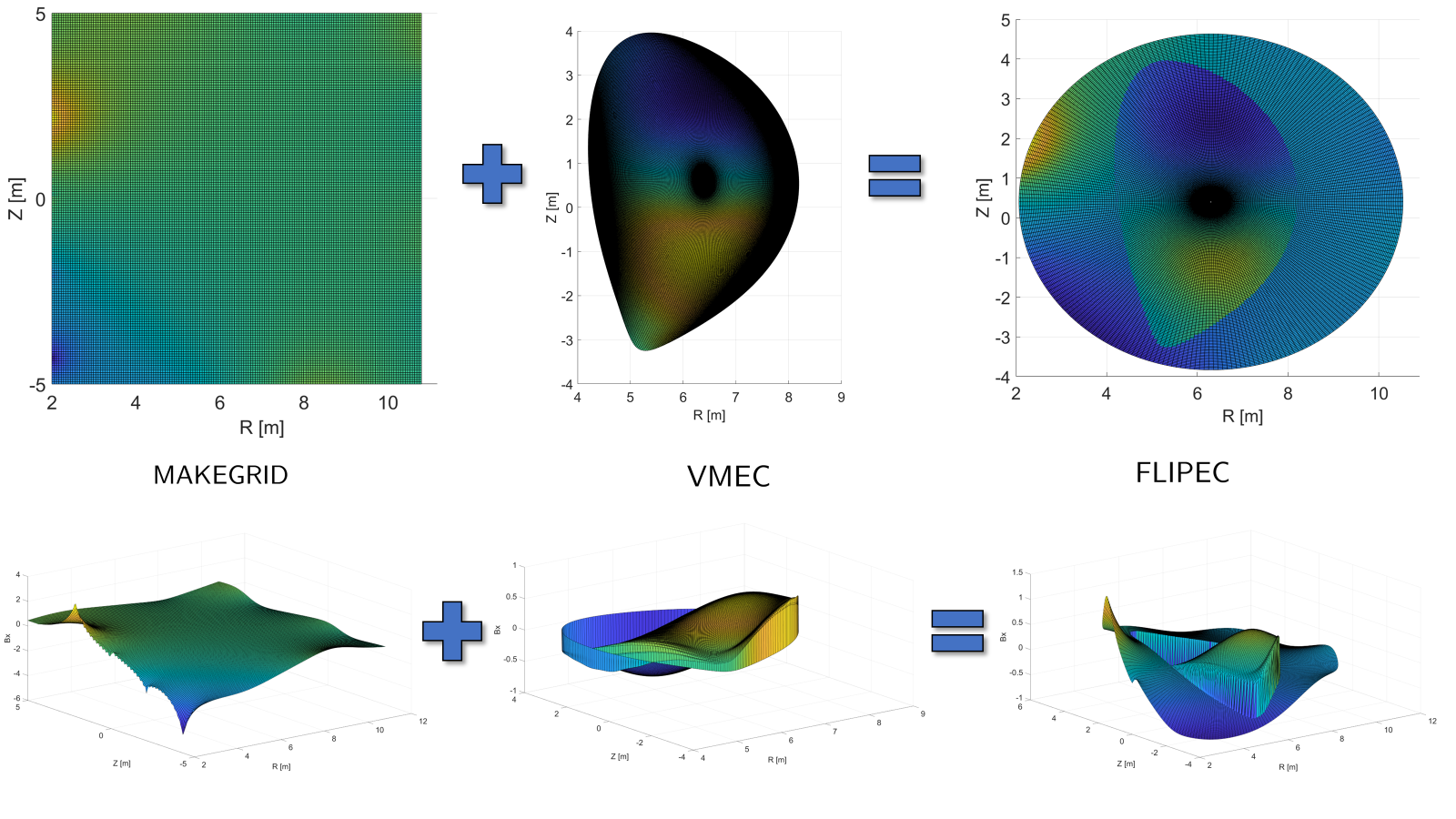}
    \caption{\footnotesize{Generation of the initial solution for FLIPEC (upper and lower row show the same from different angles). MAKEGRID and VMEC's contributions are interpolated and added to make FLIPEC's initial solution. This example shows $B_x$ calculated for ITER.}}
    \label{fig:14}
\end{figure}

This is perhaps better explained visually as shown in figure \ref{fig:14}. MAKEGRID provides the vacuum field created by the external coils and has a uniform square grid which uses Cartesian coordinates \cite{D.A.}. VMEC provides a fixed-boundary no-flow equilibrium solution. Thus, its boundary is given by the shape of the plasma and has a non-uniform grid, which uses VMEC coordinates $(s,u,v)$ \cite{VMEC}. Lastly, FLIPEC has a non-uniform grid with a shape decided by the user, as depicted in figure \ref{fig:5} \cite{Torija2}. In figure \ref{fig:14}, a simple example with a circular contour using cylindrical coordinates is presented. 

FLIPEC's grid lies between VMEC and MAKEGRID in size, and its points are different from the other two. This means that the values of all magnitudes need to be interpolated from both MAKEGRID and VMEC to FLIPEC's grid. This was initially done in MATLAB due to the ease-of-use of its preprogrammed interpolation routines. Specially interpolating from VMEC's grid is specially challenging due to its coordinates and the fact that the grid is non-uniform.

During the translation of this module from MATLAB to Fortran, I was provided with an interpolation subroutine which was useful to interpolate from MAKEGRID to FLIPEC. However, it proved useless for VMEC's grid. Thus, I had to write my own interpolation subroutine capable of properly interpolating VMEC's data to FLIPEC's grid. 

Once VMEC's data is interpolated, I use MAKEGRID's data to fill FLIPEC's grid, as depicted in figure \ref{fig:14}. In the figure, it is easy to see how the whole process essentially consists of taking a circular slice of the first square grid and modifying the inner section associated with the plasma.

Later in the project, we decided to study the rotation reversal reported in KSTAR \cite{kstar1, kstar2}. This is a phenomenon where the core plasma spins in one direction and the edge spins in the opposite, as shown in figure \ref{fig:15}. We were looking for a functional form that allowed us to control separately the core and edge speeds, plus the point where the flow changes direction and the derivative there. Thus, I designed the following piece-wise function:

\begin{equation}
    M_t^{c_s}(\psi)=\left\{
    \begin{array}{ccc}
        M_{t_{max}}^{c_s} & if & \psi>\frac{\pi}{2c}+\psi_0\\
        \frac{M_{t_{max}}^{c_s}-M_{t_{min}}^{c_s}}{2} sin[c\;(\psi-\psi_0)]+\frac{M_{t_{max}}^{c_s}+M_{t_{min}}^{c_s}}{2} & if & -\frac{\pi}{2c}+\psi_0 < \psi <\frac{\pi}{2c}+\psi_0\\
        M_{t_{min}}^{c_s} & if & \psi<-\frac{\pi}{2c}+\psi_0\\
    \end{array}.
    \right.
\label{array}
\end{equation}

Here, $M_{t_{min}}^{c_s}$ is the speed in the core, $M_{t_{max}}^{c_s}$ is the speed in the edge region, $\psi_0$ is the reversal point and $c$ is the slope in this point. Using a piece-wise function with a sine function allows for easy tailoring of the profile and provides a continuous and differentiable function, as depicted in figure \ref{fig:15}.

\begin{figure} [H]
    \centering
    \includegraphics[width=0.65\textwidth]{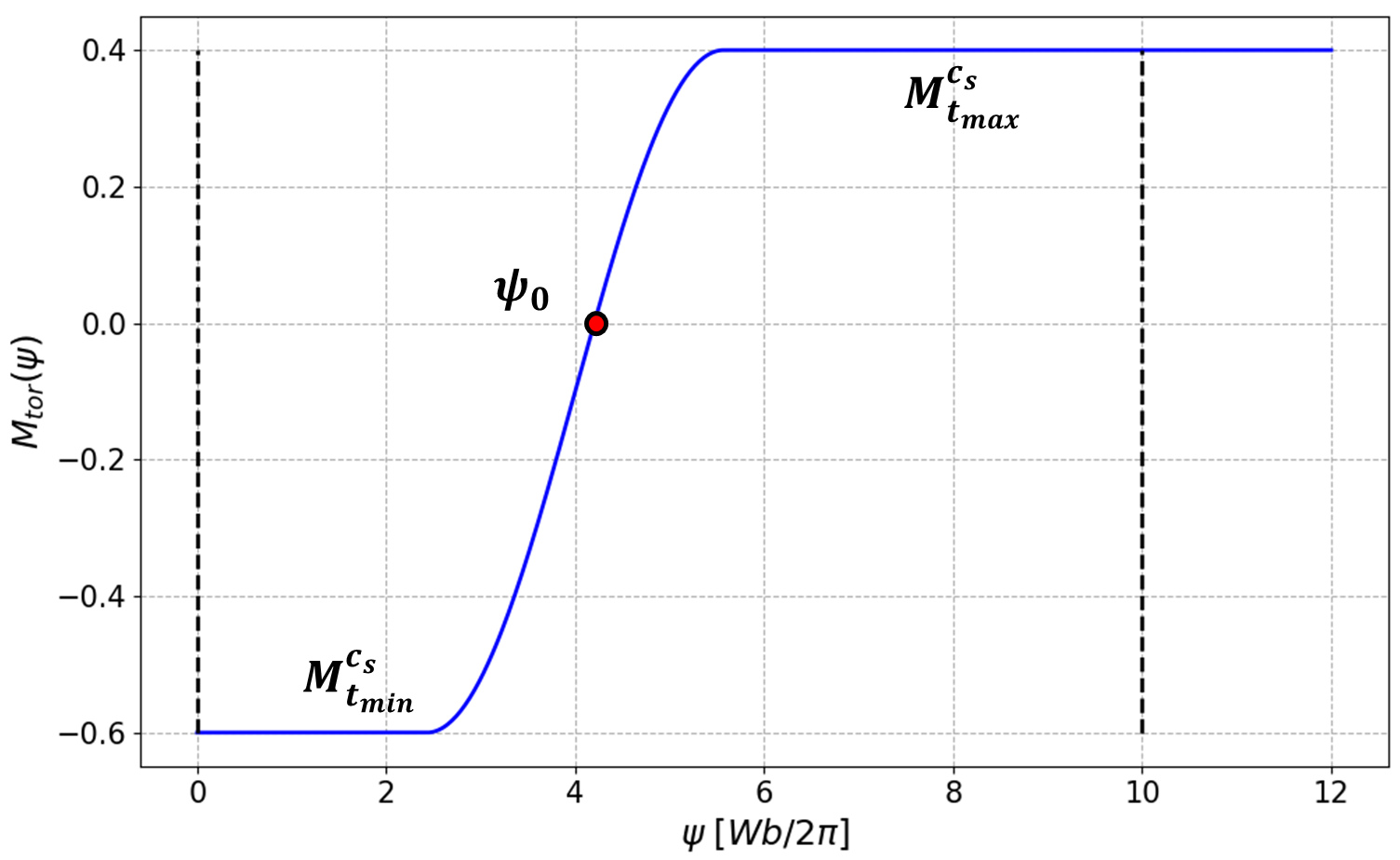}
    \caption{Rotation reversal toroidal Mach number profile.}
    \label{fig:15}
\end{figure}

I would like to point out that, within the ideal MHD framework in which FLIPEC operates, the direction of the toroidal flow is irrelevant since the centrifugal force will be shown to depend on the square of the velocity and collisions or viscous effects are neglected. Nevertheless, since the flow becomes zero at one point, this profile should have at least one flux surface which is aligned with the pressure surfaces. The aim of introducing this profile is to study the intrinsic rotation observed in tokamaks and the foreseeable impact of this in helping control the radial position of the X-point.

Lastly, I also contributed to including pressure anisotropy capabilities to the code. This process entailed not only computational but also theoretical and modelling work, and it has its own dedicated part in chapter 4.

\section{KSTAR specifications and initial solution}

\begin{multicols}{2}

KSTAR stands for "Korea Superconducting Tokamak Advanced Research", it is located in the city of Daejeon in South Korea. KSTAR currently holds the world record for the hottest and longest plasma discharge with 100 million Celsius, held for 48 seconds \cite{kstararticle}. Its main parameters are summarized in table \ref{table:3} \cite{kstardata1, kstardata2}.

Among its heating sources, KSTAR includes neutral beam heating up to $8\; MW$, ion cyclotron heating up to $6 \;MW$, lower hybrid heating up to $1.5 \;MW$ and electron cyclotron heating up to $0.5\;MW$ \cite{kstardata1, kstardata2}. The neutral beam heating in KSTAR induces strong toroidal flows when operating in H-mode and Ohmic L-mode \cite{kstar1,kstar2}. Poloidal flows are negligible in this tokamak, and for this reason our research focused solely on purely toroidal flows.

\columnbreak
\null \vfill
\begin{table}[H]
\centering
\begin{tabular}{||c c ||} 
 \hline
 \footnotesize{Parameter}& \footnotesize{Value} \\ [0.5ex] 
 \hline\hline
 \footnotesize{Major radius, $R$} & \footnotesize{1.8 m}  \\ 
 \footnotesize{Minor radius, $a$} & \footnotesize{0.6 m} \\
 \footnotesize{Toroidal magnetic field, $B_t$} &  \footnotesize{3.5 T} \\
 \footnotesize{Heating power, $P_{heating}$} & \footnotesize{14 MW}\\
 \footnotesize{Plasma current, $I_p$} & \footnotesize{2 MA}\\[1ex] 
 \hline
\end{tabular}
\caption{KSTAR characteristics}
\label{table:3}
\end{table}

\end{multicols}

Thanks to the collaboration between Universidad Carlos III de Madrid, KSTAR and ITER, I was granted access to KSTAR data. Firstly, information about the external coils, the limiter wall and the vessel was provided as we display in figure \ref{fig:19}. This is crucial information since FLIPEC's computational domain needs to be inside the out-of-vessel poloidal coils (as discussed in section 2.4). Thus, thanks to the data provided by KSTAR, the team in Universidad Carlos III was able to generate the initial solution displayed in figure \ref{fig:20} using VMEC and MAKEGRID. The density is given in arbitrary units. Note that the blue circle delimiting the computational domain lies within the external coils. Furthermore, we plotted the limiter walls on top of the initial solution in order to check that the solution is realistic. FLIPEC has the capability of calculating the X-point for a given solution, and so we also represented its position in figure \ref{fig:20} with a red dot. I would like to point out that this initial solution has a small discontinuity at around $(1.35\;m,-0.4\;m)$. For this reason, we decided to run a simulation with no flow in order to have a better reference case before introducing flows.

\begin{multicols}{2}

\begin{figure} [H]
    \centering
    \includegraphics[width=0.5\textwidth]{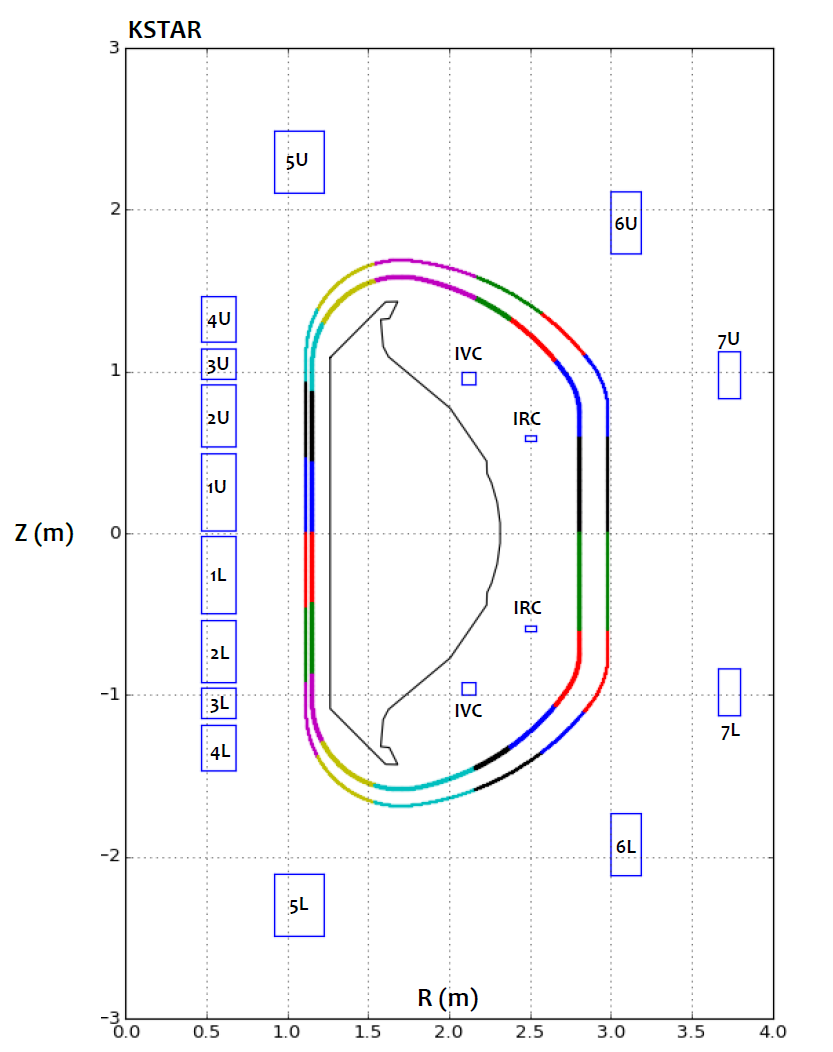}
    \caption{\footnotesize{KSTAR schematic displaying the poloidal field coils, the limiter wall in black and the inner and outer vessel walls. Image provided by the KSTAR team.}}
    \label{fig:19}
\end{figure}

\columnbreak

\begin{figure} [H]
    \centering
    \includegraphics[width=0.5\textwidth]{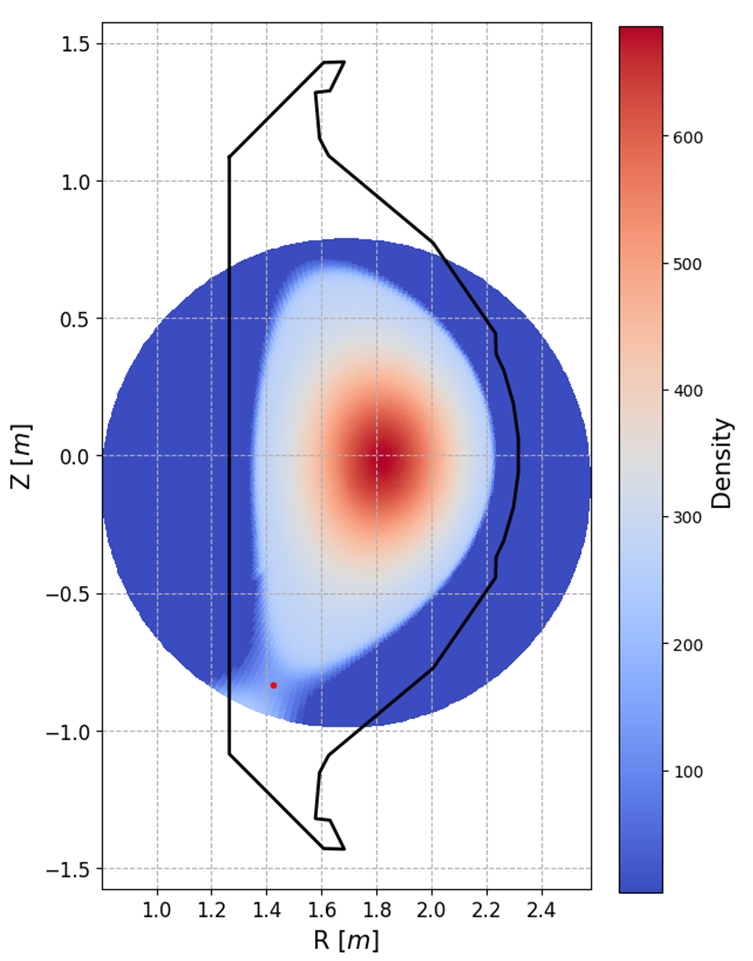}
    \caption{\footnotesize{KSTAR initial solution. In black the limiter wall and in red the position of the X-point.}}
    \label{fig:20}
\end{figure}

\end{multicols}

Lastly, when it comes to the flows, a profile for the toroidal sonic Mach number $M_t^{c_s}$ needs to be provided. Thanks to the information provided by the KSTAR team, an EFIT reconstruction showed the profile of the flow to be approximately flat with a steep drop at the edge of the plasma (regretfully, I cannot show the results since we do not have publishing permission from KSTAR). For this reason, I decided to use the gaussian fall ('gf') (shown in figure \ref{fig:4}) as the default profile for the simulations. Probably due to a resonance between the NBI and the plasma, KSTAR reaches unusually large values of toroidal flows. We know the Mach number can go as high as $M_t^{c_s}=0.7$ thanks to KSTAR team. Thus, our simulations will start from no flow and go up to this reference value. Finally, typical values for the density and the toroidal sonic Mach number are around $n=4\cdot 10^{19} m^{-3}$ and $c_s=447 km/s$. 

Let us emphasize that KSTAR has been chosen because, beyond academic interest, it is the only tokamak to report such strong toroidal flows and also intrinsic rotation. This makes it a suitable study subject for FLIPEC since any results can be later compared with experimental results.

\section{Tuning FLIPEC for KSTAR}

As explained in section 2.4, in order to run FLIPEC on free-boundary, the vertical stabilization scheme needs to be used. This scheme given by expression \ref{verticalstabilization} has $C_Z$ as its control knob. The value of this knob needs to be tailored to the specific initial solution, since it is not automatic. If the value is too low, the vertical instability will still develop, leading to a solution like the one on the left of figure \ref{fig:16} where the plasma fell out of the computational domain. Since this is still a solution to the equations, FLIPEC will converge at some point, even though the situation is unrealistic.

\begin{figure} [H]
    \centering
    \includegraphics[width=0.85\textwidth]{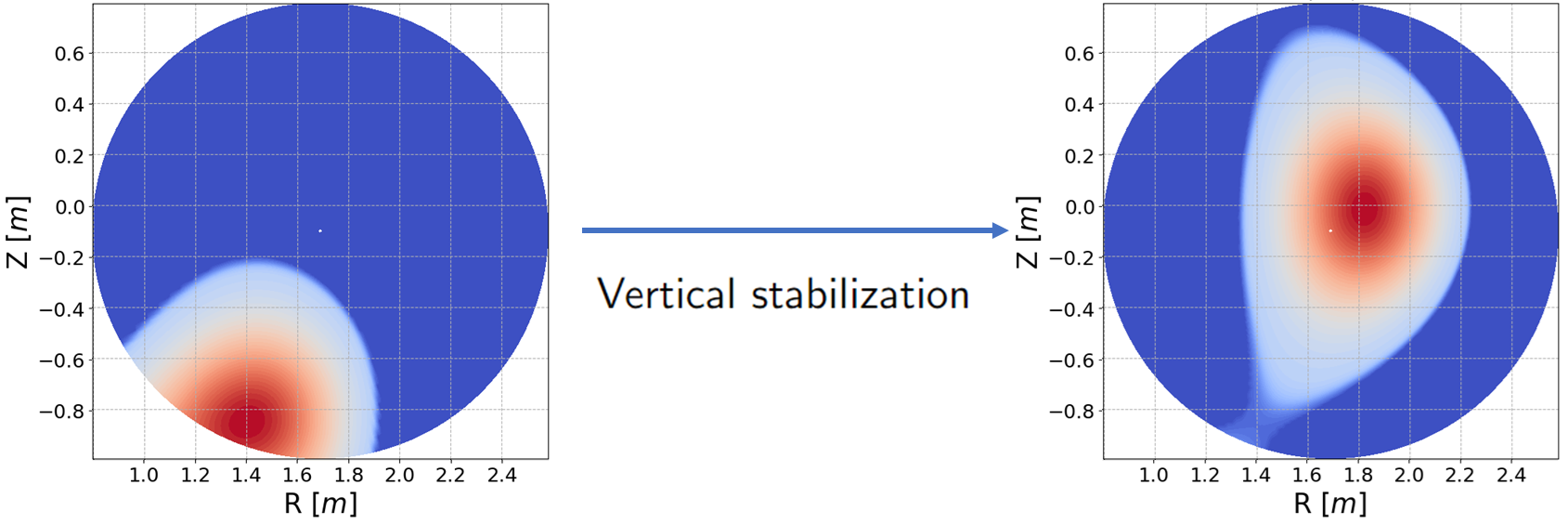}
    \caption{\footnotesize{Tuning vertical stabilization scheme for KSTAR. Left: $C_Z$ was set too low, the plasma left the computational domain. Right: $C_Z$ was properly adjusted, vertical instability was prevented.}}
    \label{fig:16}
\end{figure}

\begin{multicols}{2}

After some trials, I was able to fine tune the value of $C_Z$ to the KSTAR initial solution. For this, I ran simulations without flow ($M_t^{c_s}=0$) changing the value of $C_Z$ until I reached $C_Z=1.5$, for which I obtained the solution on the right of figure \ref{fig:16}.

In order to check that the vertical stabilization scheme was properly adjusted, I used one of the images produced as an output of FLIPEC which compares the computed solution with the initial one. In figure \ref{fig:17}, the blue dotted lines show the initial solution, while the black solid lines show the computed solution. Visual inspection is enough to see that the vertical displacement is properly controlled by the scheme. 

The vertical stabilization scheme only needs to be tuned at the beginning, and then it remains the same throughout all other simulations in this project.

Subsequently, the current targeting scheme also needed to be tuned for the case of KSTAR. This scheme is regulated by expression \ref{currentcontrol} and has four control knobs: target current, current tolerance, error tolerance and $C_{I_p}$. 

\columnbreak

\begin{figure} [H]
    \centering
    \includegraphics[width=0.48\textwidth]{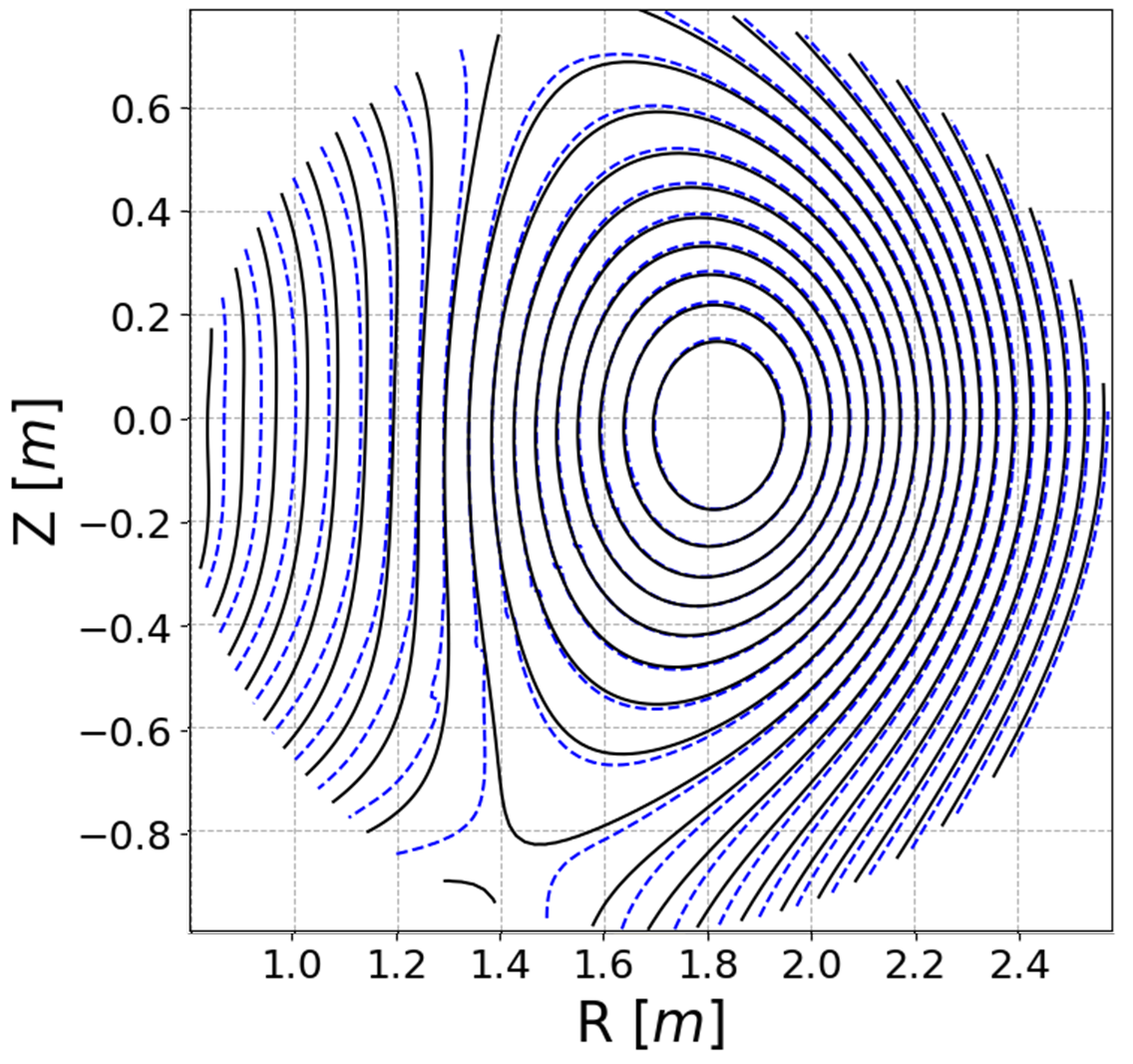}
    \caption{\footnotesize{Vertical stabilization check. Blue: initial solution $\psi_0$. Black: FLIPEC's solution $\psi$.}}
    \label{fig:17}
\end{figure}

\end{multicols}

Firstly, the target value for the current was set to $I_p=664328.31 A$, which was the result for FLIPEC's Mach-0 solution. The initial solution presented in figure \ref{fig:20} showed $I_p=621706.26 A$ instead. We decided to use FLIPEC's solution as our reference for current control since the initial solution has a small discontinuity as explained in the previous section. Secondly, the current tolerance decides the maximum accepted deviation from the target value. This range is depicted in figure \ref{fig:18} left, and it was set to $1\%$.

The error tolerance decides at which point during convergence the scheme is activated. This tolerance is depicted by the black line in figure \ref{fig:18} right. This threshold needs to be set low enough because the error sometimes oscillates and increases during the convergence process \cite{Torija2}. Had we chosen $10^{-5}$, the scheme would have been activated for the second time before iteration $200$, where the convergence was still not on 'free-fall'. After performing several tests, I saw that $10^{-6}$ was low enough.

Lastly, $C_{I_p}$ regulates the strength of the scheme. When the convergence process on the right reaches the threshold, the program checks that the current on the left is within its own threshold. If it is not the case, the scheme is activated, which increases the current and takes the convergence process back by a few orders of magnitude. The strength of each of these 'jumps' of the current is regulated by $C_{I_p}$ and needs to be tailored to each specific simulation. If set too high, the convergence can experience problems, specially if the current goes above the target value. If set too low, the convergence process will become very long, since many corrections will be needed. 

\begin{figure} [H]
    \centering
    \includegraphics[width=0.95\textwidth]{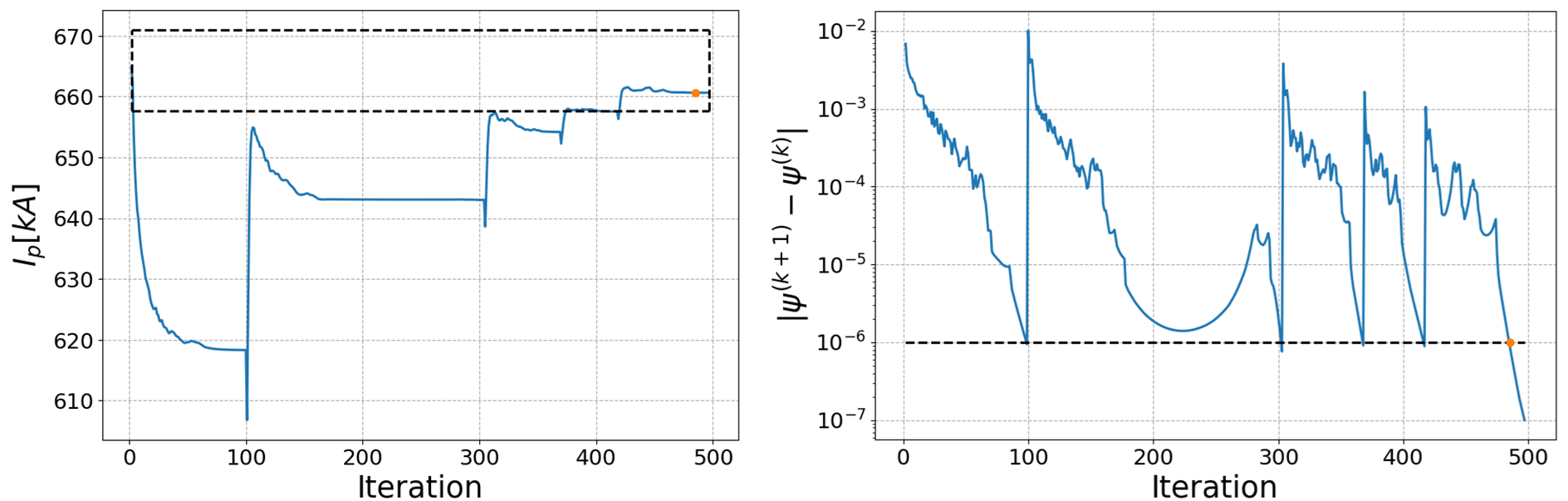}
    \caption{\footnotesize{Tuning current control scheme for KSTAR. Left: plasma current evolution. Right: error evolution.}}
    \label{fig:18}
\end{figure}

Figure \ref{fig:18} shows a case with $M_t^{c_s}=0.6$ where the constant was set to $C_{I_p}=1.5$, which managed to control the current after four adjustments of the scheme. The orange dot shows the iteration where the scheme checks that the current is within the tolerance and lets the program converge freely until the overall convergence tolerance of $10^{-7}$ is reached.

\section{Toroidal force balance}

In this section, I present a simple model for the plasma force balance in a tokamak under the presence of toroidal flows. It is an extension from the one that Freidberg presents in \textit{Plasma physics and fusion energy} chapter 11 \cite{Freidberg}.

Let us start with the momentum equation \ref{momentum2}. The convective term in the case of a purely toroidal flow ($\vec{v}=v_\phi \vec{u}_\phi$) can be expanded using \ref{directionalderivative} giving an expression for the centrifugal force:

\begin{equation*}
    -\rho (\vec{v}\cdot \nabla)\vec{v}=\rho \frac{v_\phi^2}{R}\vec{u}_R
\end{equation*}

and it will always point outwards, as one would expect. Moreover, the Lorentz force can be separated into two different contributions using \ref{directionalderivative2}

\begin{equation*}
    \vec{J} \times \vec{B} = \frac{1}{\mu_0} (\nabla \times \vec{B})\times \vec{B}= -\frac{1}{2\mu_0}\nabla B^2 + \frac{1}{\mu_0} (\vec{B}\cdot \nabla) \vec{B},
\end{equation*}

which are the magnetic pressure and the magnetic tension, respectively. The magnetic pressure points radially outwards due to the gradient of the toroidal field. On the other hand, the magnetic tension tends to point towards the center of the plasma, trying to flatten the field lines. Thus, the momentum equation yields

\begin{equation}
    0=-\nabla p-\frac{1}{2\mu_0}\nabla B^2+\frac{1}{\mu_0} (\vec{B}\cdot \nabla) \vec{B}+\rho \frac{v_\phi^2}{R}\vec{u}_R
    \label{forcedensitybalance}
\end{equation}

where the force balance is achieved along with the pressure gradient, which points outwards from the center of the plasma. Figure \ref{fig:7} depicts this force balance for an arbitrary point in both a case without and with toroidal flow. The magnetic pressure is not completely horizontal, but here I focus on its main component. Note that in \ref{fig:7} a), the pressure gradient is perpendicular to the flux surfaces since the pressure is a flux function ($p=p(\psi)$). However, in \ref{fig:7} b), the introduction of flows makes the pressure and flux surfaces be no longer aligned, forcing the pressure gradient to be more vertical in the example.

\begin{figure} [H]
    \centering
    \includegraphics[width=0.8\textwidth]{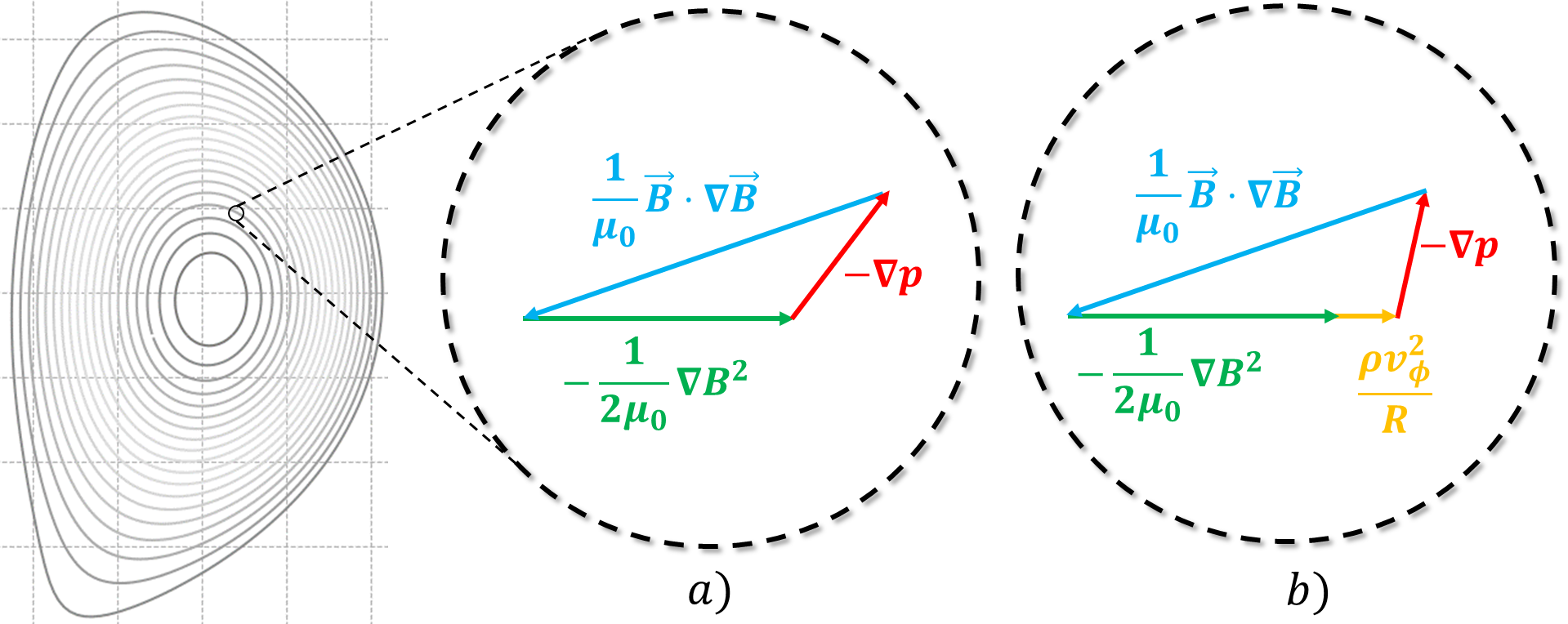}
    \caption{\footnotesize{Force density balance for a point in the plasma. a) Stationary case: pressure gradient (red), magnetic tension (blue) and magnetic pressure (green). b) Toroidal flow: the centrifugal force (yellow) modifies the pressure gradient.}}
    \label{fig:7}
\end{figure}

So far, we have discussed the force density balance. We will now consider a circular plasma of radius $a$ centered around $R_{center}$. In order to study the total force balance, integration over the whole volume needs to be performed

\begin{equation}
    \int \vec{u}_R \cdot [-\nabla p+\vec{J}\times \vec{B} -\rho (\vec{v}\cdot \nabla) \vec{v}] \,\vec{dr}=0
    \label{integration}
\end{equation}

where $\vec{dr}=2\pi R r dr d\theta$ for a toroidal geometry (assuming a circular cross section). We also multiply times $\vec{u}_R$ to focus on the radial force balance. Freidberg also uses the large aspect ratio approximation in his calculations \cite{Freidberg}.

\begin{multicols}{2}

The pressure gradient turns into what is known as the tire tube force. A simple explanation is as follows. Due to the toroidal geometry, the inner surface of the torus, in yellow in figure \ref{fig:8}, is smaller than the external one, in blue. Thus, if the pressure is considered to be the same throughout the wall, this difference in area will lead to a net outward force: the tire tube force $F_p$.

Performing the integration in \ref{integration} of the pressure gradient, Freidberg reaches:

\begin{equation*}
    \text{Tire tube force}: \; \; F_p=2\pi^2 a^2 \langle p\rangle
\end{equation*}

which has a dependency on the radius of the plasma $a$ and the average pressure.

\columnbreak

\begin{figure} [H]
    \centering
    \includegraphics[width=0.5\textwidth]{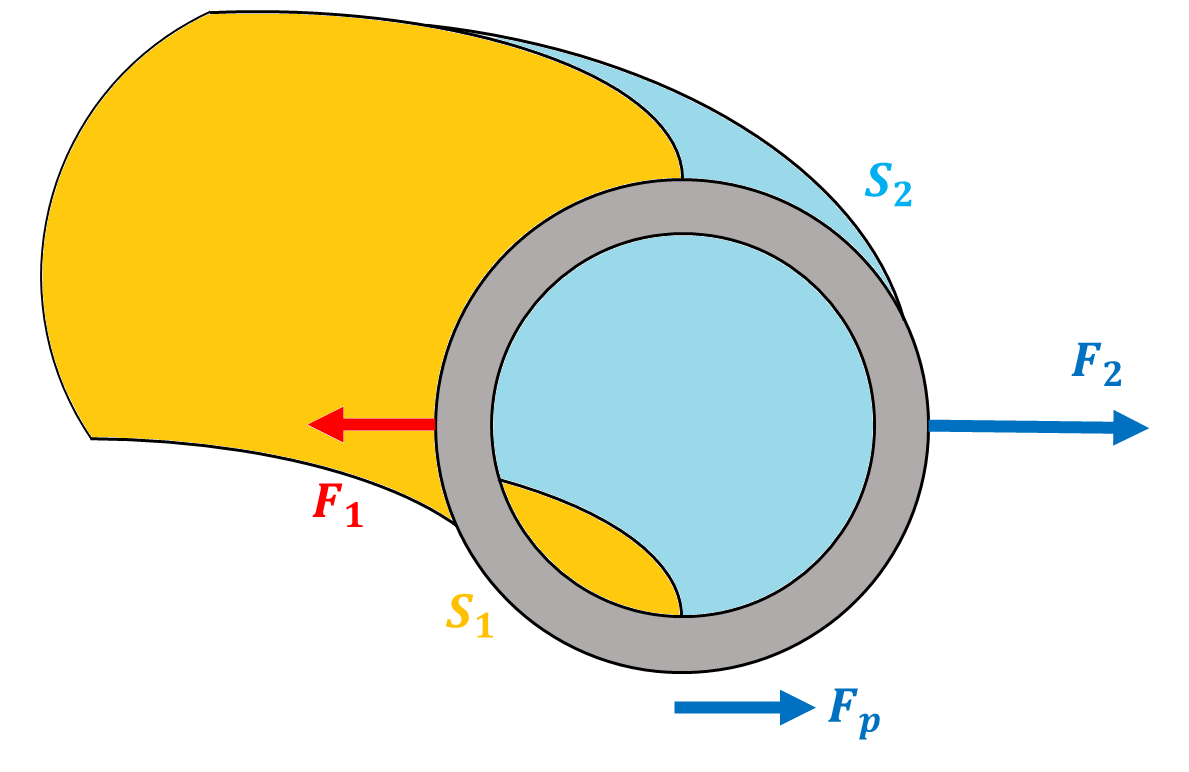}
    \caption{Tire tube force.}
    \label{fig:8}
\end{figure}

\end{multicols}

Then, in order to capture the effect of toroidal geometry, the magnetic field is assumed to be given by

\begin{equation*}
    \vec{B}=\frac{R_0}{R}B_\phi (r) \vec{u}_\phi + \frac{R_0}{R} B_\theta (r) \vec{u}_\theta + B_v \vec{u}_z,
\end{equation*}

where $B_\phi$ is the toroidal field, $B_\theta$ is the poloidal field and $B_v$ is the vertical field. This expression lets us write the Lorentz force as

\begin{equation*}
    \vec{u}_R \cdot \vec{J} \times \vec{B}=-cos \theta \left[\frac{R_0^2}{R^2}\frac{\partial}{\partial r}\left(\frac{B_\phi^2}{2\mu_0}\right)+\frac{R_0}{R}\frac{B_\theta}{\mu_0 r}\frac{\partial}{\partial r}\left(\frac{R_0}{R}r B_\theta \right) \right] - \frac{B_v}{\mu_0 r}\frac{\partial}{\partial r}\left(\frac{R_0}{R}r B_\theta \right).
\end{equation*}

Note that the $\vec{J}\times\vec{B}$ term unfolds into three different contributions. The first two turn into the 1/R force and the hoop force, respectively. The third contribution is due to a vertical magnetic field and is the one that achieves the force balance, as we will see.

The 1/R force $F_{B_\phi}$ comes from the magnetic pressure. Essentially, since the toroidal magnetic field decreases as 1/R, magnetic pressure pushes the plasma radially outwards as depicted in \ref{fig:9}. The expression for the 1/R force is on top of figure \ref{fig:9}, where $B_{\phi_a}$ is the toroidal field at the edge of the plasma and $\langle B_\phi \rangle$ is the mean value.

\begin{multicols}{2}

\begin{equation*}
    \text{1/R force}:\; \; F_{B_\phi}=2\pi^2 a^2 \left(\frac{B_{\phi_a}^2}{2\mu_0}-\frac{\langle B_\phi^2 \rangle}{2\mu_0}\right)
\end{equation*}

\begin{figure} [H]
    \centering
    \includegraphics[width=0.4\textwidth]{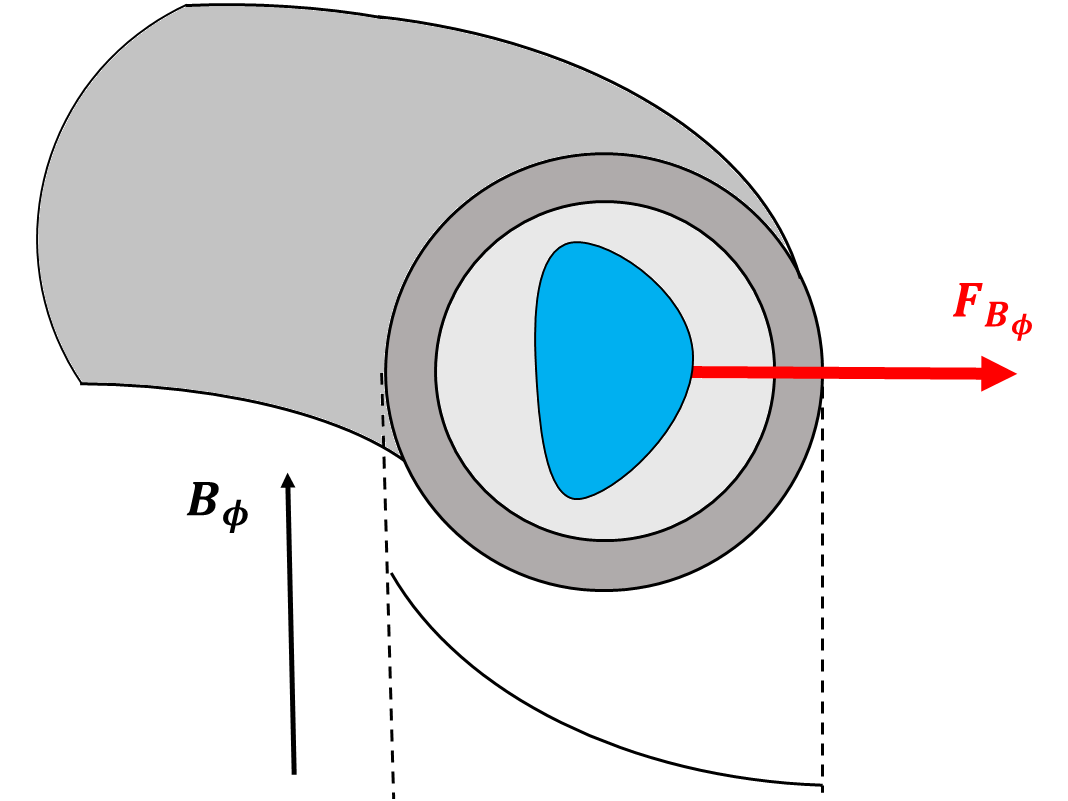}
    \caption{1/R force.}
    \label{fig:9}
\end{figure}

\columnbreak

\begin{equation*}
    \text{Hoop force}: \; \; F_I=2\pi^2 a^2 (l_i + l_e +2) \frac{B_{\theta_a}^2}{2\mu_0}
\end{equation*}

\begin{figure} [H]
    \centering
    \includegraphics[width=0.5\textwidth]{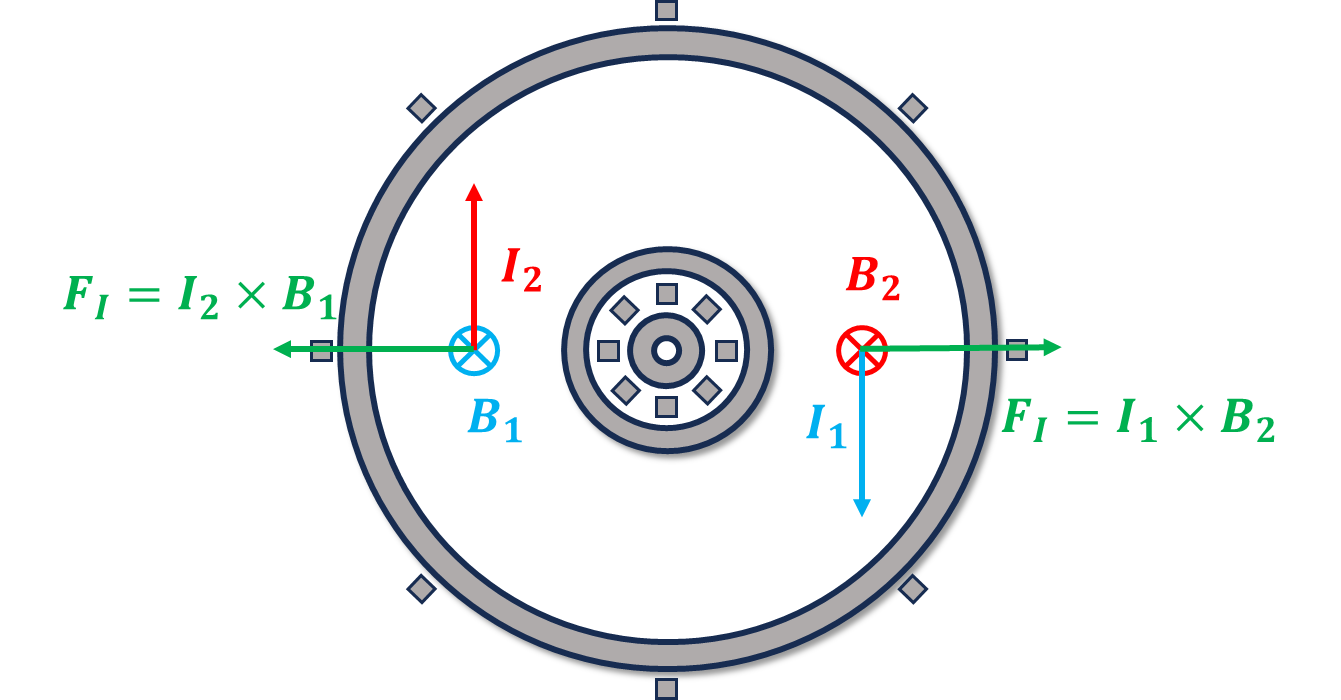}
    \caption{Hoop force.}
    \label{fig:10}
\end{figure}

\end{multicols}

On the other hand, due to the toroidal geometry, the toroidal current responsible for creating the poloidal field leads to the hoop force $F_I$. As seen from opposite sides of the torus, there are two currents running in opposite directions, which leads to a net outward force in the radial direction (as depicted in \ref{fig:10}). The expression for the hoop force is a little more complicated, since it involves the calculation of the inductance of the internal region where the plasma lies, and the external region with the vacuum. The expression on top of figure \ref{fig:10} is the final result, which involves the normalized internal and external inductances $l_i$ and $l_e$ and the edge poloidal field $B_{\theta_a}$. These inductances, as defined by Freidberg \cite{Freidberg}, are given by $l=2L/\mu_0R_0$, where the total inductance is $\frac{1}{2}L I^2 = \int \frac{B^2}{2\mu_0}d\vec{r}$. For typical plasmas $l_i\le 0.5$ and $l_e\approx 2.4$ \cite{Freidberg}.

\vspace{100pt}

\begin{multicols}{2}

\begin{figure} [H]
    \centering
    \includegraphics[width=0.38\textwidth]{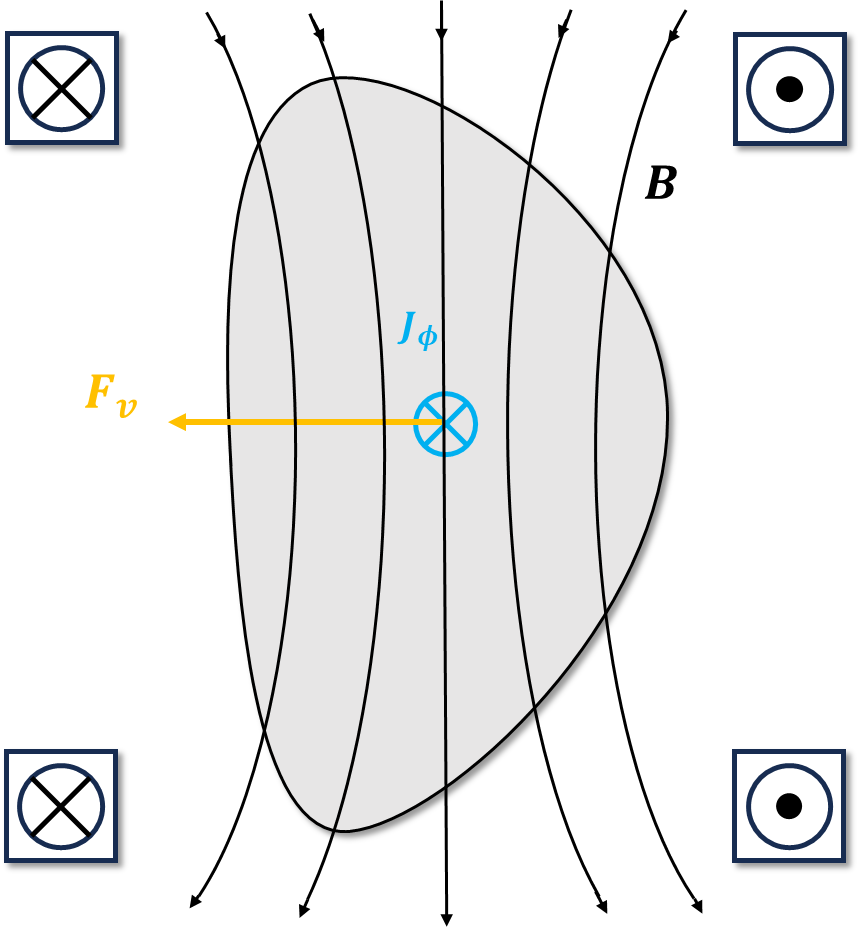}
    \caption{Vertical field force.}
    \label{fig:11}
\end{figure}

\columnbreak

In a stationary case, these three forces are balanced by introducing a vertical field. As depicted in \ref{fig:11}, along with the plasma current, the vertical field creates an inward force. The expression for the vertical field force $F_v$ is

\begin{equation*}
    \text{Vertical field force}: \; \; F_v=-\frac{4\pi^2 a  B_v B_{\theta_a}}{\mu_0}R_{center}
\end{equation*}

which involves the vertical field $B_v$, the poloidal field at the edge $B_{\phi_a}$, the radius $a$ and, for the first time, the radial position $R_{center}$. In this simple model where $B_v$ is considered uniform and constant, the vertical field force grows stronger if the plasma is displaced outwards, which means one can still achieve force balance after introducing the centrifugal force.

\end{multicols}

Only the centrifugal force $F_c$, depicted in figure \ref{fig:12}, remains. I will provide the derivation of this one since it is the only addition to the model. The integral \ref{integration} of the convective term in the case of toroidal flow yields

\begin{equation*}
    F_c=\int \vec{u}_R \cdot [-\rho (\vec{v}\cdot \nabla) \vec{v}] \,\vec{dr}=\int \vec{u}_R \cdot [\rho \frac{v_\phi^2}{R} \vec{u}_R ] \,\vec{dr}=\int \rho \frac{v_\phi^2}{R}  \,2\pi R r dr d\theta
\end{equation*}

\begin{equation*}
    F_c= 2\pi  v_\phi^2 \int \rho \, r dr d\theta=4\pi^2  v_\phi^2 \int_{0}^{a} \rho \, r dr
\end{equation*}

where a constant velocity profile has been assumed. For simplicity, we can also assume a constant profile for the density. The final expression for the centrifugal force is 

\begin{equation*}
    F_c=4\pi^2 a^2 \rho v_\phi^2
\end{equation*}

which we will rewrite in terms of the toroidal sonic Mach number since it is one of the input functions for FLIPEC as reflected in table \ref{table:1}

\begin{equation}
    \text{Centrifugal force}: F_c=4\pi^2 a^2 \rho c_s^2 (M_t^{c_s})^2.
    \label{centrifugalforce}
\end{equation}

The centrifugal force is proportional to the plasma density and depends quadratically on the speed of the flow.

From the force balance

\begin{equation*}
    F_p + F_{B_\phi} + F_I + F_c = F_v
\end{equation*}

we can reach an expression for the radial position of the plasma center $R_{center}$

\begin{equation*}
    R_{center}=\frac{B_{\theta_a}a}{4 B_v}\left[ \frac{2 \mu_0 \langle p \rangle}{B_{\theta_a}^2}+\frac{B_{\phi_a}^2-\langle B_\phi^2 \rangle}{B_{\theta_a}^2} + l_i + l_e + 2 \right] + \frac{2\pi a^2 c_s^2 \rho}{B_v I} (M_t^{c_s})^2
\end{equation*}

where the plasma current was introduced using the relation $I=2\pi a B_\theta /\mu_0$ \cite{Freidberg}. The first term can be thought of as the original location of the plasma $R_0$ before introducing the toroidal flow. Additionally, the factor in front of $M_t^{c_s}$ can be thought of as a proportionality constant, leading to

\begin{equation}
    R_{center}=R_0+C M_t^2
    \label{radialposition}
\end{equation}

with $C=2\pi a^2 c_s^2 \rho / B_v I$. This equation gives us the simple model of how the force balance depicted in figure \ref{fig:13} will be achieved by an outward displacement of the plasma. In our simulations we will maintain $B_v$, $\rho$ and $c_s$ fixed, thus, $C$ will be constant if there is some sort of proportionality between the cross-sectional area $\pi a^2$ and the plasma current.

\begin{multicols}{2}

\vspace{20pt}

\begin{figure} [H]
    \centering
    \includegraphics[width=0.48\textwidth]{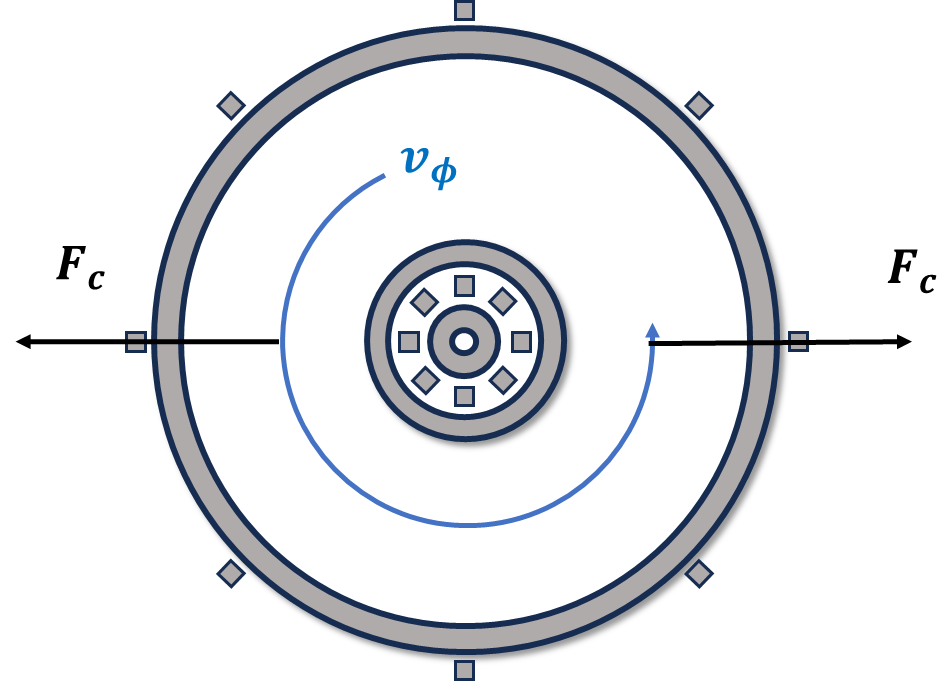}
    \caption{Centrifugal force.}
    \label{fig:12}
\end{figure}

\columnbreak

\begin{figure} [H]
    \centering
    \includegraphics[width=0.4\textwidth]{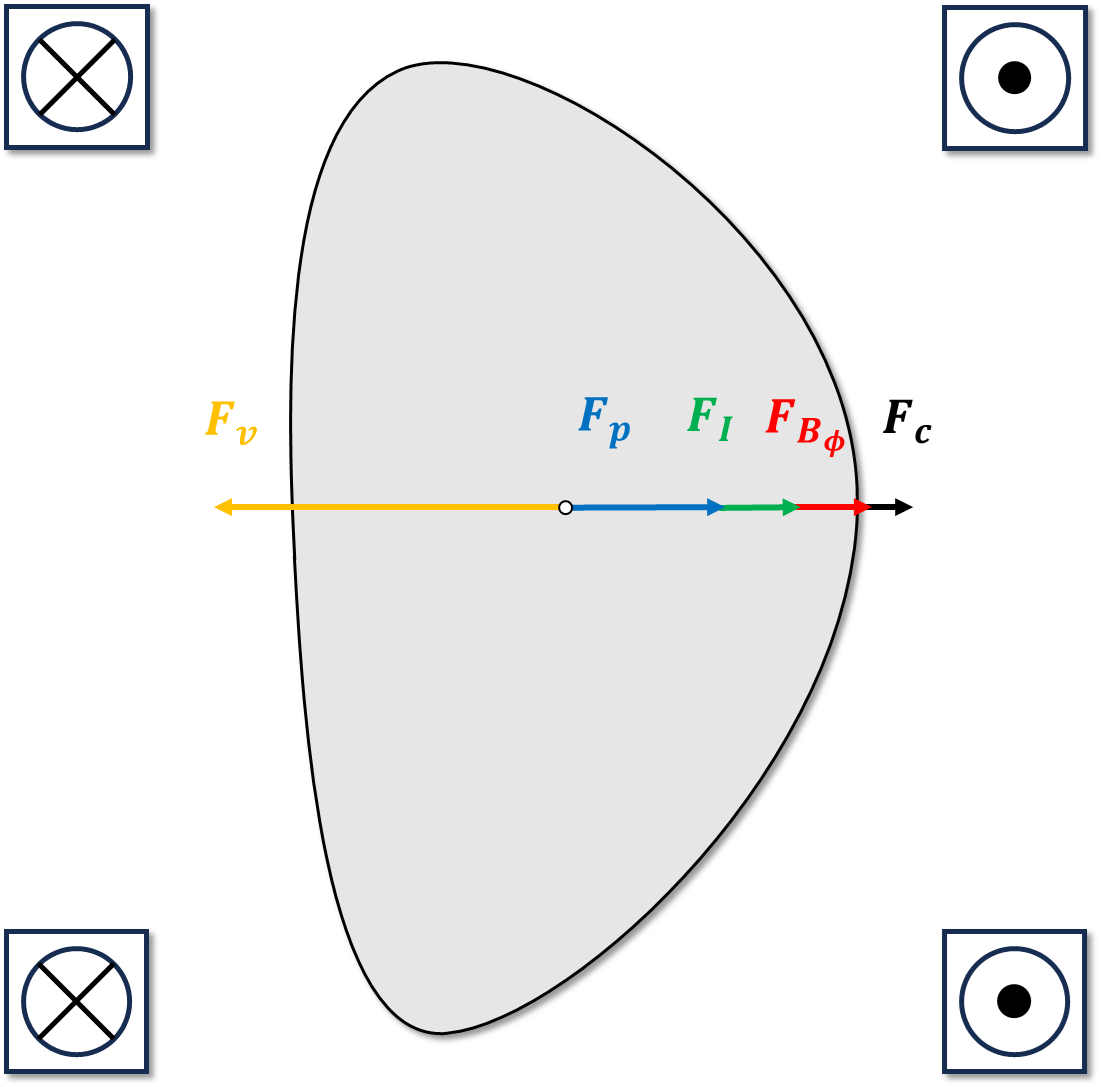}
    \caption{Radial force balance.}
    \label{fig:13}
\end{figure}

\end{multicols}

Lastly, I made an order of magnitude estimation of the constant $C$ in order to compare the later simulation results. For typical KSTAR values \cite{kstar1, kstardata1, kstardata2}:

$$
    \left.
    \begin{array}{ll}
        a=0.6 \; m \\
        c_s = 447000 \; m/s \\
        \rho = (1\sim 2)\cdot 1.67 \cdot 10^{-27} kg \cdot 4 \cdot 10^{19} m^{-3}\\
        I=664328 A\\
        B_v=0.1 \;T
    \end{array}
\right \}0.45\; m<C<0.9 \; m
$$

where we estimated for both hydrogen and deuterium fuel. 
\raggedbottom
\vspace{1000pt}

\section{Simulation results and discussion}

Using the initial solution presented in figure \ref{fig:20}, I performed simulations on FLIPEC ranging from $M_t^{c_s}=0$ to $M_t^{c_s}=0.75$ without (no c.c.) and with current control (c.c.) and always using the flat 'gf' profile from figure \ref{fig:4}. Then I ran simulations with different Mach profiles to study the dependency of the centrifugal force on density. Lastly, some simulations were performed using the new profile presented in figure \ref{fig:15} varying $c$ and $\psi_0$. The results of all simulations performed for this project are summarized in tables \ref{table:6}, \ref{table:7}, \ref{table:8} and \ref{table:9} in the appendix.

Let us start with some qualitative results. In the first place, an outward radial displacement of the plasma is observed along with a loss in volume and plasma current. Figure \ref{fig:22} shows how the plasma changes from the stationary case to a case with Mach 0.6. The maximum value of the density is bigger in the case with toroidal flow.

\begin{figure} [H]
    \centering
    \includegraphics[width=\textwidth]{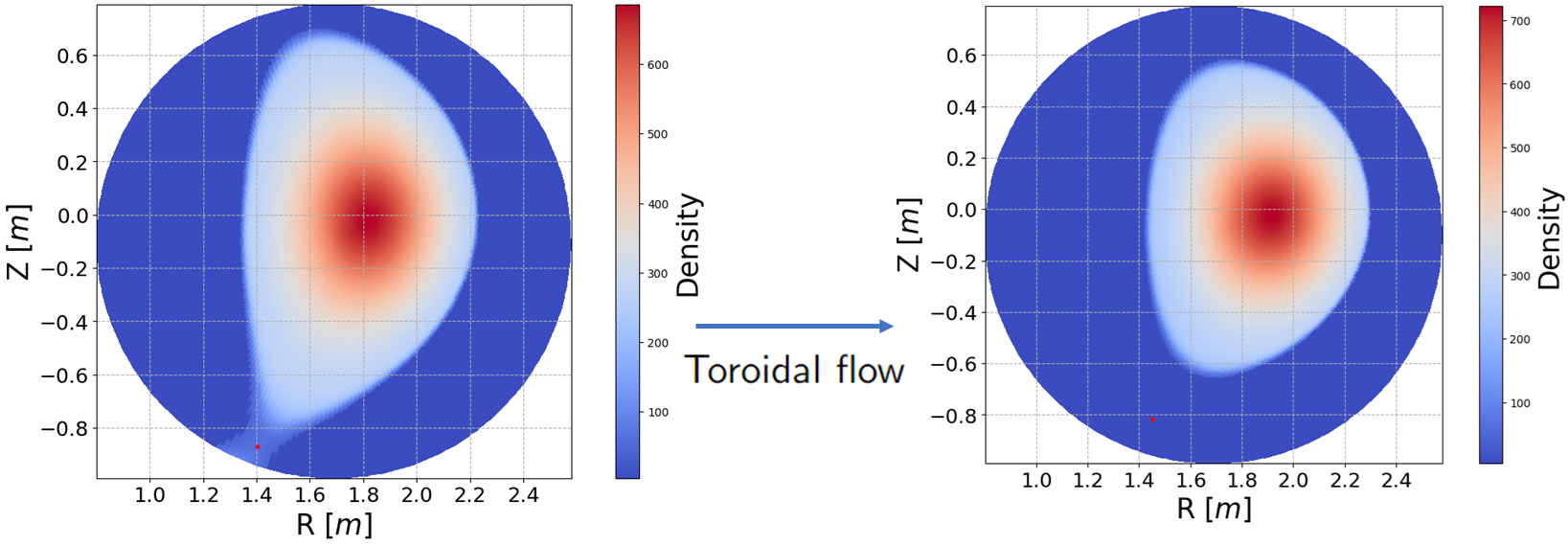}
    \caption{Effect of toroidal flow. Left: $M_t^{c_s}=0$. Right: $M_t^{c_s}=0.6$.}
    \label{fig:22}
\end{figure}

On the other hand, when current control is enabled, we see a recovery of volume and an increase in the maximum density of the plasma. This is displayed in figure \ref{fig:23}. Due to the $1\%$ tolerance we allowed on the current control scheme, the simulations up to Mach 0.2 did not need any control since the current loss was below the threshold.

\begin{figure} [H]
    \centering
    \includegraphics[width=\textwidth]{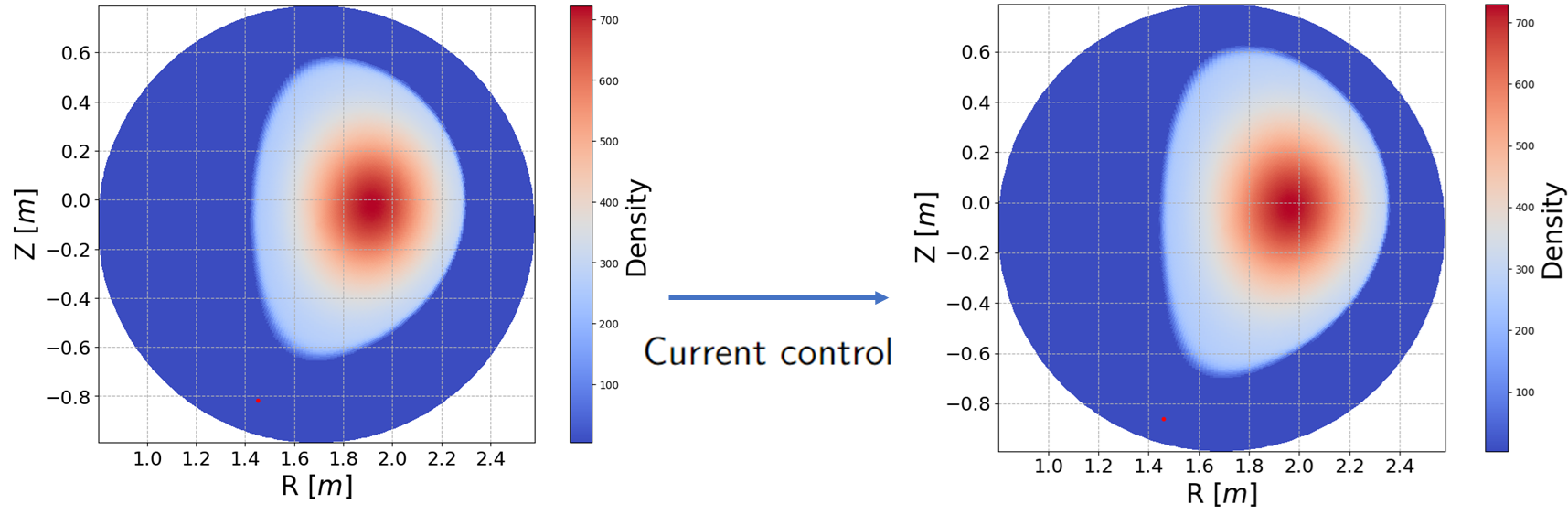}
    \caption{Effect of current control on a simulation with $M_t^{c_s}=0.6$.}
    \label{fig:23}
\end{figure}

As established in section 2.3, the pressure stops being a flux function when flows are introduced in the system. This effect can be observed in figure \ref{fig:38}. For the stationary case on the left, the black density surfaces align with the colored contours of $\psi$. This is better exemplified by the selected density surface in blue, which is perfectly aligned with the corresponding flux surface highlighted in white. On the contrary, the $M_t^{c_s}=0.6$ case on the right shows how the black contours are not aligned with the background and the example surfaces are misaligned.

\begin{figure} [H]
    \centering
    \includegraphics[width=0.8\textwidth]{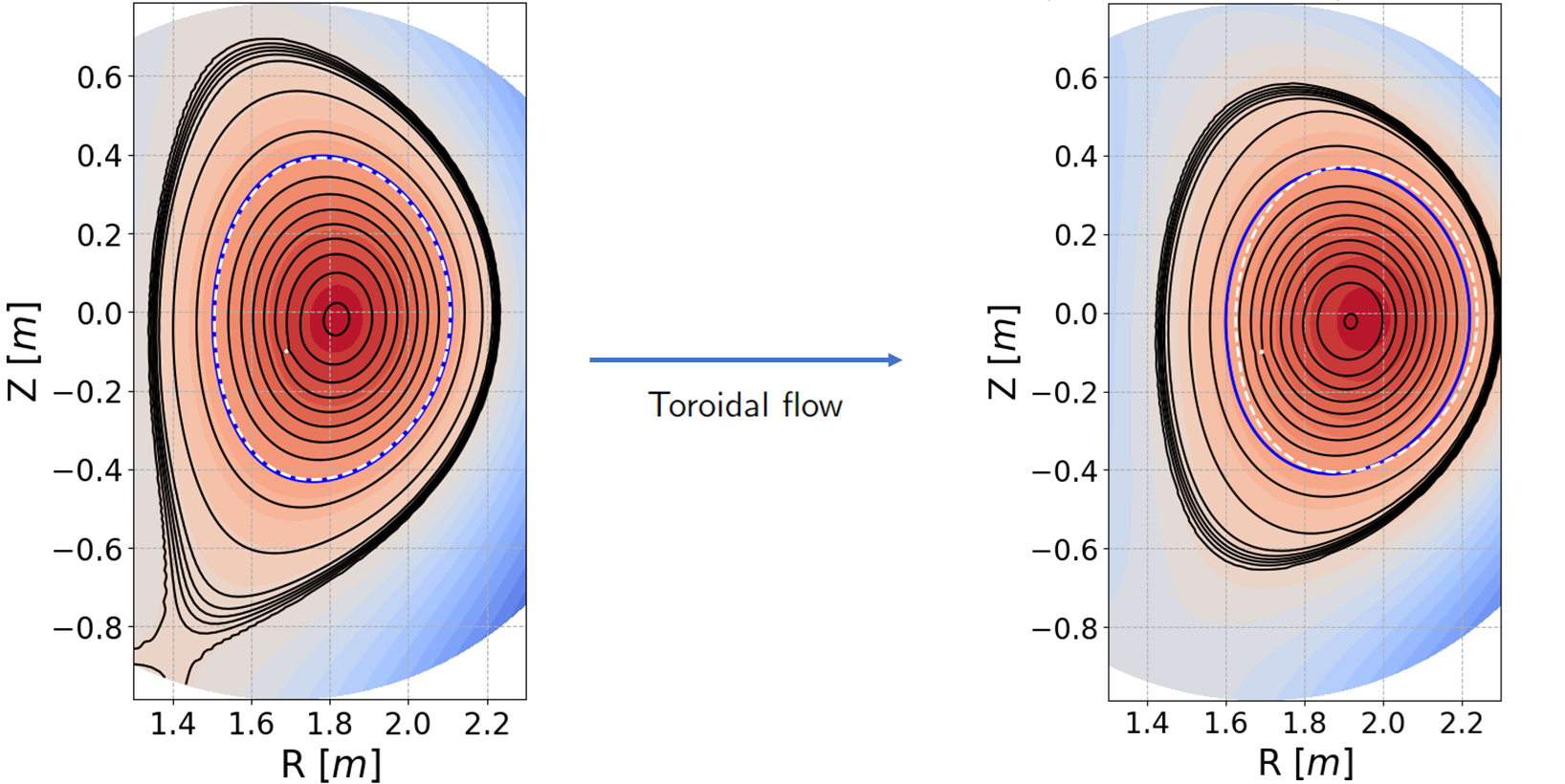}
    \caption{\footnotesize{Density surfaces (solid black) superimposed on top of the flux surfaces (colored) for $M_t^{c_s}=0$ (left) and $M_t^{c_s}=0.6$ (right). One specific density and flux surface is highlighted in solid blue and dashed white, respectively.}}
    \label{fig:38}
\end{figure}

Moving on to quantitative results, we first present the plasma current $I_p$ as a function of $M_t^{c_s}$. On figure \ref{fig:24} left, a strong decrease in $I_p$ is observed as the flow speed grows for the case without current control (no c.c.). On the contrary, the simulations with current control (c.c.) stay within the $1\%$ threshold even if losing some current. These results were to be expected based on previous use of FLIPEC \cite{Torija1}. We highlight the fact that, from $M_t^{c_s}=0.2$ onwards, the trend stays linear, but the current loss becomes steeper. We consider this is caused because the flow needs to reach a certain threshold before the centrifugal force presents a significant effect on the equilibrium. Thus, we see a "change of regime" where the centrifugal force becomes relevant somewhere around Mach 0.2 and 0.3. Nevertheless, work done by Torija et al. using FLIPEC \cite{Torija1} showed that this change of regime started closer to $M_t^{c_s}=0.4$ for the ITER baseline configuration. Thus, it seems to be dependent on machine characteristics.

\begin{figure} [H]
    \centering
    \includegraphics[width=0.9\textwidth]{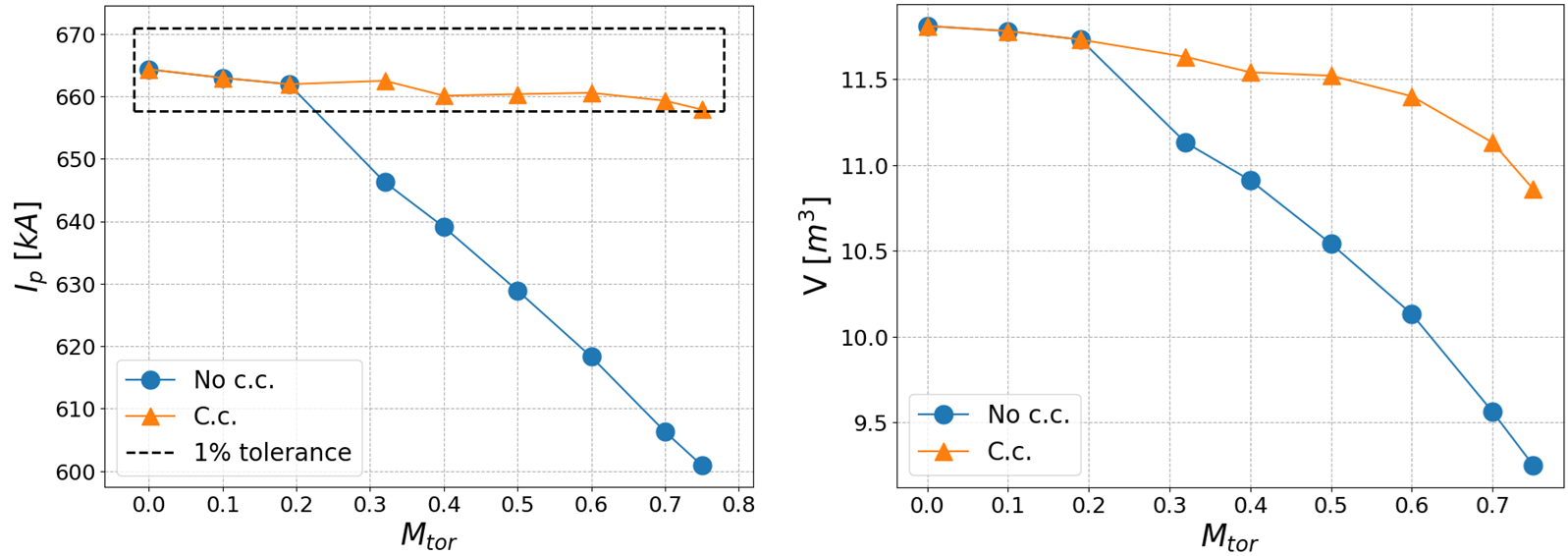}
    \caption{Plasma current (left) and volume (right) as a function of the toroidal Mach number.}
    \label{fig:24}
\end{figure}

Regarding volume, figure \ref{fig:24} right shows $V$ as a function of the Mach number. We see that increasing the flow speed causes the plasma to lose volume up to a $20\%$ in the Mach 0.75 case. Note crucially that, the change in regime we see for $I_p$ is also present here. The first three points follow a linear trend, which changes at $M_t^{c_s}=0.2$ to start decreasing faster. This volume loss can be avoided using current control, as we see in the results from the current control simulations. This is in accordance with what we expected based on the reasoning presented in section 2.5: loosing current will position the X-point closer to the core of the plasma, leading to a loss in volume.

Following this line of reasoning, I tried to think of the relation between $I_p$ and $V$. If one approximates the shape of the plasma as an ellipse, then its area is proportional to both its semiaxis: $A=\pi a b$. Loosing current brings the X-point closer to the center of the plasma linearly according to relation \ref{xpoint}, so one could approximate that the semi-major axis of the ellipse is proportional to the plasma current $a\propto I_p$. Thus, a current loss would lead to a linear decrease in the cross-sectional area of the plasma and therefore a linear decrease in volume. This is what we see in figure \ref{fig:25} for the case where the plasma evolves naturally without current control. The trend is very close to the linear fit. On the other hand, the simulations with current control seem to have a different but still linear trend. Nevertheless, it is hard to extract a clear conclusion in this case the final values for $I_p$ could change depending on the selected value for the threshold or $C_{I_p}$ in the current targeting scheme.

\begin{figure} [H]
    \centering
    \includegraphics[width=0.6\textwidth]{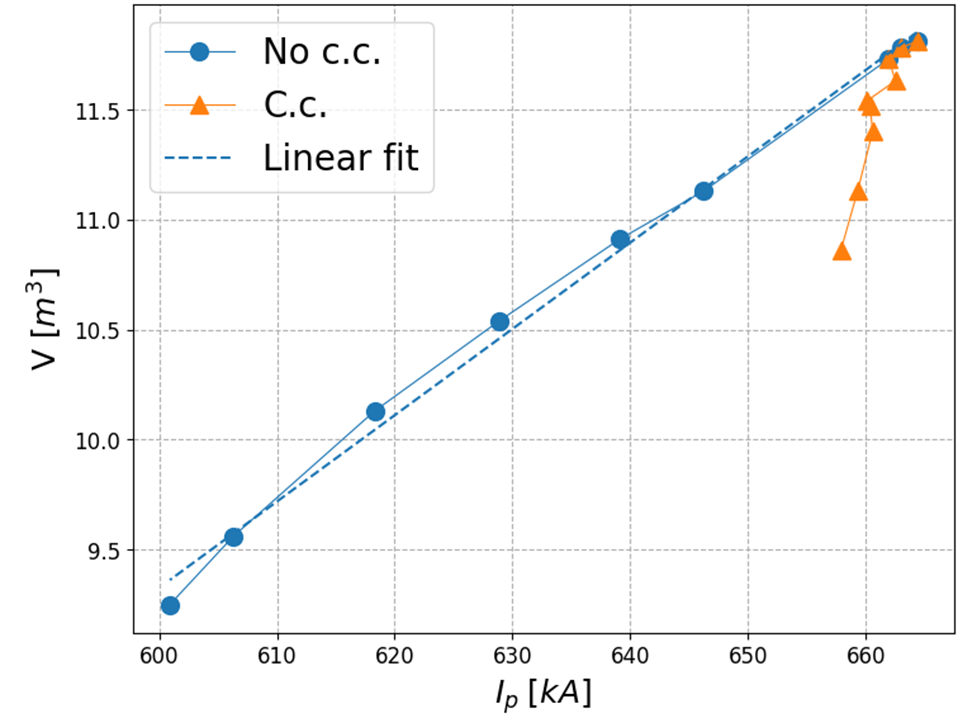}
    \caption{$V$ as a function of $I_p$.}
    \label{fig:25}
\end{figure}

Looking at the radial displacement of the plasma, I decided to plot the limiter wall of KSTAR on top of FLIPEC's solutions. This is because, as we showed in figure \ref{fig:16}, FLIPEC will still converge into a solution even if the plasma exits the computational domain partially, so we need to manually check if the plasma is still within the tokamak limits. Some examples are presented in figure \ref{fig:26}.

\begin{figure} [H]
    \centering
    \begin{subfigure}[b]{0.195\linewidth}
    \includegraphics[width=\linewidth]{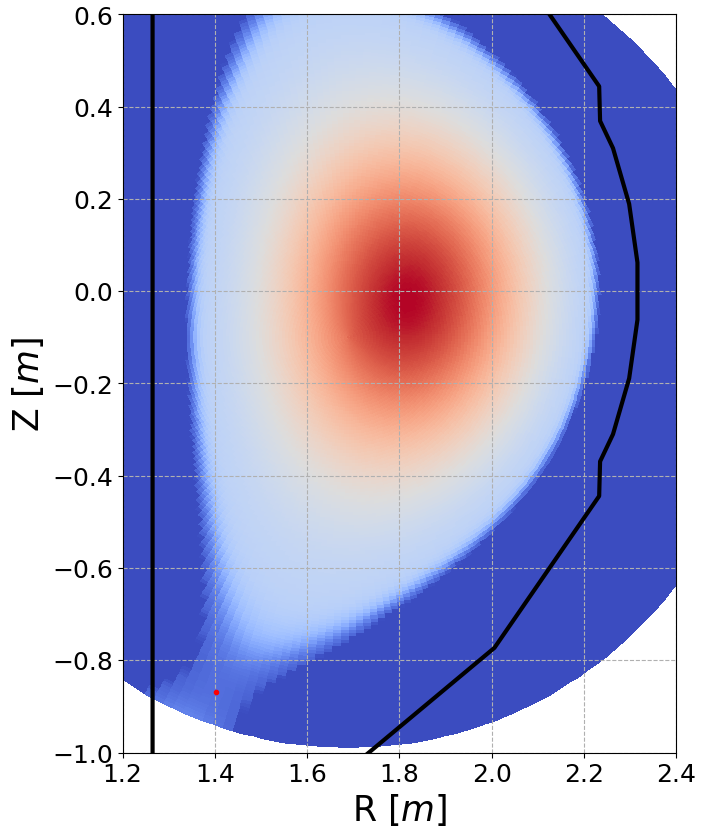}
    \caption{\scriptsize{$M_t=0$}}
    \label{fig:M=0}
    \end{subfigure}  
    \begin{subfigure}[b]{0.195\linewidth}
    \includegraphics[width=\linewidth]{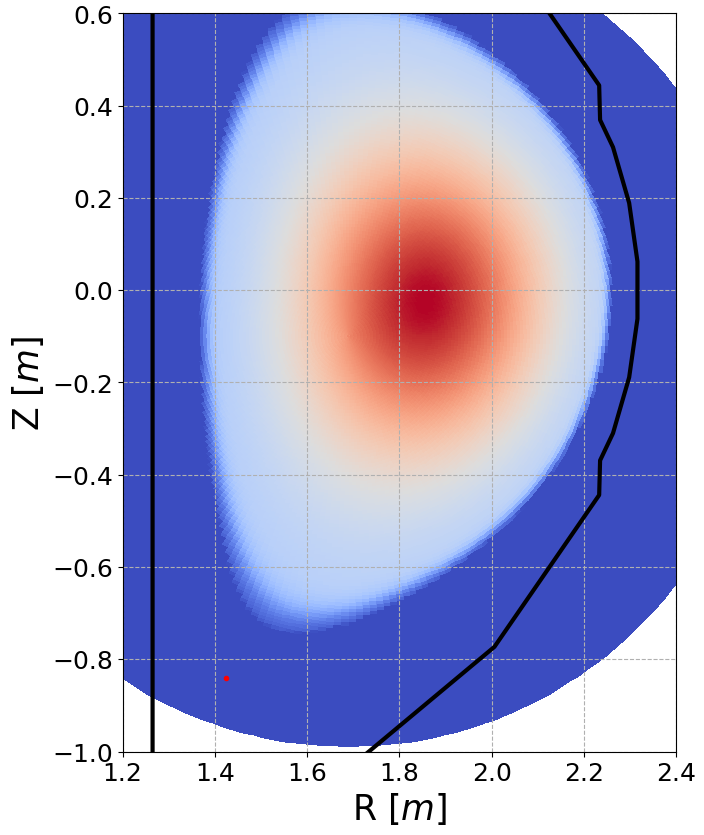}
    \caption{\scriptsize{$M_t=0.4$}}
    \label{fig:M=0.4}
    \end{subfigure}  
    \centering
    \begin{subfigure}[b]{0.19\linewidth}
    \includegraphics[width=\linewidth]{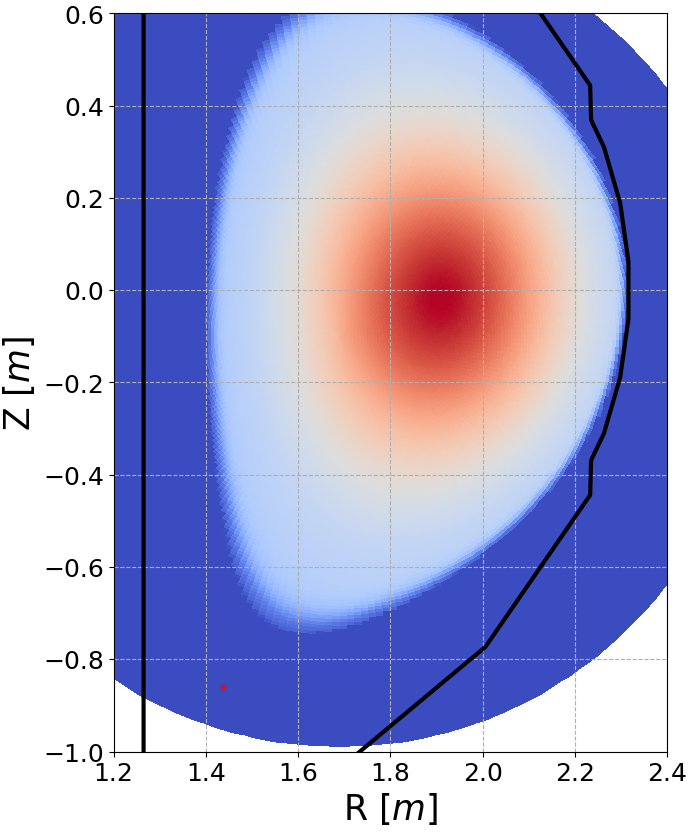}
    \caption{\scriptsize{$M_t=0.5$ curr.cont.}}
    \label{fig:M=0.5 cc}
    \end{subfigure} 
    \centering
    \begin{subfigure}[b]{0.195\linewidth}
    \includegraphics[width=\linewidth]{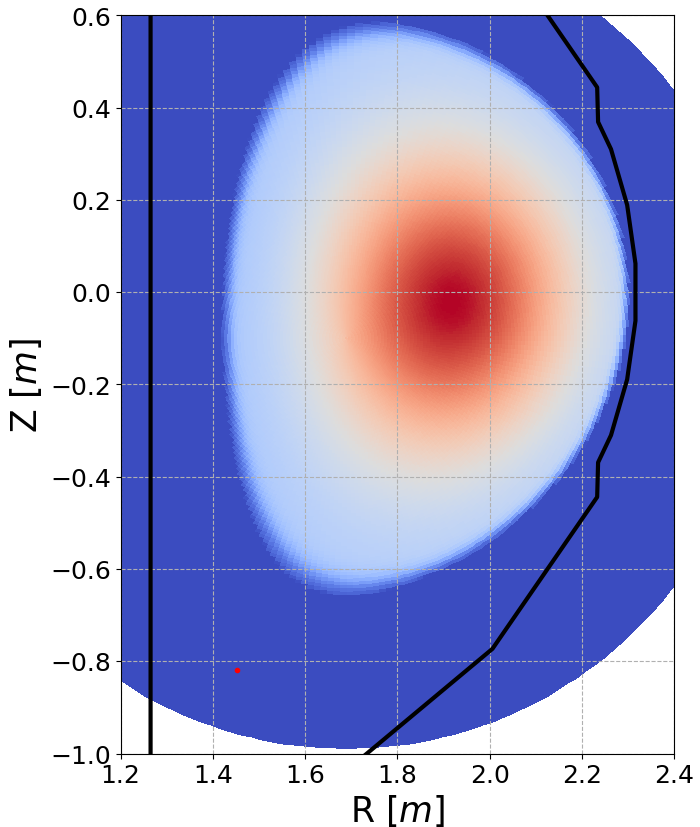}
    \caption{\scriptsize{$M_t=0.6$}}
    \label{fig:M=0.6}
    \end{subfigure} 
    \centering
    \begin{subfigure}[b]{0.19\linewidth}
    \includegraphics[width=\linewidth]{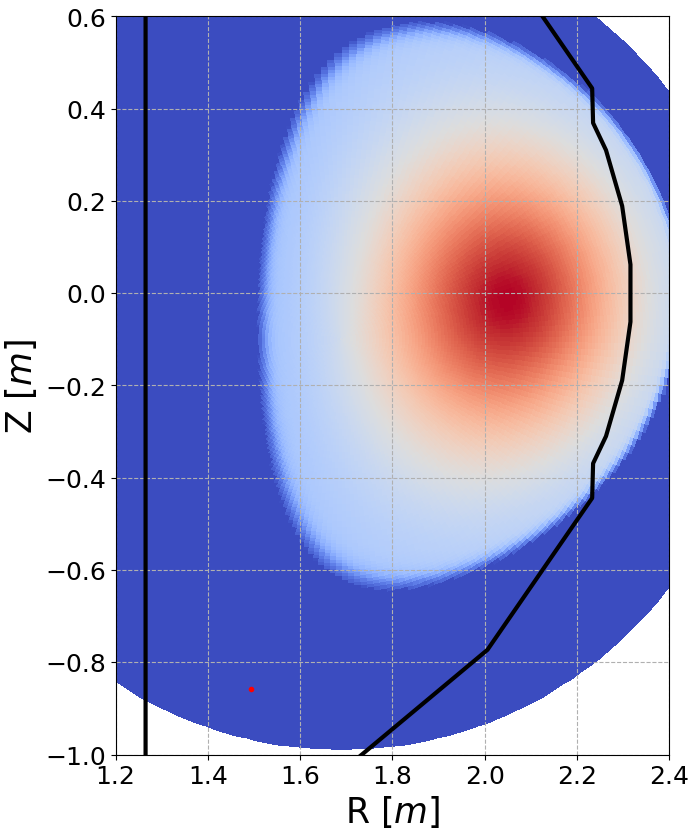}
    \caption{\scriptsize{$M_t=0.7$ curr.cont.}}
    \label{fig:M=0.7 cc}
    \end{subfigure} 
    \caption{\footnotesize{Plasma inside KSTAR for different Mach numbers.}}
    \label{fig:26}
\end{figure}

As we see in the figure, the stationary solution \ref{fig:M=0} as well as the Mach 0.4 solution \ref{fig:M=0.4} are well within KSTAR limits. As depicted in figure \ref{fig:23}, current control increases the volume of the plasma, thus we see these simulations start scraping the wall at Mach 0.5 (\ref{fig:M=0.5 cc}) while the simulations without current control start scraping the wall at Mach 0.6 (\ref{fig:M=0.6}). Anything above these values is beyond KSTAR limits, as depicted in \ref{fig:M=0.7 cc}. The results of these simulations are still valuable as they provide insight into the basic process pushing the plasma outwards, but it is good to keep in mind that they are not realistic cases. Increasing the value of the vertical field could probably lead to consistent solutions inside the KSTAR limiter for Mach number values higher than 0.5 or 0.6 but FLIPEC does not have this feature currently. 

Following this radial displacement of the plasma, we are particularly interested in the movement of the X-point. FLIPEC automatically calculates the position of the X-point. Figure \ref{fig:27} presents the 'journey' of the X-point as $M_t^{c_s}$ is increased. In both cases, the X-point moves radially outward and vertically upwards. Nevertheless, current control significantly reduces the vertical displacement of the X-point. We also see that current control simulations end up further away radially, but we will analyze this in depth in a later graph.

\begin{figure} [H]
    \centering
    \includegraphics[width=0.8\textwidth]{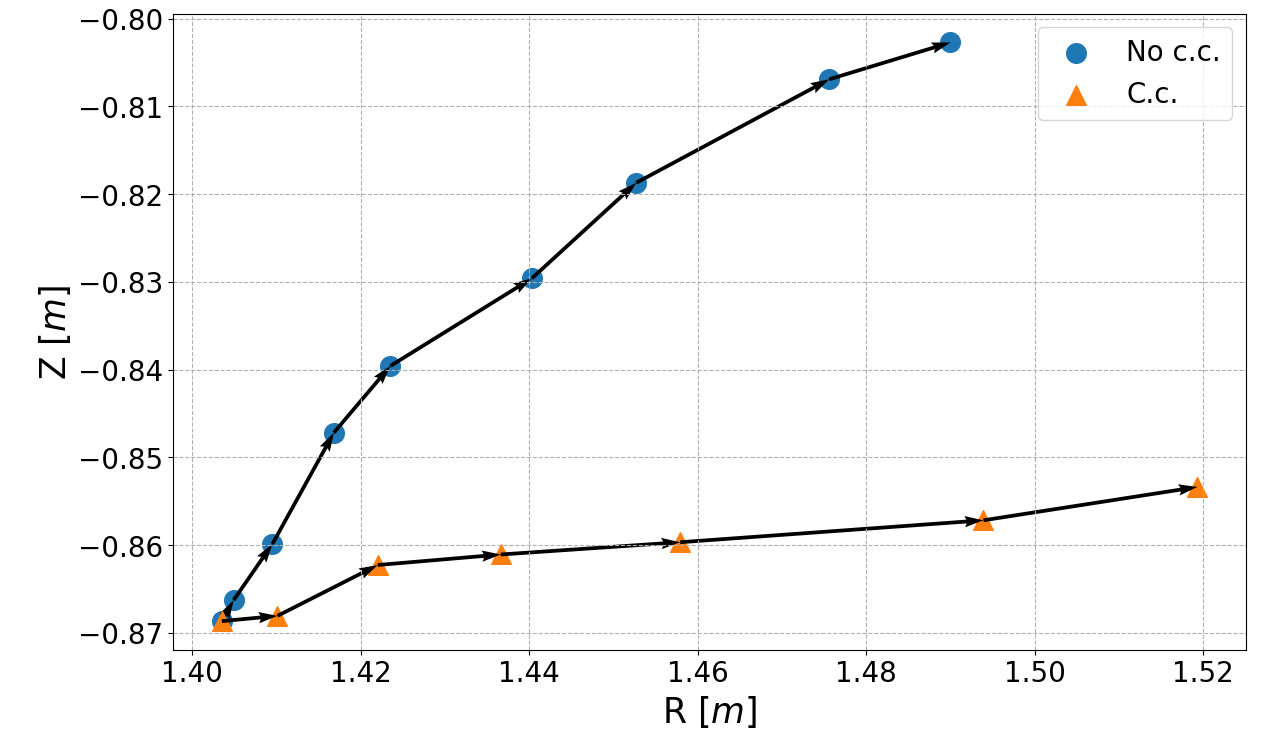}
    \caption{Evolution of the X-point's position with increasing toroidal flow speed.}
    \label{fig:27}
\end{figure}

Looking at \ref{fig:27} it might seem that the X-point is travelling a great distance. For this reason, we present the same graph but put into context with KSTAR's limiter wall. In figure \ref{fig:28} we can see that the journey of the X-point is not that big when compared to the size of the tokamak. Still, we have displacements of up to 10 cm radially and around 6 cm vertically, which could have an effect by increasing the private flux region which deposits the power on the divertor. If the power flux is deposited elsewhere, it can lead to serious damage to the first wall components.

\begin{figure} [H]
    \centering
    \includegraphics[width=0.78
    \textwidth]{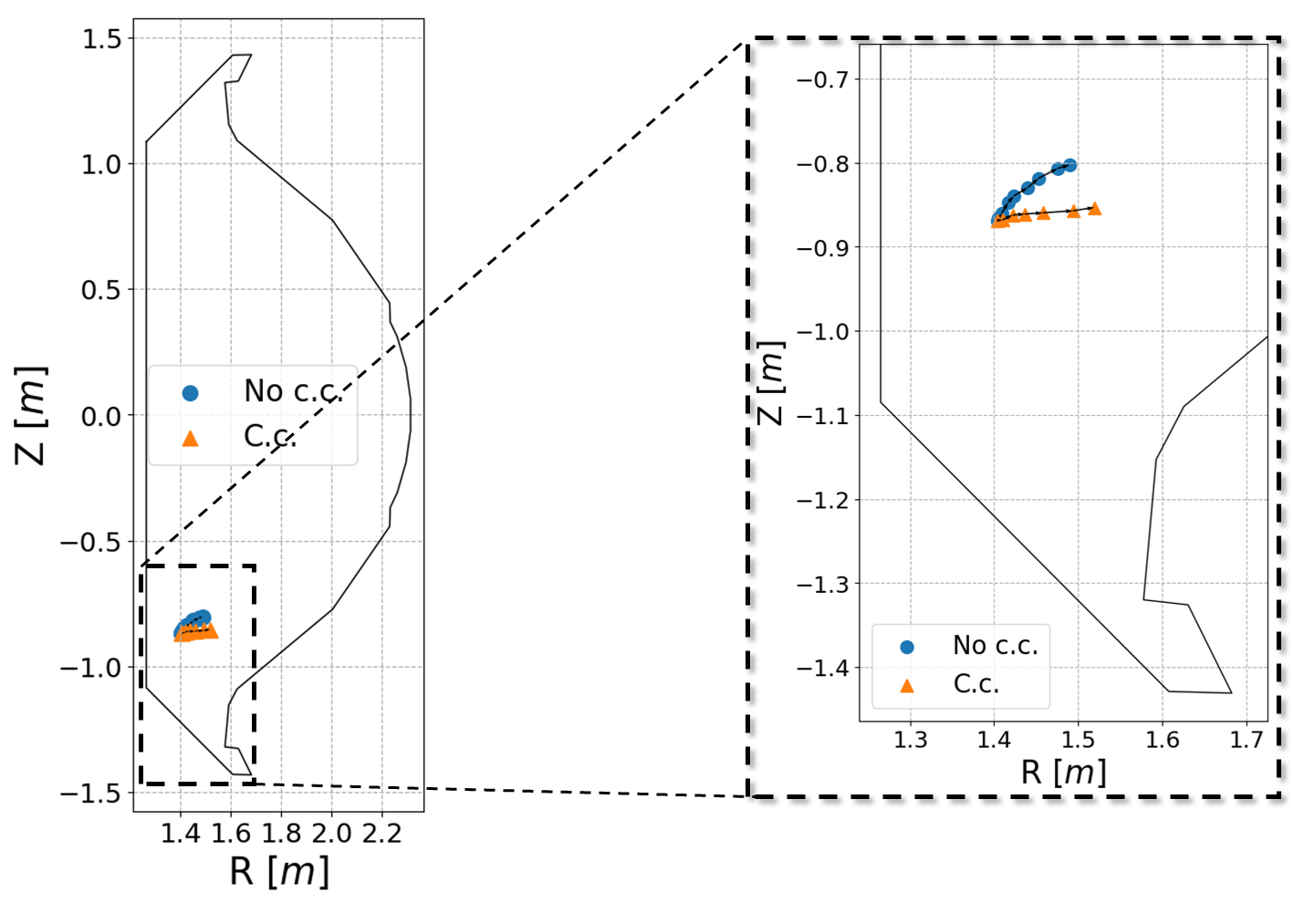}
    \caption{Evolution of the X-point's position with increasing toroidal flow speed inside KSTAR.}
    \label{fig:28}
\end{figure}

Let us now break down figure \ref{fig:27} into its radial and vertical components and study them separately as a function of the flow speed. This is presented in the two graphs in figure \ref{fig:29}.

First, let us analyze the vertical trend on \ref{fig:29} left. The simulations without current control follow a linear trend, which is consistent with our simple estimate \ref{xpoint} from section 2.5. As current is lost, the X-point advances linearly upwards. This is also consistent with the idea of the plasma being more or less elliptical and the semi-major axis decreasing and causing a linear volume loss. On the other hand, the simulations where the current was controlled show a better regulation of the vertical position of the X-point which, again, is consistent with relation \ref{xpoint}.

\begin{figure} [H]
    \centering
    \includegraphics[width=\textwidth]{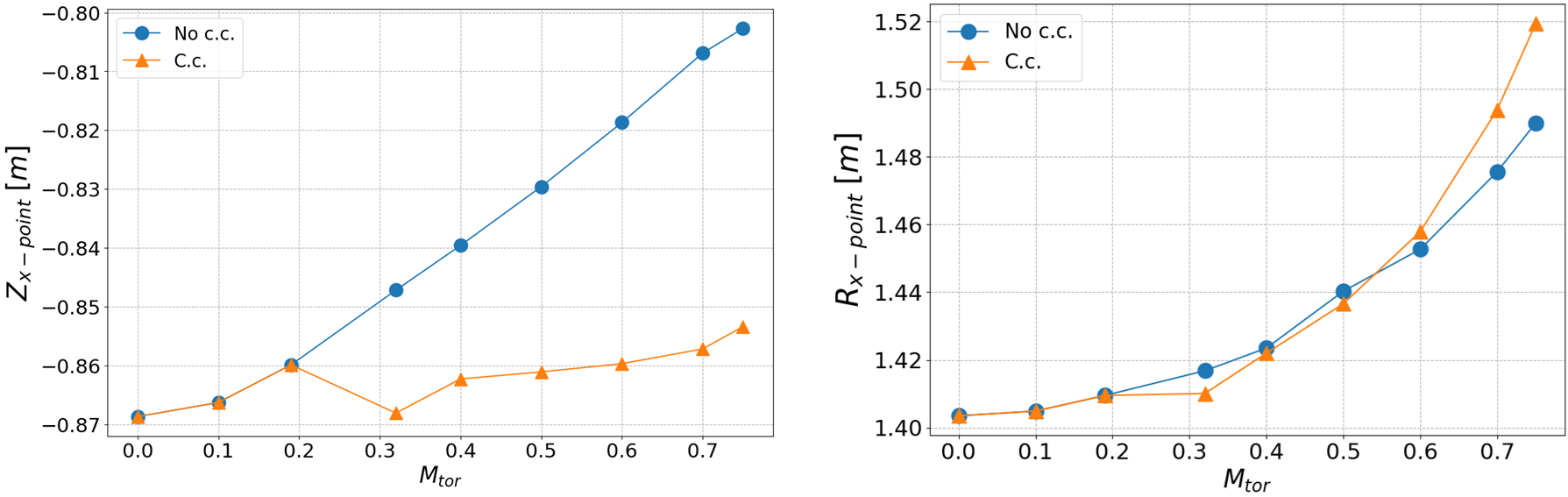}
    \caption{Vertical (left) and radial (right) position of the X-point as a function of $M_t^{c_s}$.}
    \label{fig:29}
\end{figure}

Regarding the radial position on \ref{fig:29} right, we observe what seems to be a quadratic trend, which would be consistent with our model given by equation \ref{radialposition}. Furthermore, we see that the radial position is decreased by controlling the current up to Mach 0.5, but it is then increased from Mach 0.6 onwards. Our interpretation is as follows. Current targeting implies both a current and volume recovery, and thus, an increase in the hoop and tire tube forces when compared to the uncontrolled current simulations. Thus, it is this increase in the forces that starts to push the plasma further out from Mach 0.6 onwards. Therefore, even if current control can effectively reduce the vertical displacement of the X-point, under strong flows it will also cause a greater radial displacement.

\begin{multicols}{2}

\null \vfill

Lastly, in order to check the tendency for the radial position of the X-point, I did a logarithmic plot. Following relation \ref{radialposition} we plot $ln(R_{center}-R_0)$ against $ln(M_t^{c_s})$. This is presented in figure \ref{fig:30}. For the no c.c. case, the slope of the linear trend is 1.996, which is close enough to 2 to conclude that our simple prediction was right and the position of the plasma increases quadratically with the flow speed. Then, the y-intercept $c$ is $-1.951$. Taking its exponential, we can estimate the constant $C$ from relation \ref{radialposition} to be $C=0.1421 \; m$, which is in the same order of magnitude as the estimation performed at the end of section 3.4. The proportionality between $V$ and $I_p$ that was observed in figure \ref{fig:25} is what is keeping $C$ constant throughout the simulations since $C \propto Area/I_p$.

\vfill \null

\columnbreak

\begin{figure} [H]
    \centering
    \includegraphics[width=0.50\textwidth]{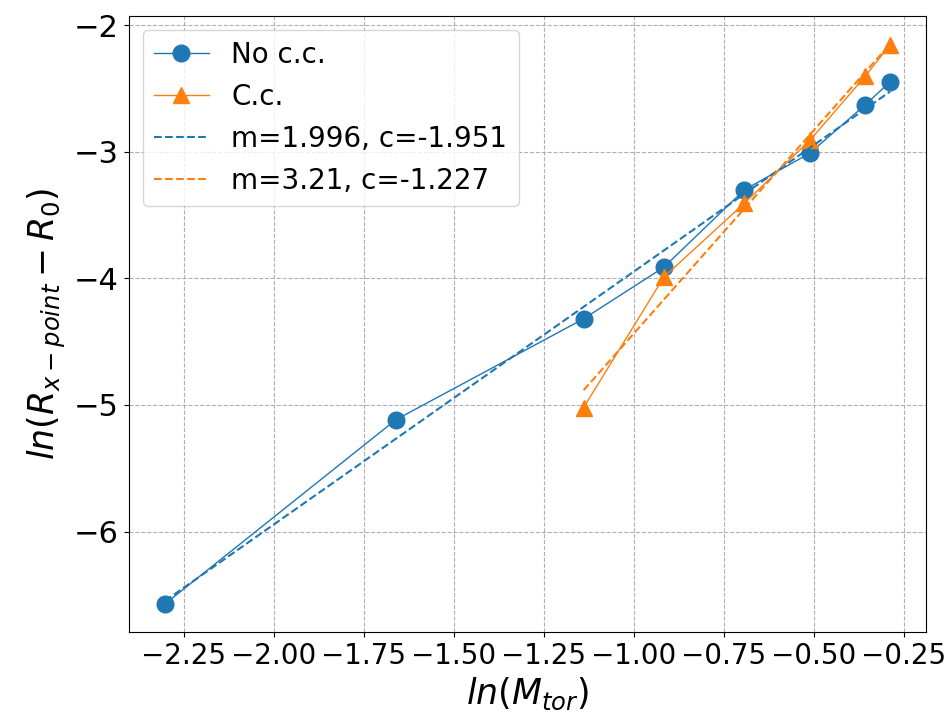}
    \caption{Log-log plot of $R_{X-point}$ vs $M_t^{c_s}$.}
    \label{fig:30}
\end{figure}
    
\end{multicols}

Regarding the simulations with current control, we also observe a linear trend. However, the exponent is now closer to 3 instead of 2. Our simple model cannot explain this behaviour. We believe it is caused by the hoop force and the tire tube force increasing due to current control and the volume recovery associated with it, which our model did not account for.

After studying the 'gf' profile, we decided to run simulations using the other profiles presented in figure \ref{fig:4}. Profile 1, 'gf', corresponds with a uniform rotation of the whole plasma. Profile 2, 'qf', corresponds with a quadratic fall in the rotation speed from the core towards the plasma edge. Finally, profile 3, 'gp', corresponds with a region close to the edge of the plasma rotating while the core is stationary. Since the majority of the plasma density is located around the core, going from profile 1 to 2 and 3 we are effectively decreasing the amount of plasma which is rotating, thus decreasing the density factor in the centrifugal force \ref{centrifugalforce}. Thus, we expect to see the same behaviour we already presented but diminished due to this decrease in density. For that purpose, we ran simulations at $M_t^{c_s}=0.4$ and $0.7$ for profile 2 'qf' and at $M_t^{c_s}=0.7$ for profile 3 'gp' (FLIPEC had convergence problems for flow speeds around Mach 0.4 for this profile).

For visualization purposes, we will color code the profiles in the following graphs. Profile 1 ('gf') is in blue circles, profile 2 ('qf') is in orange triangles and profile 3 ('gp') is in green diamonds. Then, the simulations with current control are represented in the same manner but with empty markers and dashed lines.

First, we present the equivalent to figure \ref{fig:24} for the different profiles in figure \ref{fig:31}.

\begin{figure} [H]
    \centering
    \includegraphics[width=\textwidth]{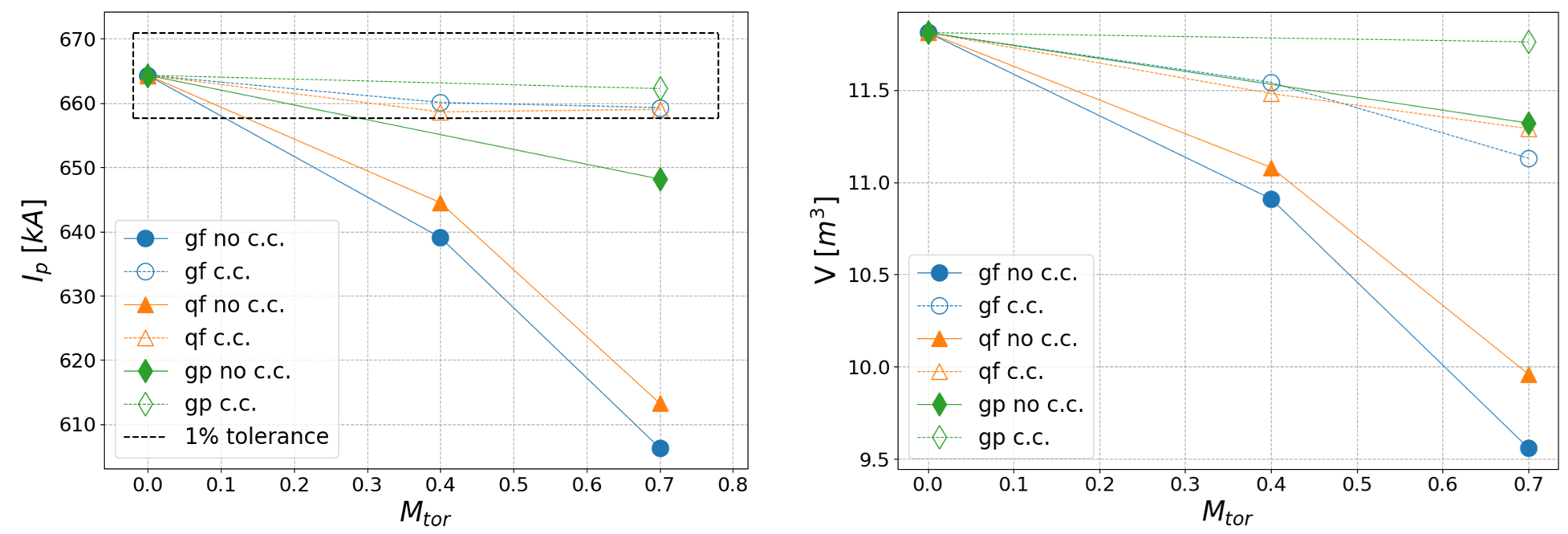}
    \caption{Plasma current (left) and volume (right) as a function of $M_t^{c_s}$ for different rotation profiles.}
    \label{fig:31}
\end{figure}

\begin{multicols}{2}

In general, we see very similar trends in all three profiles, which are the same as we discussed for profile 1 in figure \ref{fig:24}. As we go from blue to orange to green, we see that the decrease in both plasma current and volume become less significant. This is true for both no c.c. and c.c. simulations.

Then, we can plot again figure \ref{fig:25} for the different profiles. In figure \ref{fig:32} we see that all profiles operate within the same linear trend for no current control simulations. It is harder to tell for the current control simulations, since the constant of the targeting scheme $C_{I_p}$ varied from simulation to simulation.

Both figure \ref{fig:31} and \ref{fig:32} show that the effect of the centrifugal force is the same independently of the toroidal rotation profile. However, depending on the density that is actually rotating, the effect will be more or less noticeable as predicted by the simple model in section 3.4 with expression \ref{centrifugalforce}.

\columnbreak

\null \vfill
\begin{figure} [H]
    \centering
    \includegraphics[width=0.5\textwidth]{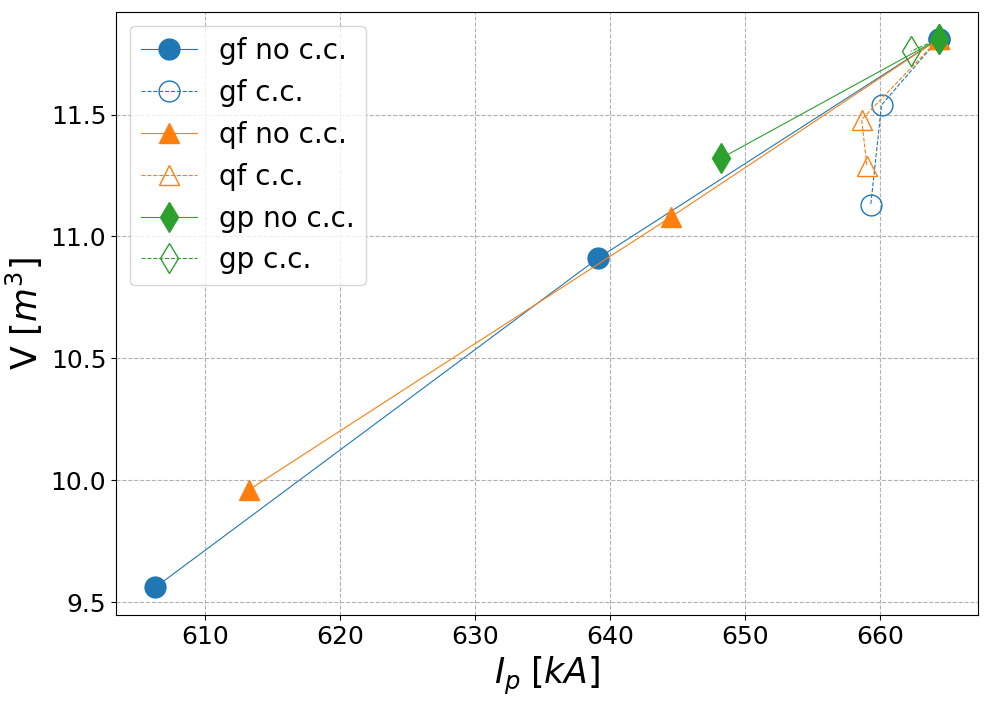}
    \caption{$V$ vs $I_p$ for different Mach profiles.}
    \label{fig:32}
\end{figure}

\vfill \null

\end{multicols}

Focusing now on the X-point, we can plot its journey as we increase the flow velocity for the different profiles. As before, we see that current control helps to reduce the vertical displacement and, to a lesser extent, the radial displacement. Profiles 2 and 3 show  a smaller displacement of the X-point from its original position than profile 1. Thus, we can conclude indeed that the centrifugal force increases with the amount of density which flows, as predicted by our simple model. 

\begin{figure} [H]
    \centering
    \includegraphics[width=0.8\textwidth]{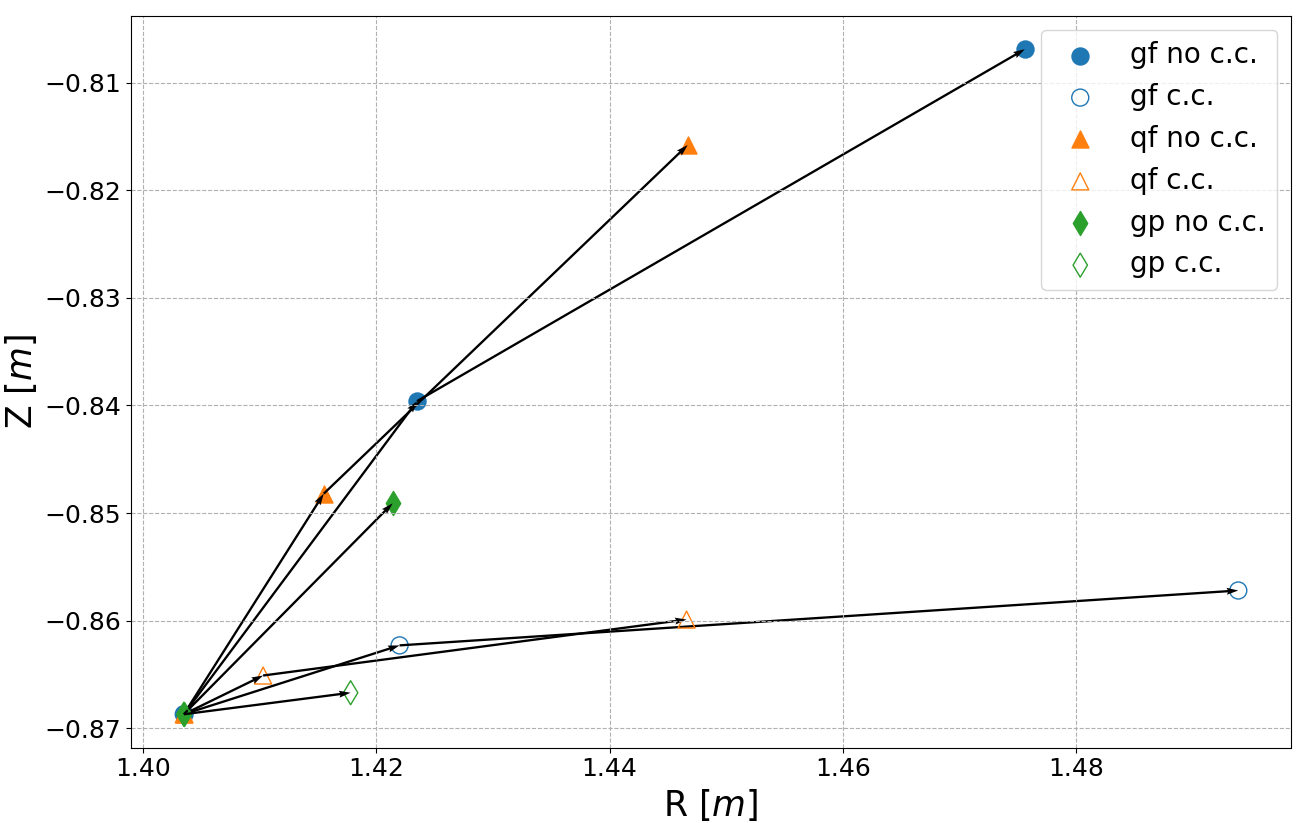}
    \caption{X-point position for increasing Mach number for the different profiles.}
    \label{fig:33}
\end{figure}

Lastly, for completeness, we present the vertical and radial displacement of the X-point as a function of the toroidal Mach number in figure \ref{fig:34}. We see the same pattern for all profiles, but less pronounced as we go from blue to orange to green. In figure \ref{fig:34} right, it is easy to see that the current control plays a minor role in maintaining the X-point fixed, since all dashed lines are close to their respective solid lines (as opposed to figure \ref{fig:34} left). We would like to point out that, for profile 2 'qf', Mach 0.7 seems to be the exact point where the centrifugal force starts pushing the plasma further outwards (while it was between Mach 0.5 and 0.6 for profile 1 'gf').

\begin{figure} [H]
    \centering
    \includegraphics[width=\textwidth]{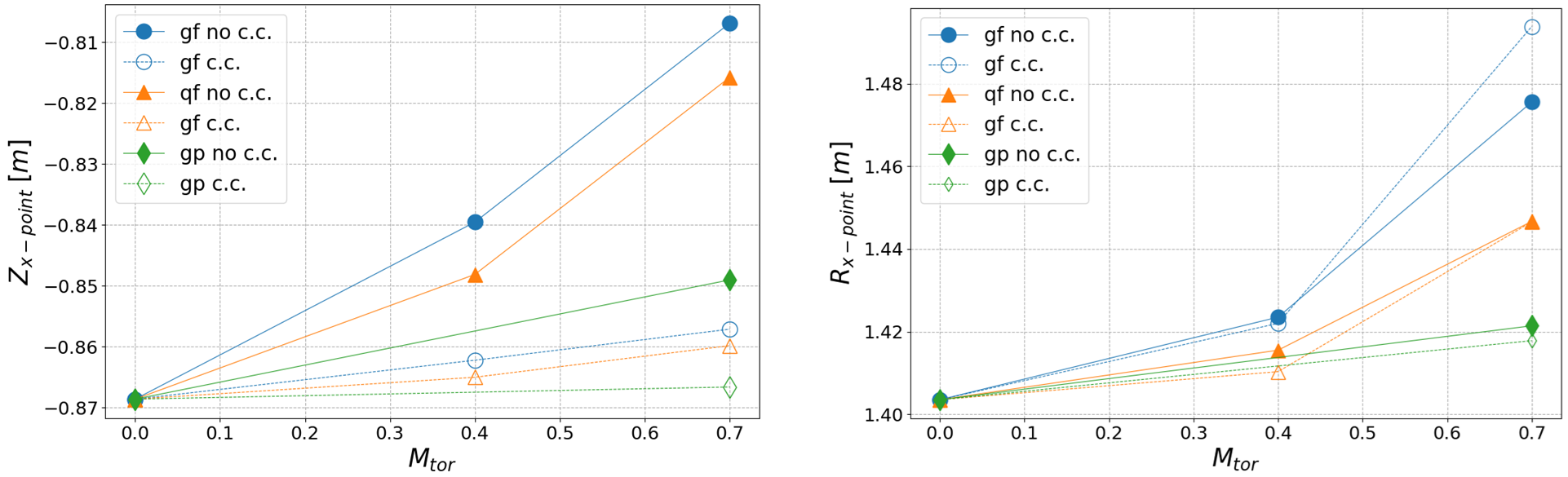}
    \caption{Vertical (left) and radial (right) position of the X-point for different Mach number profiles.}
    \label{fig:34}
\end{figure}

\vspace{120pt}

\section{Rotation reversal profile}

As we stated in the introduction, intrinsic rotation leads to the establishing of a rotation reversal profile for the toroidal flow, and it is believed it will be important in future fusion devices \cite{kstar1, kstar2}. This section will focus on analyzing the results obtained using the new rotation profile detailed in section 3.1 and shown in figure \ref{fig:15}. Firstly, it is important to note that FLIPEC uses a different definition for the stream function from the one discussed in figure \ref{fig:flux} from section 2.2. Instead of placing the zero on the magnetic axis, FLIPEC defines $\psi=0$ at the edge of the plasma. Hence, the toroidal Mach number profiles are written from right to left when compared to the usual definition shown in \ref{fig:15}. This is displayed in figure \ref{fig:39}.

\begin{figure} [H]
    \centering
    \includegraphics[width=\textwidth]{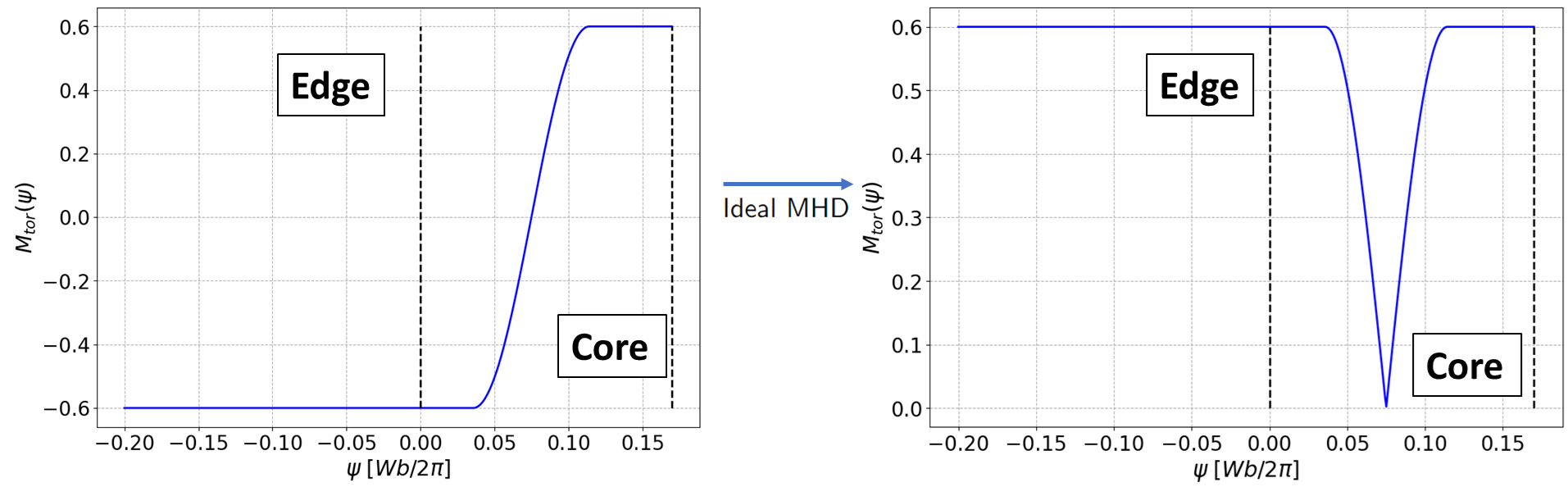}
    \caption{\footnotesize{Rotation reversal. Input $M_t^{c_s}$ profile (left) for KSTAR and perceived profile (right) in the ideal MHD framework. The dashed black lines show the core and edge of the plasma.}}
    \label{fig:39}
\end{figure}

\begin{multicols}{2}

Note crucially that the centrifugal force does not depend on the direction of the flow since it scales as $\propto v_\phi^2$. Furthermore, in the context of ideal MHD where resistivity is negligible, there is no shear effect. Therefore, our rotation reversal profile is actually 'perceived' by the plasma as the profile presented on figure \ref{fig:39} right. There is a point with no flow in the middle of what we call the transition region.

The 0-flow point has an important consequence, since there the pressure becomes a flux function again and that pressure surface will be aligned with the corresponding flux surface. We expect this to act as a drag which decreases the outward displacement of the plasma. Figure \ref{fig:40} shows the relative positions of the density or pressure surfaces (in black) with respect to the background colored flux surfaces. I highlighted in white the ends of the transition region, as well as the 0-flow surface. Note crucially that the 0-flow density surface is indeed aligned with $\psi$. The others are not aligned, similar to figure \ref{fig:38}. On the bad-curvature region, this creates a bunching effect on the left side of the transition region, while the density surfaces become more spaced on the right side. Looking at the good-curvature region, the bunching and spacing is inverted and less evident, but the Shafranov shift is easily seen with the three highlighted surfaces.

\columnbreak
\null \vfill
\begin{figure} [H]
    \centering
    \includegraphics[width=0.5\textwidth]{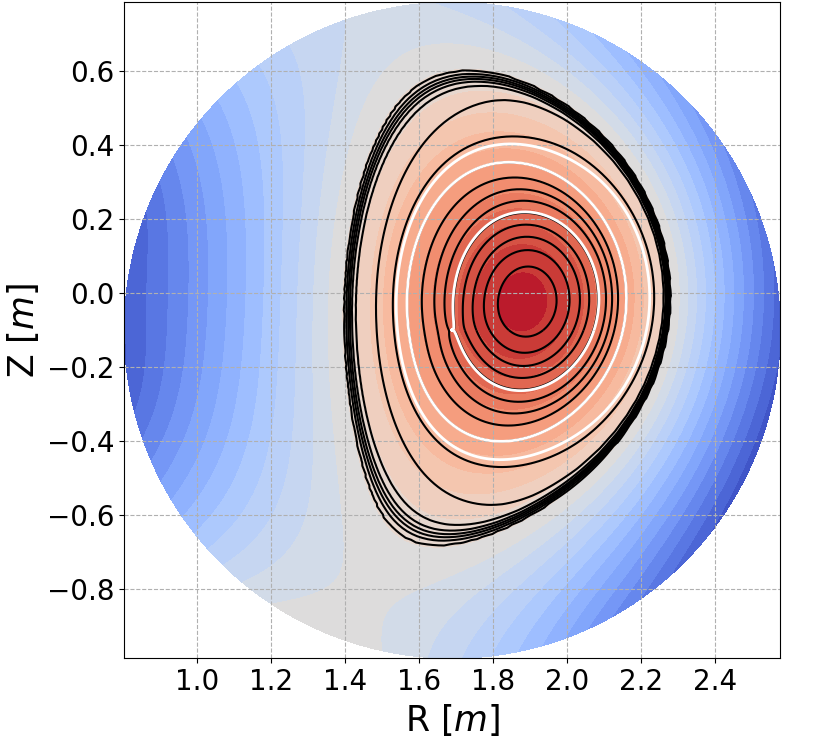}
    \caption{\footnotesize{Density surfaces (solid black) superimposed on top of flux surfaces (colored) for the rotation reversal profile with $M_t^{c_s}=0.6$. The white lines show the edges of the transition region and the 0-flow point.}}
    \label{fig:40}
\end{figure}

\end{multicols}

Previous work by other authors \cite{Agarwal} tried to use the displacement and elongation of the surfaces to characterize the effect of sheared flows. Nevertheless, this was done in a fixed boundary framework and was not very useful in the free-boundary context of FLIPEC. Instead, I will focus on analyzing the effects of the sheared flow on the force balance and the magnetic configuration. For that purpose, a radial slice of the grid will be analyzed, in particular, the one going through the origin of FLIPEC's grid, situated at $Z=-0.1 \; m$.

Figure \ref{fig:41} shows the force balance for the equilibrium presented above in figure \ref{fig:40}. There are four contributions as discussed in section 3.4: magnetic pressure, magnetic tension, pressure gradient and centrifugal force. The magnetic contributions are much larger than the other two, so we need to zoom in on the image in order to appreciate them.

\begin{figure} [H]
    \centering
    \includegraphics[width=\textwidth]{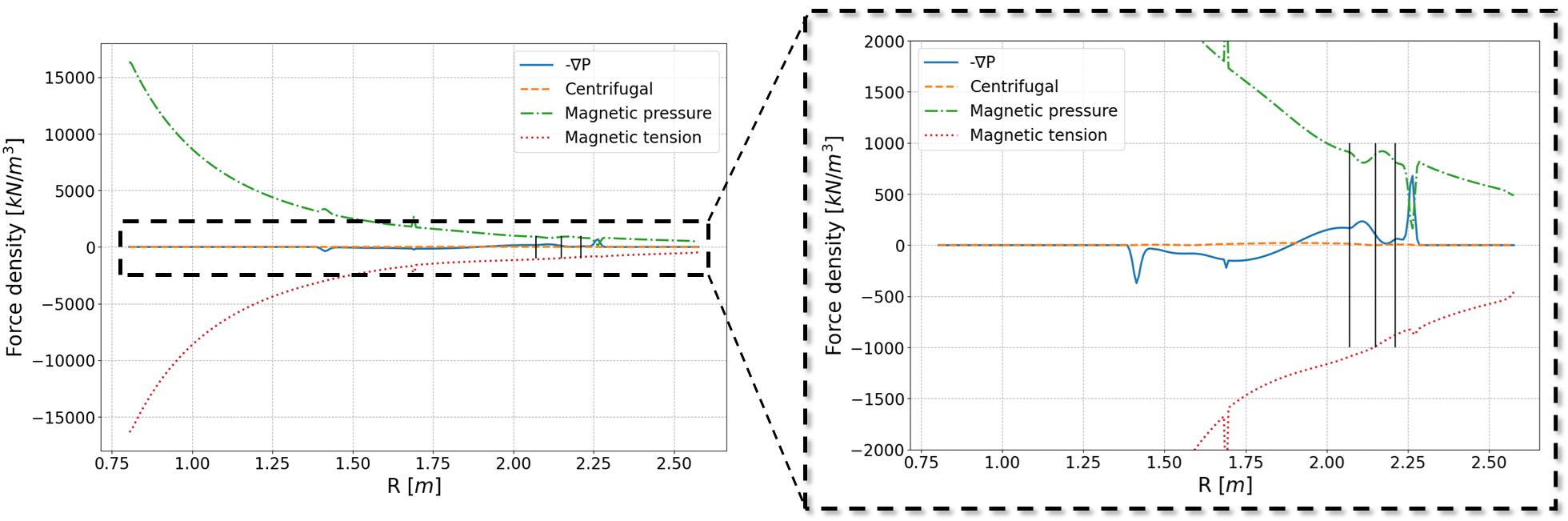}
    \caption{\footnotesize{Radial force balance in the radial slice at $Z=-0.1 \;m$. The black lines show the ends of the transition region and the 0-flow point.}}
    \label{fig:41}
\end{figure}

As expected, the pressure gradient presents an oscillatory bump. On the left of the transition region (delimited in black) the pressure gradient increases due to the bunching of the surfaces and decreases on the right due to spacing. This change is balanced by the magnetic pressure, while the magnetic tension remains mostly unchanged. This can be better appreciated if we combine both magnetic contributions into a single $J \times B$ force term, as shown in figure \ref{fig:42}.

\begin{figure} [H]
    \centering
    \includegraphics[width=0.7\textwidth]{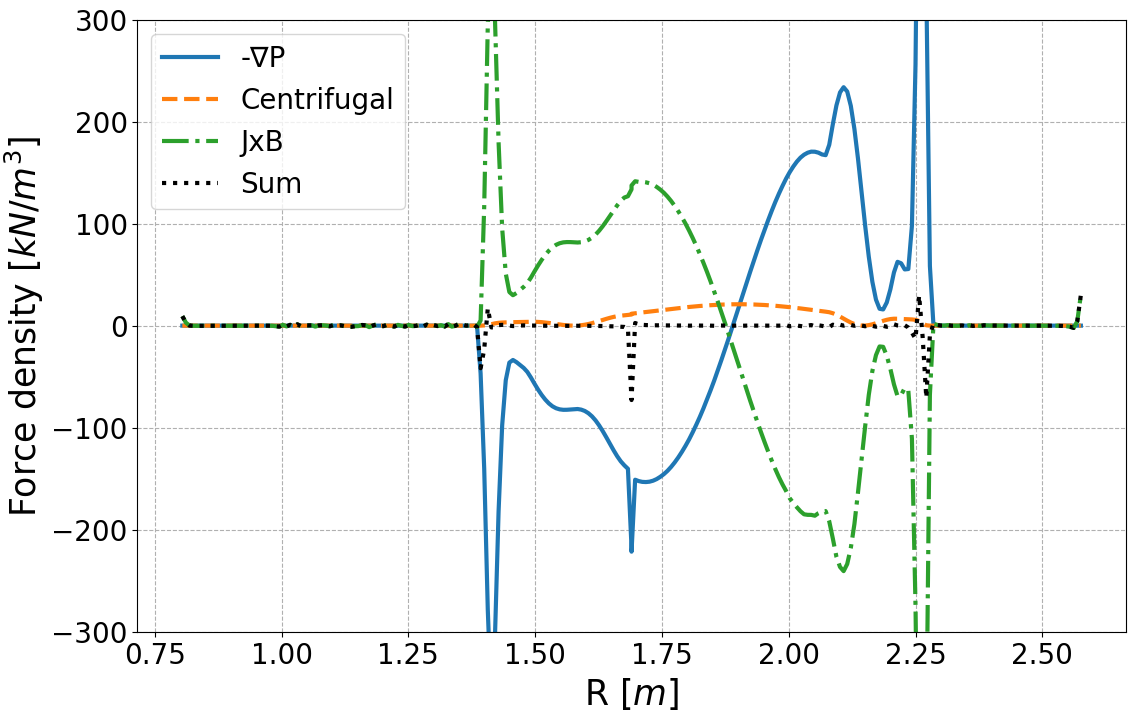}
    \caption{\footnotesize{Radial force balance in the radial slice at $Z=-0.1 \;m$. }}
    \label{fig:42}
\end{figure}

In this graph, one can now see the centrifugal contribution and how it is always positive, which means it is oriented radially outward. Two small valleys show the transition region in the middle of which there is no centrifugal force. It is now easier to see the pressure gradient being compensated by the $J \times B$ force with the oscillatory region. On the bad curvature side, the surfaces bunch on the inside and space towards the edge. On the other hand, the good curvature side shows the opposite (bunching towards the edge and spacing on the inside), forming a small plateau in the forces. This is caused by the Shafranov shift. Lastly, note crucially that adding the three contributions leads to the dotted black line, which shows that the plasma is in equilibrium with zero net force. There are small peaks at the plasma's edge where the vacuum region of FLIPEC starts, as well as in $R=1.69 \; m$. This last point is the center of FLIPEC's grid, and the derivatives are not well defined in those three points.

To further study the response by the magnetic pressure, I looked into the different components of the magnetic field. The toroidal field remained mostly unchanged, but the poloidal magnetic field shows a qualitative change from both the stationary and the flat profile cases. This change comes mainly from the vertical field $B_Z$. As displayed in figure \ref{fig:43}, when compared to a case with no flow or a flat rotation profile, the rotation reversal profile shows a bump on $B_Z$, right in the middle of the transition region where there is no flow. This bump modifies the magnetic field gradient, which then has an effect on the magnetic pressure for the force density balance and increases the vertical field force. 

\begin{figure} [H]
    \centering
    \includegraphics[width=\textwidth]{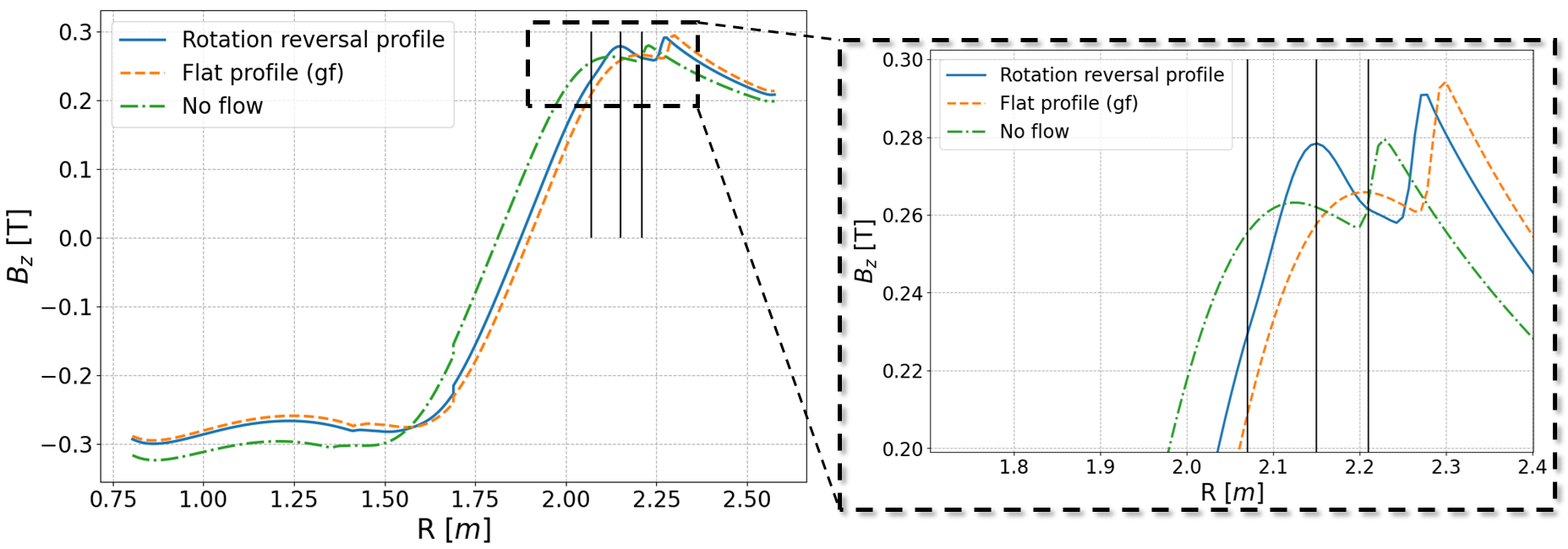}
    \caption{\footnotesize{Vertical magnetic field $B_Z$ for different toroidal rotation profiles along the radial slice at $Z=-0.1 \;m$. Both the rotation reversal and the flat profile have $M_t^{c_s}=0.6$.}}
    \label{fig:43}
\end{figure}

As seen on the theory explained in section 2.2, $B_Z$ and its derivatives are related to different quantities. Firstly, for the magnetic field as defined in \ref{magneticfield}, we have $B_Z=-\frac{1}{R}\frac{\partial \psi}{\partial R}$. Inverting the relation and taking the derivative, we can relate the second derivative of the stream function to the vertical field and its gradient as:

\begin{equation}
    \frac{\partial^2 \psi}{\partial R^2}=-B_Z-R\frac{\partial B_Z}{\partial R}.
    \label{derivative}
\end{equation}

Figure \ref{fig:44} shows the three terms of this relation. Summing up the right-hand side (the orange and green lines) one retrieves the left-hand side (blue line). Note that the contribution by the gradient is bigger than that of the vertical field itself. This is in accordance to the behaviour of the magnetic pressure presented earlier. 

\begin{figure} [H]
    \centering
    \includegraphics[width=0.7\textwidth]{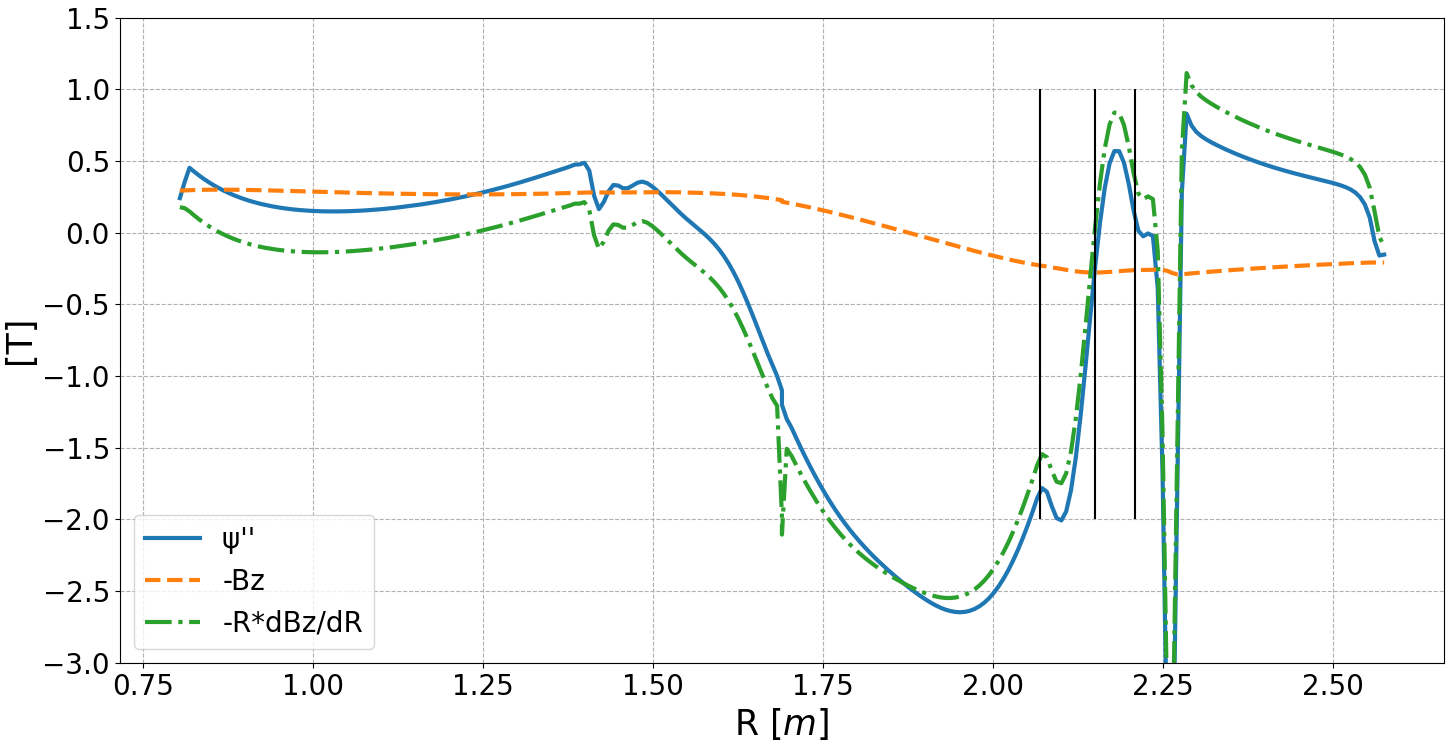}
    \caption{\footnotesize{Verification of relation \ref{derivative} in the radial slice at $Z=-0.1\;m$.}}
    \label{fig:44}
\end{figure}

Looking at the black lines in figure \ref{fig:44} signaling the transition region, note crucially that the stream function has an inflection point where there is no flow, and it changes to a positive curvature in the outer half of the transition region where there is spacing of the pressure surfaces. On the contrary, the bunching of the pressure surfaces leads to a local minimum on the inner side. Therefore, $\partial^2 \psi/\partial R^2$ can be a good diagnostic to characterize the transition region of sheared flow profiles like ours. 

\begin{multicols}{2}

On the other hand, according to \ref{J}, the toroidal current density is proportional to the derivative of the vertical field $\mu_0 J_\phi \propto -\partial B_Z/\partial R$. Indeed, in figure \ref{fig:45} we see the same oscillatory region for the rotation reversal profile that we saw in the previous figure for $\partial B_Z/\partial R$ and which is not present in the absence of flow or when using a flat rotation profile. 

We believe this oscillatory region will probably affect the stability of the equilibrium due to the modification of the gradients of the affected quantities. Regretfully, FLIPEC cannot perform stability analysis, and it is not prepared to work in unison with other stability codes like COBRA \cite{COBRA}. As further work, we plan to make an expansion of COBRA to include flows and adapt FLIPEC's solution to be able to study the stability of this configuration.

Regarding the vertical direction, no major change was observed in any of the relevant quantities.

\columnbreak

\begin{figure} [H]
    \centering
    \includegraphics[width=0.47\textwidth]{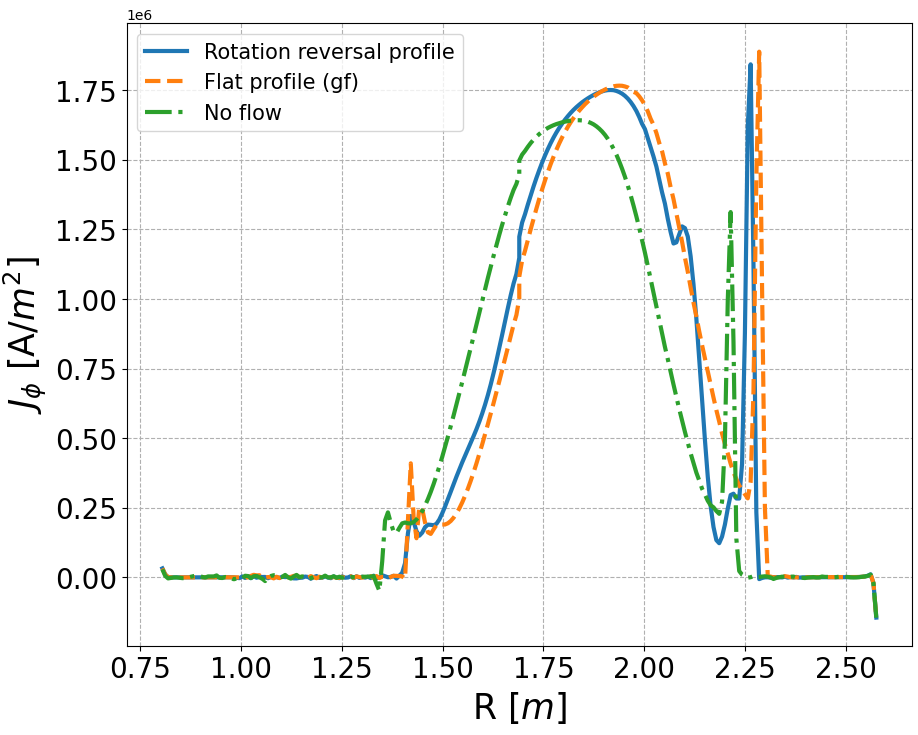}
    \caption{\footnotesize{Current density for different Mach profiles along the radial slice at $Z=-0.1 \;m$.}}
    \label{fig:45}
\end{figure}

\end{multicols}

The only thing we want to point out is that, due to the $\nabla \cdot \vec{B}=0$ condition, the change in $B_Z$ implies a change in $B_R$ in the radial direction as well. However, the radial magnetic field is related to the stream function through derivatives in $Z$, so it does alter significantly the profiles of $\psi$.

Up to this point, we used the profile described by \ref{array} with $M_{t_{max}}^{c_s}=M_{t_{min}}^{c_s}=0.6$, $c=40$ and $\psi_0=0.075$. To complete my analysis of the rotation reversal profile, I carried out simulations changing the width of the transition region (by changing $c$) and the position of the 0-flow point (by changing $\psi_0$). With the results from these simulations, I will lastly analyze the displacement of the X-point in comparison to the flat profile which was analyzed in the previous section 3.5.

Figure \ref{fig:46} shows the journey of the X-point as we decrease the value of $c$ in the rotation reversal profile in \ref{array}. This is equivalent to increasing the width of the transition region. There is a clear trend where the position of the X-point moves away from the result from the flat profile and closer to the position of stationary solution. This was expected, since increasing the transition region decreases the total centrifugal force acting on the plasma. Furthermore, as we saw before, $B_Z$ is increased in the transition region increasing the vertical field force. Note however that this is a small displacement, and it is still closer to the flat profile than the stationary case ($1.4035\;m,-0.8687\;m$).

\begin{figure} [H]
    \centering
    \includegraphics[width=0.7\textwidth]{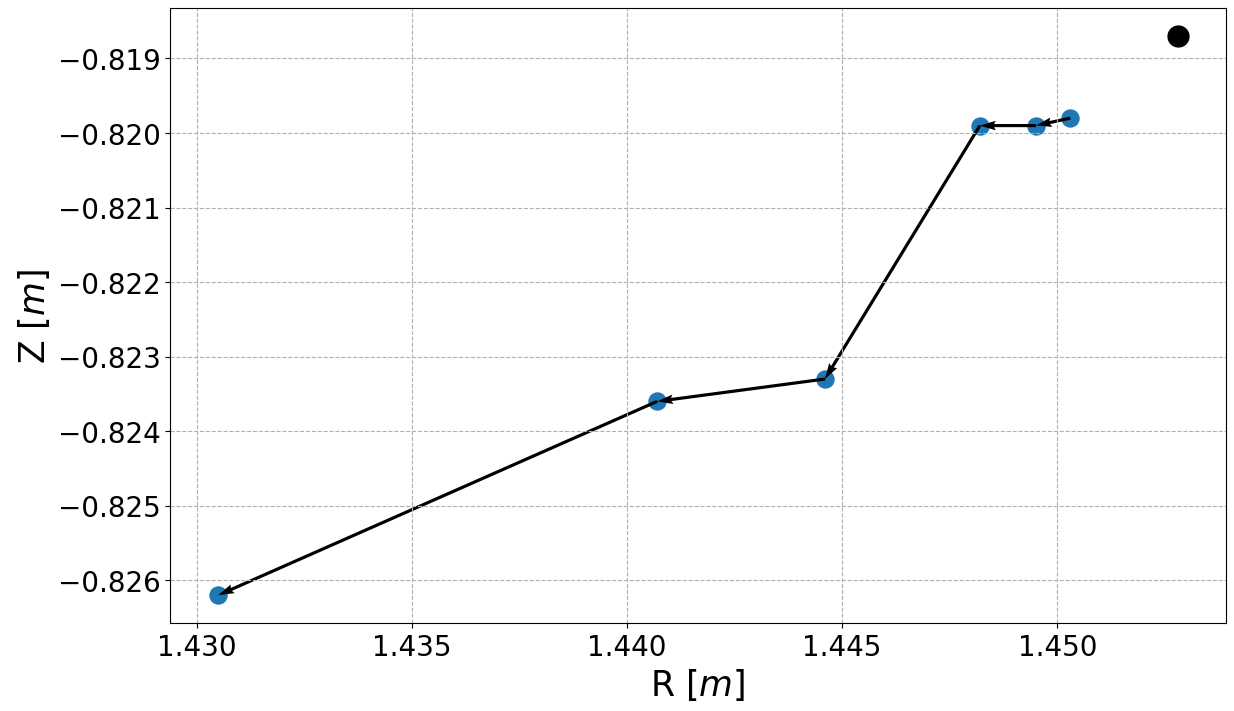}
    \caption{\footnotesize{X-point journey for the rotation reversal profile. The arrows indicated increasing width of the transition region. The black dot shows the result for the normal profile (gf).}}
    \label{fig:46}
\end{figure}

Figure \ref{fig:47} shows the force balance for two different transition region widths. We see that a small transition region causes a narrower, but steeper bump on the gradient compared to figure \ref{fig:42}, which will probably have a negative impact on the stability. On the other hand, a wider transition region can actually overlap with the natural shape of the profile, smoothing the effect on the forces. This second example is probably closer to the real rotation reversal profiles seen experimentally, and we expect it to have a better stability (even though this is just a hypothesis).

\begin{figure} [H]
    \centering
    \includegraphics[width=\textwidth]{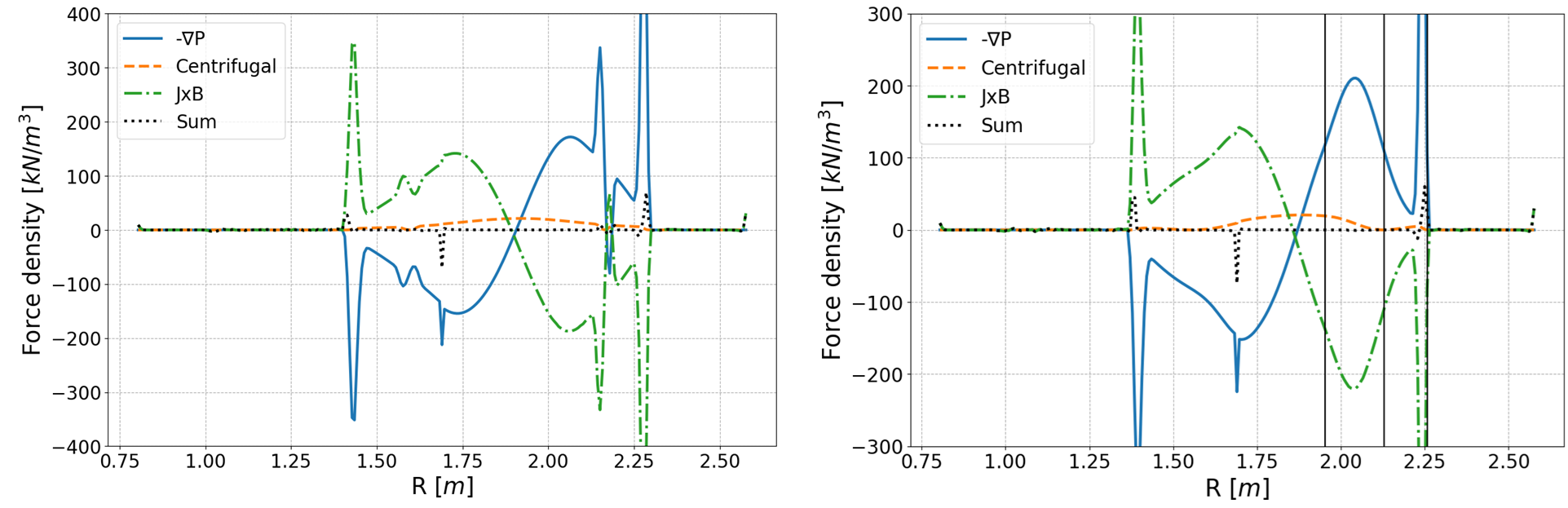}
    \caption{\footnotesize{Radial force balance in the radial slice at $Z=-0.1 \; m$. The width of the transition region is $0.057 \;m$ (left) and $0.305\;m$ (right).}}
    \label{fig:47}
\end{figure}

Regarding the position of the 0-flow point, figure \ref{fig:48} shows the position of the X-point as we change the value of  $\psi_0$. The arrows go in the direction of increasing  $\psi_0$, which means the 0-flow point is located closer to the core of the plasma. The general trend seems to be that, having 0-flow closer to the center, helps to reduce the displacement of the X-point. This is because the density decreases rapidly towards the edge of the plasma, so situating the 0-flow surface closer to the center decreases the centrifugal force to a greater extent. We also note that the effect of changing $\psi_0$ has a smaller impact on the position of the X-point than changing $c$ as can be seen comparing figure \ref{fig:46} with \ref{fig:48}.

\begin{figure} [H]
    \centering
    \includegraphics[width=0.7\textwidth]{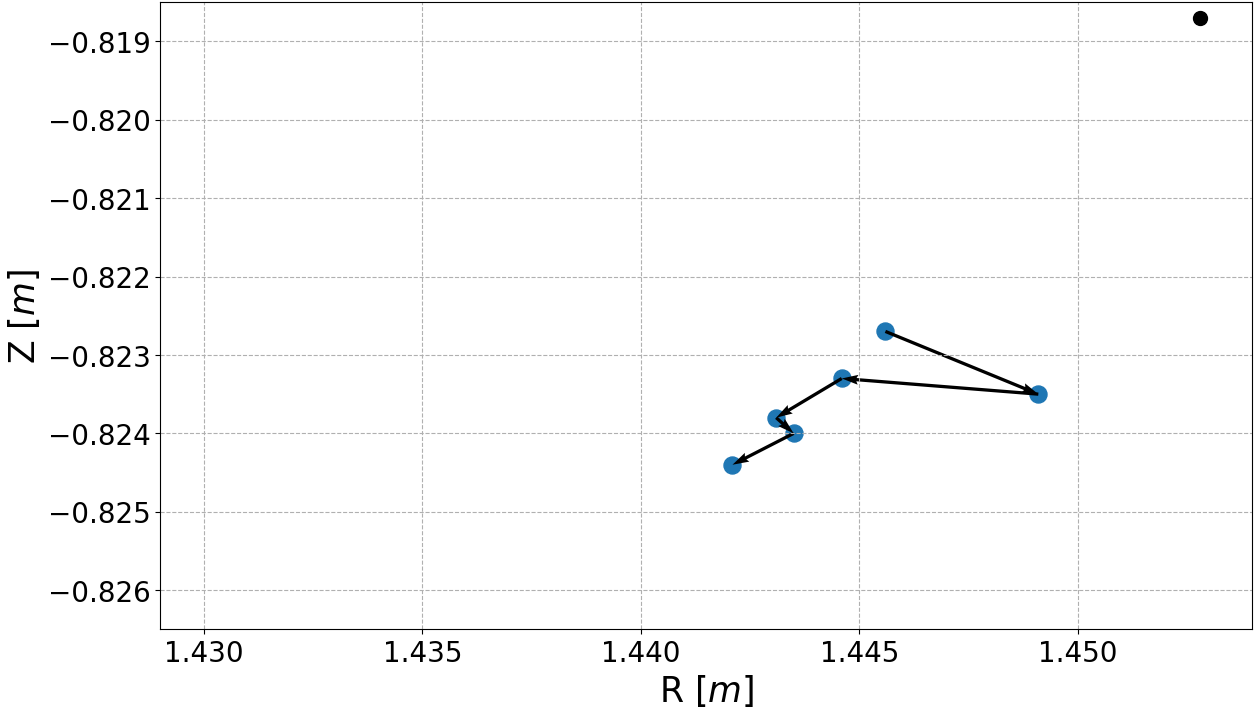}
    \caption{\footnotesize{X-point journey for the rotation reversal profile. The arrows indicate increasing $\psi_0$ or decreasing radial position of the 0-flow point. The black dot shows the result for the normal profile (gf)}}
    \label{fig:48}
\end{figure}

Note however that, the position goes to the right sometimes, which makes for a strange trend. This can be easily explained however, based on the figure \ref{fig:49} below.

\begin{figure} [H]
    \centering
    \includegraphics[width=\textwidth]{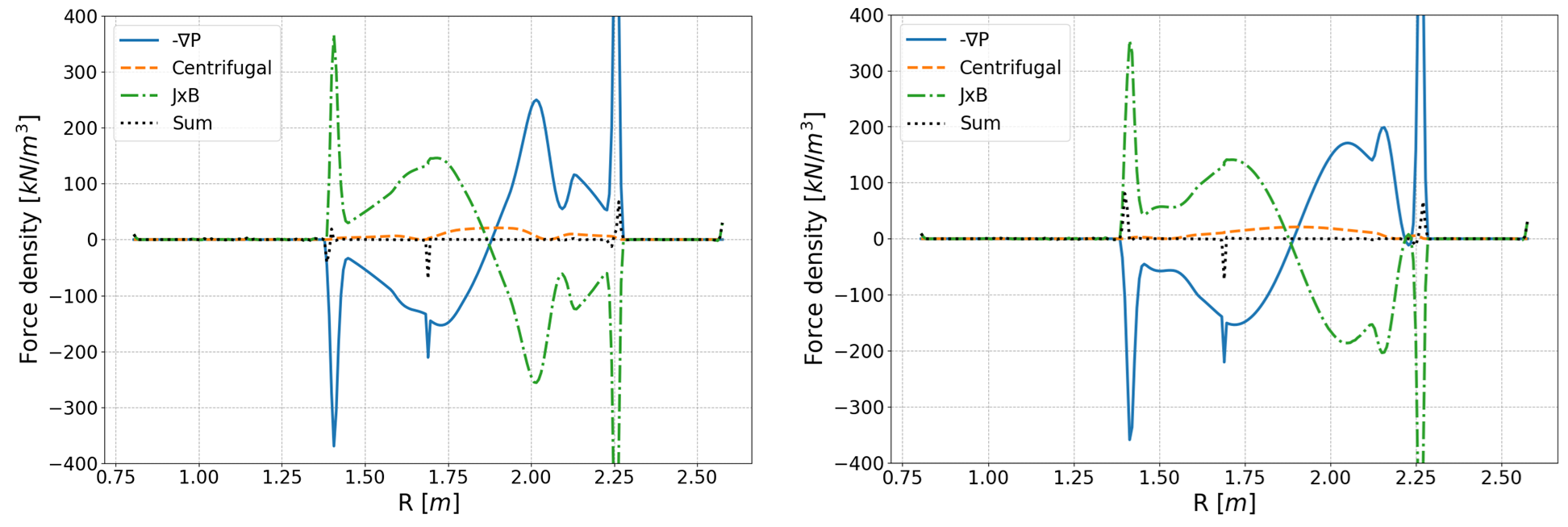}
    \caption{\footnotesize{Radial force balance in the radial slice at $Z=-0.1 \; m$. The value of $\psi_0$ is $0.12 $ (left) and $0.05$ (right).}}
    \label{fig:49}
\end{figure}

Looking at the largest and smallest values of $\psi_0$ I used for simulations, the force balance is as presented above. We see that the effect of moving the 0-flow point is to move the oscillatory region generated by the rotation reversal profile. This helps in understanding the strange trend observed for the position of the X-point in figure \ref{fig:48}. Depending on where $\psi_0$ is positioned, the oscillatory region can overlap more or less with the natural shape of the gradient. Thus, depending on the position, the impact on the vertical field will be more or less strong, explaining why some arrows in figure \ref{fig:48} go towards the right.

As stated before, the main objective from here would be to evaluate the stability of the equilibria that we calculated with this profile. Since the rotation reversal appears as an intrinsic rotation without the influence of external torque, we expect it to improve the stability properties of the plasma \cite{kstar1}. Additionally, using experimental data to build an input rotation reversal profile would be interesting to check how well our study of the simple profile overlaps with the experiments.

\end{footnotesize}

\cleardoublepage 
\chapter{Pressure anisotropy}
\begin{footnotesize}

\section{State of the art}

A capability that other codes like FLOW \cite{FLOW} or HELENA \cite{poulipoulis, Hole4} have, and FLIPEC does not, is the possibility to consider pressure anisotropy. Furthermore, we are presently seeing a rising interest in this anisotropy and its possible consequences in tokamak operation \cite{Hole2}. Thus, it seems natural to want to include this capability on FLIPEC. Thanks to its free-boundary scheme, we believe it could shed light on anisotropic effects which other solvers are unable to explore.

The task of including pressure anisotropy in the Grad-Shafranov equation has already been performed by other authors \cite{ Zwingmann, FLOW, poulipoulis, Achilleas, Iacono, Beskin, Hole1, Hole3}. Some of the authors present a particular case where they consider incompressible flow ($\nabla \cdot \vec{v}=0$) in order to reach the equations, like Poulipoulis \cite{poulipoulis} and Evangelias \cite{Achilleas}. Other authors like Guazzotto \cite{FLOW} consider a more general case with compressible flow. However, he adopts the Grad's Guiding Center Plasma model (GCP) closure, which is a semi-macroscopic model \cite{Iacono}. Instead, we decided to adopt the CGL closure and maintain a compressible macroscopic model like Iacono and Beskin \cite{Iacono, Beskin}.

Regarding these last authors, we formulated the equations differently. In the first place, Iacono \cite{Iacono} does not properly treat some of the terms regarding the CGL closure in the Grad-Shafranov equation, since applies the chain rule of quantities like $p_\parallel$ which are not flux functions. On the other hand, Beskin \cite{Beskin} does treat these terms properly, however, since he finds a different version of the Bernoulli equation by projecting the momentum equation over $\vec{v}$ (instead of $\vec{B}$ like Hameiri \cite{Hameiri}), he reaches a longer, more complicated version of the equations. Thus, the following section shows how I reached a compact form of the equations similar to that of Hameiri and Iacono but doing the proper treatment of the closure terms like Beskin. 

\section{Adding pressure anisotropy: the new G.S.B. system of equations}

This section presents a detailed derivation of the anisotropic Grad-Shafranov equation. I believe it is valuable since the equations require a long and careful treatment, which is not explained in detail in any textbook or article. However, the reader can find a summary at the end of the section if he/she wishes to skip several pages of algebraic manipulations.

Pressure anisotropy is introduced in the pressure tensor $\textbf{P}$ as explained in section 2.1. The momentum equation is now

\begin{equation*}
    \rho (\vec{v}\cdot \nabla)\vec{v}=\vec{J}\times \vec{B} -\nabla \cdot \textbf{P}.
\end{equation*}

Substituting expression \ref{pressuretensor} for $\textbf{P}$ yields

\begin{equation*}
    \rho (\vec{v} \cdot \nabla) \vec{v}=\vec{J}\times \vec{B} -\nabla p_{\perp}-\nabla \cdot (\sigma \vec{B} \vec{B}).
\end{equation*}

The last term can be expanded using the zero-divergence condition on $\vec{B}$ as

\begin{equation*}
    \nabla \cdot (\sigma \vec{B} \vec{B})=[\nabla \cdot (\sigma \vec{B})]\vec{B}+[(\sigma \vec{B})\cdot \nabla ]\vec{B}= (\vec{B} \cdot \nabla \sigma) \vec{B} + \sigma (\vec{B} \cdot \nabla) \vec{B},
\end{equation*}

which can be introduced in the momentum equation to find

\begin{equation}
    \rho (\vec{v} \cdot \nabla) \vec{v} +\nabla p_{\perp} +(\vec{B} \cdot \nabla \sigma) \vec{B} +\sigma (\vec{B} \cdot \nabla) \vec{B} = \vec{J} \times \vec{B}.
    \label{momentum3}
\end{equation}

Similarly to section 2.3, it is convenient to expand the convective terms using expression \ref{directionalderivative2} to give

\begin{equation*}
    \rho \nabla \left(\frac{v^2}{2}\right)-\rho \vec{v} \times (\nabla \times \vec{v})+\nabla p_{\perp} +(\vec{B} \cdot \nabla \sigma) \vec{B} +\sigma \nabla\left(\frac{B^2}{2}\right) -\sigma \vec{B} \times (\nabla \times \vec{B})= \vec{J} \times \vec{B}
\end{equation*}

where $\vec{J}$ can be recognized in the rotational of $\vec{B}$ to reach the final form

\begin{equation}
    \rho \nabla \left(\frac{v^2}{2}\right)-\rho \vec{v} \times (\nabla \times \vec{v})+\nabla p_{\perp} +(\vec{B} \cdot \nabla \sigma) \vec{B} +\sigma \nabla\left(\frac{B^2}{2}\right) = (1-\mu_0 \sigma)\vec{J} \times \vec{B}.
    \label{momentum4}
\end{equation}

Note crucially that Ohm's law is unaffected by anisotropy and thus, the results reached in section 2.3 are still valid for this case. We remind the reader that, performing the three projections over Ohm's law, one finds that $\chi(\psi)$ and $\Phi(\psi)$ are flux functions plus relation \ref{potential} for the derivative of the electric potential. 

Since I now consider the double-adiabatic closure, the procedure followed in section 2.3 to prove that the entropy $S(\psi)$ was a flux function can be repeated for the invariants $S_1$ and $S_2$ using their conservation equations \ref{s1} and \ref{s2}. Thus, we already have a total of four flux functions: $\chi(\psi), \; \Phi(\psi), \; S_1(\psi)$ and $S_2(\psi)$.

The general procedure is followed now, performing the three usual projections of the momentum equation.

\textbf{1) Firstly, the projection over $\nabla \phi$} to find an even more general expression for the flux function $K(\psi)$,

\begin{equation*}
    \nabla \phi \cdot\left(\rho  (\vec{v} \cdot \nabla )\vec{v}+\nabla p_{\perp} +(\vec{B} \cdot \nabla \sigma) \vec{B} +\sigma (\vec{B} \cdot \nabla )\vec{B}= \vec{J} \times \vec{B}\right).
\end{equation*}

Here, I will use form \ref{momentum3} of the momentum equation before expanding the convective terms. The second term with the gradient of perpendicular pressure will vanish thanks to axisymmetry. We will use \ref{directionalderivative} to expand the convective terms in  the first and fourth terms

\begin{equation*}
    \rho (\vec{v} \cdot \nabla) \vec{v} \cdot \nabla \phi = -\frac{1}{R^2} \frac{\partial \chi}{\partial Z} \frac{\partial v_\phi}{\partial R} + \frac{1}{R^2} \frac{\partial \chi}{\partial R} \frac{\partial v_\phi}{\partial Z} - \frac{v_\phi}{R^3} \frac{\partial \chi}{ \partial Z}
\end{equation*}

\begin{equation*}
    \sigma (\vec{B} \cdot \nabla )\vec{B} \cdot \nabla \phi=-\frac{\sigma}{R^2}\frac{\partial \psi}{\partial Z}\frac{\partial B_\phi}{\partial R}+\frac{\sigma}{R^2} \frac{\partial \psi}{\partial R} \frac{\partial B_\phi}{\partial Z}-\frac{\sigma B_\phi}{R^3} \frac{\partial \psi}{\partial Z}.
\end{equation*}

As we know from previous calculations at \ref{JcrossB}, the $\vec{J} \times \vec{B}$ term looks like

\begin{equation*}
    (\vec{J} \times \vec{B})\cdot \nabla \phi= -\frac{1}{\mu_0 R^3} \frac{\partial (RB_\phi)}{\partial R}\frac{\partial \psi}{\partial Z}+\frac{1}{R^2\mu_0} \frac{\partial B_\phi}{\partial Z} \frac{\partial \psi}{\partial R},
\end{equation*}

and the remaining term can be developed as 

\begin{equation*}
    (\nabla \phi \cdot \vec{B}) (\vec{B} \cdot \nabla \sigma)=[\cancelto{0}{\nabla \phi \cdot (\nabla \phi \times \nabla \phi)}+\nabla \phi \cdot (F\nabla \phi)][(\nabla \psi \times \nabla \phi)\cdot \nabla \sigma + \cancelto{0}{(F\nabla \phi)\cdot \nabla \sigma}]=\frac{F}{R^2} (\nabla \psi \times \nabla \phi)\cdot \nabla \sigma
\end{equation*}

\begin{equation*}
    (\nabla \phi \cdot \vec{B}) (\vec{B} \cdot \nabla \sigma)=\frac{F}{R^3} \left( -\frac{\partial \psi}{\partial Z}\frac{\partial \sigma}{\partial R} +\frac{\partial \psi}{\partial R}\frac{\partial \sigma}{\partial Z}\right).
\end{equation*}

Gathering all terms, we have

\begin{equation*}
\begin{aligned}
    -\frac{1}{R^2} \frac{\partial \chi}{\partial Z} \frac{\partial v_\phi}{\partial R} + \frac{1}{R^2} \frac{\partial \chi}{\partial R} \frac{\partial v_\phi}{\partial Z} - \frac{v_\phi}{R^3} \frac{\partial \chi}{ \partial Z}-\frac{\sigma}{R^2}\frac{\partial \psi}{\partial Z}\frac{\partial B_\phi}{\partial R}+\frac{\sigma}{R^2} \frac{\partial \psi}{\partial R} \frac{\partial B_\phi}{\partial Z}-\frac{\sigma B_\phi}{R^3} \frac{\partial \psi}{\partial Z} +\frac{F}{R^3} \left( -\frac{\partial \psi}{\partial Z}\frac{\partial \sigma}{\partial R} +\frac{\partial \psi}{\partial R}\frac{\partial \sigma}{\partial Z}\right) \\+\frac{1}{\mu_0 R^3} \frac{\partial (RB_\phi)}{\partial R}\frac{\partial \psi}{\partial Z}-\frac{1}{R^2\mu_0} \frac{\partial B_\phi}{\partial Z} \frac{\partial \psi}{\partial R}=0
\end{aligned}
\end{equation*}

which we can multiply by $\mu_0R^3$ and develop as

\begin{equation*}
\begin{aligned}
    -\mu_0 R\frac{\partial \chi}{\partial Z} \frac{\partial v_\phi}{\partial R} + \mu_0R \frac{\partial \chi}{\partial R} \frac{\partial v_\phi}{\partial Z} -  \mu_0v_\phi\frac{\partial \chi}{ \partial Z}-\mu_0 \sigma R\frac{\partial \psi}{\partial Z}\frac{\partial B_\phi}{\partial R}+\mu_0\sigma R \frac{\partial \psi}{\partial R} \frac{\partial B_\phi}{\partial Z}-\mu_0\sigma B_\phi \frac{\partial \psi}{\partial Z} \\ +\mu_0F \left( -\frac{\partial \psi}{\partial Z}\frac{\partial \sigma}{\partial R} +\frac{\partial \psi}{\partial R}\frac{\partial \sigma}{\partial Z}\right) + \frac{\partial (RB_\phi)}{\partial R}\frac{\partial \psi}{\partial Z}-R \frac{\partial B_\phi}{\partial Z} \frac{\partial \psi}{\partial R}=0
\end{aligned}
\end{equation*}

\vspace{2pt}

\begin{equation*}
\begin{aligned}
    \mu_0R \frac{\partial \chi}{\partial R} \frac{\partial v_\phi}{\partial Z}-\mu_0\frac{\partial \chi}{\partial Z}\frac{\partial (v_\phi R)}{\partial R} +\mu_0\sigma \left(  \frac{\partial \psi}{\partial R} \frac{\partial F}{\partial Z} -  \frac{\partial \psi}{\partial Z} \frac{\partial F}{\partial R} \right)   
    +\mu_0F \left( -\frac{\partial \psi}{\partial Z}\frac{\partial \sigma}{\partial R} +\frac{\partial \psi}{\partial R}\frac{\partial \sigma}{\partial Z}\right) \\+ \frac{\partial (RB_\phi)}{\partial R}\frac{\partial \psi}{\partial Z}-R \frac{\partial B_\phi}{\partial Z} \frac{\partial \psi}{\partial R}=0
\end{aligned}
\end{equation*}

\begin{equation*}
    \frac{\partial \psi}{\partial R}\frac{\partial (\mu_0 \chi' v_\phi R)}{\partial Z}-\frac{\partial \psi}{\partial Z}\frac{\partial (\mu_0\chi'v_\phi R)}{\partial R}+ \frac{\partial \psi}{\partial R} \frac{\partial (\mu_0 \sigma F)}{\partial Z} -\frac{\partial \psi}{\partial Z} \frac{\partial (\mu_0 \sigma F)}{\partial R}+ \frac{\partial F}{\partial R}\frac{\partial \psi}{\partial Z}- \frac{\partial F}{\partial Z} \frac{\partial \psi}{\partial R}=0
\end{equation*}

\begin{equation*}
    -\frac{\partial \psi}{\partial Z} \frac{\partial }{\partial R} (F(1-\mu_0\sigma)-\mu_0\chi'v_\phi R)+\frac{\partial \psi}{\partial R} \frac{\partial}{\partial Z}(F(1-\mu_0\sigma)-\mu_0\chi' v_\phi R)=0
\end{equation*}

\begin{equation*}
    \nabla \psi \times \nabla (F(1-\mu_0\sigma)-\mu_0\chi' v_\phi R)=0.
\end{equation*}

From this last step we can extract the flux function, which now includes an extra term due to the pressure anisotropy

\begin{equation}
    \boxed{K(\psi)=R B_\phi (1-\mu_0\sigma) -\mu_0 \chi' v_\phi R
    \label{K3}}
\end{equation}

or, modifying the expression as we did in section 2.3,

\begin{equation}
    \boxed{K(\psi)=RB_\phi (1-\mu_0\sigma -M_p^2)-\mu_0R^2 \chi' \Phi'}.
    \label{K4}
\end{equation}

Let us now obtain some relations that will be useful for the last projection. The condition \ref{potential} on $\Phi'$ can be recast into the following form

\begin{equation}
    \Phi'=\frac{1}{\rho R^2}(F_v-\chi'F).
    \label{potential2}
\end{equation}

Subsequently, the second definition \ref{K4} of the flux function $K$ can be used to express $F$ as

\begin{equation}
    F=\frac{K+\mu_0 R^2 \chi' \Phi'}{1-\mu_0 \sigma -M_p^2}.
    \label{F3}
\end{equation}

Then, rearranging \ref{potential2} and using this last result $F_v$ can be expressed as

\begin{equation}
    F_v=\frac{K\chi'+(1-\mu_0\sigma)\rho R^2 \Phi'}{1-\mu_0\sigma-M_p^2}.
    \label{F_v3}
\end{equation}

\textbf{2) Secondly, the projection over $\vec{B}$} to find Bernoulli's function

\begin{equation*}
    \vec{B} \cdot [ \nabla \left(\frac{v^2}{2}\right)-\vec{v} \times (\nabla \times \vec{v})+\frac{1}{\rho}\nabla p_{\perp} +\frac{1}{\rho}(\vec{B} \cdot \nabla \sigma) \vec{B} +\frac{1}{\rho}\sigma \nabla\left(\frac{B^2}{2}\right) = \frac{1}{\rho}(1-\mu_0 \sigma)\vec{J} \times \vec{B}].
\end{equation*}

Here, the $\vec{J} \times \vec{B}$ term disappears as usual. We will first treat the two terms involving $\vec{v}$ by developing the curl of the velocity using definition $\ref{velocity1}$

\begin{equation*}
    \nabla \times \vec{v} = \nabla \times \left( \frac{\chi'}{\rho}\nabla \psi \times \nabla \phi +\frac{F_v}{\rho } \nabla \phi\right)=
\end{equation*}

\begin{equation*}
    =\textcolor{red}{\frac{\chi'}{\rho} \nabla \times (\nabla \psi \times \nabla \phi)} + \textcolor{blue}{\nabla \left( \frac{\chi'}{\rho}\right) \times (\nabla \psi \times \nabla \phi)} +\frac{F_v}{\rho} \cancelto{0}{(\nabla \times \nabla\phi)} +\nabla \left( \frac{F_v}{\rho}\right)\times \nabla \phi.
\end{equation*}

Let us develop the red and the blue terms using relations \ref{curl} and \ref{tripleproduct1} from the appendix:

\begin{equation*}
    \textcolor{red}{\frac{\chi'}{\rho} \nabla \times (\nabla \psi \times \nabla \phi)}=\cancelto{0}{(\nabla \cdot \nabla \phi)}\nabla \psi - (\nabla \cdot \nabla \psi )\nabla \phi+ (\nabla \phi \cdot \nabla)\nabla \psi -(\nabla \psi \cdot \nabla ) \nabla \phi  
\end{equation*}

\begin{equation*}
    \textcolor{blue}{\nabla \left( \frac{\chi'}{\rho}\right) \times (\nabla \psi \times \nabla \phi)}=\nabla \psi \cancelto{0}{\left( \nabla \phi \cdot \nabla \left( \frac{\chi'}{\rho}\right)  \right)} -\nabla \phi \left( \nabla \left( \frac{\chi'}{\rho}\right) \cdot \nabla \psi
 \right)
\end{equation*}

where both vanishing terms disappear thanks to the axisymmetry argument once more. Substitution yields 

\begin{equation*}
    \nabla \times \vec{v}=\frac{\chi'}{\rho}\left( \textcolor{blue}{(\nabla \phi \cdot \nabla)\nabla \psi} -\textcolor{red}{(\nabla \psi \cdot \nabla) \nabla \phi} -(\nabla \cdot \nabla \psi)\nabla \phi \right)-\left(  \nabla \left(\frac{\chi'}{\rho}\right)\cdot \nabla \psi\right) \nabla \phi + \nabla \left( \frac{F_v}{\rho}\right) \times \nabla \phi.
\end{equation*}

Highlighted in blue and red are now two convective-like terms which can be expanded using expression \ref{directionalderivative} and remembering $\partial_\phi=0$, $(\nabla \phi)_R=(\nabla \phi)_Z=(\nabla \psi)_\phi=0$ and $(\nabla \phi)_\phi=1/R$:

\begin{equation*}
    \textcolor{blue}{(\nabla \phi \cdot \nabla)\nabla \psi}=\frac{1}{R}(\nabla R \cdot \nabla \psi) \nabla \phi
\end{equation*}

\begin{equation*}
    \textcolor{red}{(\nabla \psi \cdot \nabla) \nabla \phi}=-\frac{1}{R}(\nabla R \cdot \nabla \psi)\nabla \phi.
\end{equation*}

The final expression for the curl yields

\begin{equation}
    \nabla \times \vec{v}=\left[ \frac{\chi'}{\rho} \left( \frac{2}{R}(\nabla R \cdot \nabla \psi) -(\nabla \cdot \nabla \psi)\right) -\nabla \left( \frac{\chi'}{\rho}\cdot \nabla \psi \right)\right] \nabla \phi +\nabla \left(  \frac{F_v}{\rho}\right) \times \nabla \phi.
    \label{curlv}
\end{equation}

Returning now to the second term in the main equation, we have

\begin{equation*}
    \vec{B}\cdot (-\vec{v}\times (\nabla \times \vec{v}))=(\nabla \times \vec{v})\cdot (\vec{v}\times \vec{B})=(\nabla \times \vec{v})\cdot \nabla (\Phi (\psi)) = \Phi' (\nabla \times \vec{v})\cdot  \nabla \psi
\end{equation*}

where Ohm's law was used to rewrite $\vec{v}\times \vec{B}$. Note crucially, that the first term in \ref{curlv} will now disappear since $\nabla \phi \cdot \nabla \psi=0$, so one can write

\begin{equation*}
    \vec{B}\cdot (-\vec{v}\times (\nabla \times \vec{v}))=\Phi' \left[ \nabla \left(\frac{F_v}{\rho} \right) \times \nabla \phi \right] \cdot \nabla \psi= -\Phi' \nabla \left( \frac{F_v}{\rho} \right) \cdot (\nabla \psi \times \nabla \phi)=
\end{equation*}

\begin{equation*}
    =-\left[\nabla \left( \frac{F_v \Phi'}{\rho} \right) - \frac{F_v}{\rho} \nabla \Phi' \right] \cdot (\nabla \psi \times \nabla \phi)= -\nabla \left( \frac{F_v \Phi'}{\rho} \right) \cdot (\nabla \psi \times \nabla \phi) +\frac{F_v}{\rho} \Phi'' \cancelto{0}{\nabla \psi \cdot (\nabla \psi \times \nabla \phi)}.
\end{equation*}

Finally, thanks to axisymmetry, any terms of the form $\nabla (\;) \cdot \vec{u}_\phi$ will be 0, so one can conveniently add a term like the one in red below to recover $\vec{B}$

\begin{equation*}
     \vec{B}\cdot (-\vec{v}\times (\nabla \times \vec{v}))= -\nabla \left( \frac{F_v \Phi'}{\rho} \right) \cdot (\nabla \psi \times \nabla \phi)  - \textcolor{red}{B_\phi \nabla \left( \frac{F_v\Phi'}{\rho}\right) \cdot \vec{u}_\phi}
\end{equation*}

\begin{equation}
    \vec{B}\cdot (-\vec{v}\times (\nabla \times \vec{v}))= -\vec{B} \cdot \nabla \left( \frac{F_v \Phi'}{\rho}\right). 
\end{equation}

Grouping this term with the other velocity related term in the projection, one has

\begin{equation*}
    \vec{B} \cdot \nabla \left(\frac{v^2}{2}- \frac{F_v \Phi'}{\rho}\right)+\vec{B} \cdot \left( \frac{1}{\rho}\nabla p_{\perp} +\frac{1}{\rho}(\vec{B} \cdot \nabla \sigma) \vec{B} +\frac{1}{\rho}\sigma \nabla\left(\frac{B^2}{2}\right) \right) = 0.
\end{equation*}

As for the other three terms coming from the pressure tensor, $\vec{B}$ can be expanded using definition \ref{magneticfield}:

\begin{equation*}
    \frac{1}{\rho} \vec{B} \cdot \nabla p_\perp = \frac{1}{\rho} (\nabla \psi \times \nabla \phi) \cdot \nabla p_\perp
\end{equation*}

\begin{equation*}
    \frac{1}{\rho} B^2 (\vec{B}\cdot \nabla \sigma)=\frac{1}{\rho} B^2 (\nabla \psi \times \nabla \phi) \cdot \nabla \sigma 
\end{equation*}

\begin{equation*}
    \frac{1}{\rho}\sigma\vec{B} \cdot \nabla \left(\frac{B^2}{2}\right)=\frac{1}{\rho} \sigma (\nabla \psi \times \nabla \phi) \cdot \nabla \left( \frac{B^2}{2}\right).
\end{equation*}

Taking common factor between the three terms one reaches

\begin{equation*}
    (\nabla \psi \times \nabla \phi) \cdot \left[\frac{B^2}{\rho}\nabla \sigma + \frac{\sigma}{\rho}\nabla \left(\frac{B^2}{2}\right) + \frac{1}{\rho} \nabla p_\perp \right]= (\nabla \psi \times \nabla \phi) \cdot \left[ \frac{1}{\rho} \nabla \left(\sigma B^2\right) -\frac{\sigma}{\rho} \nabla \left( \frac{B^2}{2}\right) +\frac{1}{\rho} \nabla p_\perp \right]
\end{equation*}

where the definition of $\sigma$ is used to obtain

\begin{equation*}
    = (\nabla \psi \times \nabla \phi) \cdot\left[\frac{1}{\rho} \nabla p_\parallel -\frac{p_\parallel}{\rho B^2} \nabla \left( \frac{B^2}{2}\right) +\frac{p_\perp}{\rho B^2} \nabla \left( \frac{B^2}{2}\right) \right].
\end{equation*}

At this point, we will use the invariants $S_1$ and $S_2$ to group all these terms. Note crucially that, relations \ref{s1} and \ref{s2} in the steady case reduce to

\begin{equation*}
    \vec{v} \cdot \nabla S_{1,2}=0  \; \; ; \; \; (\nabla \psi \times \nabla \phi)\cdot \nabla S_{1,2}=0,
\end{equation*}

which has the same common factor as the equation above. Since they are 0, we can add terms of this kind multiplied by any scalar we wish. Thus, we can conveniently add the following blue and red terms to obtain

\begin{equation*}
    \nabla \left(\frac{p_\parallel}{\rho}\right)+\frac{p_\parallel}{\rho^2}\nabla\rho -\frac{p_\parallel}{\rho B}\nabla B +\textcolor{blue}{\frac{\rho^2}{2B^2}\nabla \left(\frac{p_\parallel B^2}{\rho^3}\right)}+\frac{p_\perp}{\rho B}\nabla B +\textcolor{red}{B\nabla \left(\frac{p_\perp}{\rho B}\right)}=
\end{equation*}

\begin{equation*}
    \nabla \left(\frac{p_\parallel}{\rho}\right)+\cancel{\frac{p_\parallel}{\rho^2}\nabla\rho} -\bcancel{\frac{p_\parallel}{\rho B}\nabla B} +\textcolor{blue}{\nabla \left(\frac{p_\parallel}{2\rho}\right)+\bcancel{\frac{p_\parallel}{\rho B}\nabla B} -\cancel{\frac{p_\parallel}{\rho^2}\nabla \rho}}+\cancel{\frac{p_\perp}{\rho B}\nabla B} +\textcolor{red}{\nabla \left(\frac{p_\perp}{\rho}\right)-\cancel{\frac{p_\perp}{\rho B}\nabla B}}
\end{equation*}

\begin{equation*}
    =\nabla \left(\frac{3}{2}\frac{p_\parallel}{\rho}+\frac{p_\perp}{\rho} \right).
\end{equation*}

As we did before, we can add this same term multiplied by the toroidal magnetic field (since it will be 0 thanks to axisymmetry) to recover $\vec{B}$

\begin{equation*}
    (\nabla \psi \times \nabla \phi) \cdot \nabla \left(\frac{3}{2}\frac{p_\parallel}{\rho}+\frac{p_\perp}{\rho} \right) + F \nabla \phi \cdot \nabla \left(\frac{3}{2}\frac{p_\parallel}{\rho}+\frac{p_\perp}{\rho} \right) = \vec{B} \cdot \nabla \left(\frac{3}{2}\frac{p_\parallel}{\rho}+\frac{p_\perp}{\rho} \right).
\end{equation*}

Gathering all terms, the projection over $\vec{B}$ yields

\begin{equation*}
    \vec{B} \cdot \nabla \left(\frac{v^2}{2}- \frac{F_v \Phi'}{\rho} + \frac{3}{2}\frac{p_\parallel}{\rho}+\frac{p_\perp}{\rho}\right) = 0
\end{equation*}

and integrating this equation leads to the anisotropic Bernoulli equation

\begin{equation}
    H(\psi)=\frac{v^2}{2}- \frac{F_v \Phi'}{\rho} + \frac{1}{\rho}\left(\frac{3}{2}p_\parallel+p_\perp\right).
    \label{bernoulli2}
\end{equation}

Using definition \ref{velocity2} for $\vec{v}$, the first term  in \ref{bernoulli2} can be expanded as

\begin{equation*}
    \frac{v^2}{2}=\frac{1}{2}\left(\frac{\chi'}{\rho}\vec{B}+R\Phi' \vec{u}_\phi\right)\cdot \left(\frac{\chi'}{\rho}\vec{B}+R\Phi' \vec{u}_\phi\right)=\frac{(\chi')^2B^2}{2\rho^2}+\frac{R\chi' \Phi' B_\phi}{\rho}+\frac{R^2(\Phi')^2}{2}
\end{equation*}

and using the relation of the electric potential \ref{potential} the second term in \ref{bernoulli2} is rewritten as

\begin{equation*}
    -\frac{F_v \Phi'}{\rho}=- R^2 (\Phi')^2 -\frac{R B_\phi \Phi' \chi'}{\rho}
\end{equation*}

and we finally reach a form of Bernoulli's equation similar to the isotropic case \ref{bernoulli}

\begin{equation}
    \boxed{H(\psi)= \frac{\chi'^2(\psi)}{2\rho^2}B^2- \frac{R^2 \Phi'^2(\psi)}{2}+ \frac{1}{\rho}\left(\frac{3}{2}p_\parallel+p_\perp\right)}.
    \label{bernoulli3}
\end{equation}

The only difference lies in the last term, which is related to the closure. This form of Bernoulli's equation is in agreement with Iacono \cite{Iacono}, but not Beskin since he projects over $\vec{v}$ instead of $\vec{B}$ \cite{Beskin}.

\textbf{3) Thirdly, projecting over $\nabla \psi$} to find the anisotropic Grad-Shafranov equation:

\begin{equation*}
    \nabla \psi \cdot ( \rho \nabla \left(\frac{v^2}{2}\right)-\rho \vec{v} \times (\nabla \times \vec{v})+\nabla p_{\perp} +(\vec{B} \cdot \nabla \sigma) \vec{B} +\sigma \nabla\left(\frac{B^2}{2}\right) = (1-\mu_0 \sigma)\vec{J} \times \vec{B}).
\end{equation*}

We will first carefully rewrite some terms. Firstly, using the form \ref{bernoulli2} of Bernoulli's equation, we can expand the first term as

\begin{equation}
    \rho \nabla \left( \frac{v^2}{2} \right) \cdot \nabla \psi = \rho H' |\nabla \psi|^2 - \rho \nabla \left( \frac{1}{\rho} \left(\frac{3}{2}p_\parallel + p_\perp\right) \right) \cdot\nabla \psi + \rho \nabla \left( \frac{F_v \Phi'}{\rho} \right) \cdot \nabla \psi.
    \label{result1}
\end{equation}

The fourth term $(\vec{B}\cdot \sigma)\vec{B}$ will vanish since $\nabla \psi$ is perpendicular to $\vec{B}$ by definition. Then, the $\vec{J} \times \vec{B}$ is easily developed using the result \ref{JcrossB} from section 2.2:

\begin{equation}
    [(1-\mu_0 \sigma) \vec{J} \times \vec{B} ] \cdot \nabla \psi = \frac{1}{\mu_0} (1-\mu_0 \sigma) \left( -\nabla \cdot \left( \frac{\nabla \psi}{R^2}\right) |\nabla \psi|^2 - \frac{\nabla F^2}{2 R^2} \cdot \nabla \psi \right).
    \label{result2}
\end{equation}

The term involving the curl of $\vec{v}$ requires more work. Let us start by using the result we obtained in \ref{curlv} to expand the expression

\begin{equation*}
    -\rho \vec{v} \times (\nabla \times \vec{v})=(\nabla \times \vec{v}) \times \rho \vec{v} =
\end{equation*}

\begin{equation*}
    =\left( \left[ \frac{\chi'}{\rho} \left( \frac{2}{R}(\nabla R \cdot \nabla \psi) -(\nabla \cdot \nabla \psi)\right) -\nabla \left( \frac{\chi'}{\rho}\cdot \nabla \psi \right)\right] \nabla \phi +\nabla \left(  \frac{F_v}{\rho}\right) \times \nabla \phi \right) \times (\chi' \nabla \psi \times \nabla \phi + F_v \nabla \phi)=
\end{equation*}

\begin{equation*}
\begin{aligned}
    =-\chi' \left[ -\frac{2\chi'}{\rho R} \nabla R \cdot \nabla \psi 
 + \frac{\chi'}{\rho} (\nabla \cdot \nabla \psi) +\chi' \left( \nabla \left( \frac{1}{\rho}\right)\cdot \nabla \psi \right)) +\frac{\chi''}{\rho} |\nabla \psi|^2\right] \textcolor{blue}{(\nabla \phi \times (\nabla \psi \times \nabla \phi))} \\ 
 + \chi' \left( \nabla \left(\frac{F_v}{\rho}\right) \times \nabla \phi \right) \times (\nabla \psi \times \nabla \phi)+F_v \textcolor{red}{\left( \nabla \left(\frac{F_v}{\rho} \right)\times \nabla \phi \right)\times \nabla \phi}=.
\end{aligned}
\end{equation*}

The blue and red terms can be treated using \ref{tripleproduct1} and \ref{tripleproduct2}, and for the middle term, we use the rule for a quadruple product given by \ref{cuadruple}

\begin{equation*}
    \textcolor{blue}{(\nabla \phi \times (\nabla \psi \times \nabla \phi))}=\frac{1}{R^2} \nabla \psi
\end{equation*}

\begin{equation*}
    \left( \nabla \left(\frac{F_v}{\rho}\right) \times \nabla \phi \right) \times (\nabla \psi \times \nabla \phi) = \left( \nabla \left(\frac{F_v}{\rho} \right) \cdot (\nabla \psi \times \nabla \phi)\right) \nabla \phi
\end{equation*}

\begin{equation*}
    \textcolor{red}{\left( \nabla \left(\frac{F_v}{\rho} \right)\times \nabla \phi \right)\times \nabla \phi}=-\frac{1}{R^2}\nabla \left( \frac{F_v}{\rho}\right)
\end{equation*}

which we can substitute to get

\begin{equation*}
\begin{aligned}
    =-\left[ \frac{\chi' \chi''}{\rho R^2}|\nabla \psi|^2 + \frac{\chi'^2}{R^2}\left(\nabla \left(\frac{1}{\rho}\right) \cdot \nabla \psi\right) + \frac{\chi'^2}{\rho R^2}(\nabla \cdot \nabla \psi) -\frac{2 \chi'^2}{\rho R^3} \nabla R \nabla \psi \right] \nabla \psi \\ +
    \chi' \left( \nabla \left( \frac{F_v}{\rho}\right) \cdot (\nabla \psi \times \nabla \phi)\right) \nabla \phi - \frac{F_v}{R^2} \nabla \left( \frac{F_v}{\rho}\right).
\end{aligned}
\end{equation*}

Focusing our attention in the terms inside the square bracket, by using the same principle as in integration by parts we can rearrange the term as follows

\begin{equation*}
    \left[ \frac{\chi' \chi''}{\rho R^2}|\nabla \psi|^2 + \frac{\chi'^2}{R^2}\left(\nabla \left(\frac{1}{\rho}\right) \cdot \nabla \psi\right) + \frac{\chi'^2}{\rho R^2}(\nabla \cdot \nabla \psi) -\frac{2 \chi'^2}{\rho R^3} \nabla R \nabla \psi \right] =
\end{equation*}

\begin{equation*}
    =\frac{\chi' \chi''}{\rho R^2} |\nabla \psi|^2+\cancel{\nabla \left( \frac{\chi'^2}{\rho R^2}\right) \cdot \nabla \psi} -\frac{1}{\rho} \nabla \left( \frac{\chi''}{R^2} \right) \cdot \nabla \psi + \nabla \cdot \left( \frac{\chi'^2}{\rho R^2} \nabla \psi \right) - \cancel{\nabla \left( \frac{\chi'^2}{\rho R^2}\right) \cdot \nabla \psi}-\frac{2 \chi'^2}{\rho R^3} \nabla R \cdot \nabla \psi=
\end{equation*}

\begin{equation*}
    =-\frac{\chi' \chi''}{\rho R^2} |\nabla \psi|^2 + \nabla \cdot \left( \frac{\chi'^2}{\rho R^2} \nabla \psi \right) + \left( \frac{2\chi' \chi''}{\rho R^2}\nabla \psi -\frac{1}{\rho} \nabla \left(\frac{\chi'^2}{R^2} \right)- \frac{2\chi'^2}{\rho R^3}\nabla R\right) \cdot \nabla \psi=
\end{equation*}

\begin{equation*}
    =-\frac{\chi' \chi''}{\rho R^2} |\nabla \psi|^2 + \nabla \cdot \left( \frac{\chi'^2}{\rho R^2} \nabla \psi \right) + \left( \frac{d/d\psi (\chi'^2) \nabla \psi}{\rho R^2} - \frac{R^2 \nabla (\chi'^2)-\chi'^2 \nabla (R^2)}{\rho R^4}-\frac{2 \chi'^2}{\rho R^3} \nabla R\right) \cdot \nabla \psi=
\end{equation*}

\begin{equation*}
    =-\frac{\chi' \chi''}{\rho R^2} |\nabla \psi|^2 + \nabla \cdot \left( \frac{\chi'^2}{\rho R^2} \nabla \psi \right) + \left( \cancel{\frac{\nabla (\chi'^2)}{\rho R^2}}-\cancel{\frac{\nabla (\chi'^2)}{\rho R^2}} +\bcancel{\frac{2 \chi'^2 R \nabla R}{\rho R^4}}- \bcancel{\frac{2 \chi'^2 }{\rho R^3} \nabla R} \right) \cdot \nabla \psi.
\end{equation*}

Finally yielding

\begin{equation*}
    \left[ \frac{\chi' \chi''}{\rho R^2}|\nabla \psi|^2 + \frac{\chi'^2}{R^2}\left(\nabla \left(\frac{1}{\rho}\right) \cdot \nabla \psi\right) + \frac{\chi'^2}{\rho R^2}(\nabla \cdot \nabla \psi) -\frac{2 \chi'^2}{\rho R^3} \nabla R \nabla \psi \right] = \nabla \cdot \left( \frac{\chi'^2}{\rho R^2}\nabla \psi \right) -\frac{\chi' \chi''}{\rho R^2} |\nabla \psi|^2,
\end{equation*}

which means our term reduces to

\begin{equation*}
    \begin{aligned}
    -\rho \vec{v} \times (\nabla \times \vec{v})=- \left(\nabla \cdot \left( \frac{\chi'^2}{\rho R^2}\nabla \psi \right) -\frac{\chi' \chi''}{\rho R^2} |\nabla \psi|^2 \right)\nabla \psi +\chi'
     \left( \nabla \left( \frac{ F_v}{\rho}\right) \cdot (\nabla \psi \times \nabla \phi)\right) \nabla \phi - \frac{\rho}{2R^2} \nabla \left( \frac{F_v}{\rho}\right)^2.
\end{aligned}
\end{equation*}

Multiplying by $\nabla \psi$ yields

\begin{equation*}
    -(\rho \vec{v} \times (\nabla \times \vec{v}))\cdot \nabla \psi = \left[ \frac{\chi' \chi''}{\rho R^2} |\nabla \psi|^2 -\nabla \cdot \left( \frac{\chi'^2}{\rho R^2} \nabla \psi\right)\right] |\nabla \psi|^2 - \frac{\rho}{2 R^2} \nabla \left( \frac{F_v}{\rho}\right)^2 \cdot \nabla \psi
\end{equation*}

and finally using the definition of the Alfven poloidal Mach number \ref{mach} we get

\begin{equation}
    -(\rho \vec{v} \times (\nabla \times \vec{v}))\cdot \nabla \psi = \left[ \frac{\chi' \chi''}{\rho R^2} |\nabla \psi|^2 -\frac{1}{\mu_0}\nabla \cdot \left( \frac{M_p^2}{ R^2} \nabla \psi\right)\right] |\nabla \psi|^2 - \frac{\rho}{2 R^2} \nabla \left( \frac{F_v}{\rho}\right)^2 \cdot \nabla \psi
    \label{result3}
\end{equation}

which makes the result for the second term in the momentum equation.

After this long development, we return to the Grad-Shafranov equation gathering the partial results \ref{result1}, \ref{result2} and \ref{result3} along with the other terms that were not developed

\begin{equation*}
\begin{aligned}
    \nabla \psi \cdot \left(  - \rho \nabla \left( \frac{1}{\rho} \left(\frac{3}{2}p_\parallel + p_\perp\right) \right) +\rho \nabla \left( \frac{F_v \Phi'}{\rho} \right) +(1-\mu_0 \sigma)\frac{\nabla F^2}{2 \mu_0 R^2} - \frac{\rho}{2 R^2} \nabla \left( \frac{F_v}{\rho}  \right)^2 +\nabla p_{\perp} +\sigma \nabla\left(\frac{B^2}{2}\right) \right)\\+| \nabla \psi|^2 \left( \rho H' + \textcolor{blue}{\frac{1}{\mu_0} (1-\mu_0 \sigma) \nabla \cdot \left( \frac{\nabla \psi}{R^2}\right)} + \frac{\chi' \chi''}{\rho R^2} |\nabla \psi|^2-\textcolor{blue}{\frac{1}{\mu_0}\nabla \cdot \left( \frac{M_p^2}{ R^2} \nabla \psi\right)}  \right)
    =0.
\end{aligned}
\end{equation*}

The terms in blue can be grouped as follows

\begin{equation*}
    \frac{1}{\mu_0} (1-\mu_0 \sigma) \nabla \cdot \left(\frac{\nabla \psi}{R^2}\right) - \nabla \cdot \left( \frac{M_p^2}{\mu_0 R^2} \nabla \psi\right) = \frac{1}{\mu_0} \nabla \cdot \left(  (1-\mu_0 \sigma) \frac{\nabla \psi}{R^2}\right) +\frac{\nabla \psi}{R^2} \cdot \nabla \sigma  - \frac{1}{\mu_0} \nabla \cdot \left( \frac{M_p^2}{R^2}\nabla \psi \right) =
\end{equation*}

\begin{equation*}
    =\frac{1}{\mu_0} \nabla \cdot \left( (1-\mu_0\sigma -M_p^2 ) \frac{\nabla \psi}{R^2}\right) + \frac{\nabla \psi}{R^2} \cdot \nabla \sigma
\end{equation*}

which then results in

\begin{scriptsize}
\begin{equation}
\begin{aligned}
    \nabla \psi \cdot \left(  \rho \nabla \left( \frac{F_v \Phi'}{\rho} \right) +(1-\mu_0 \sigma)\frac{\nabla F^2}{2 \mu_0 R^2} - \frac{\rho}{2 R^2} \nabla \left( \frac{F_v}{\rho}  \right)^2 - \rho \nabla \left( \frac{1}{\rho} \left(\frac{3}{2}p_\parallel + p_\perp\right) \right) +\nabla p_{\perp} +\sigma \nabla\left(\frac{B^2}{2}\right) +\frac{|\nabla \psi|^2}{R^2}\nabla \sigma \right)
    \\+| \nabla \psi|^2 \left( \frac{1}{\mu_0} \nabla \cdot \left( (1-\mu_0\sigma -M_p^2 ) \frac{\nabla \psi}{R^2}\right)+ \rho H' +  \frac{\chi' \chi''}{\rho R^2} |\nabla \psi|^2  \right)
    =0.
    \label{result4}
\end{aligned}
\end{equation}
\end{scriptsize}

At this point, the strategy is as usual: rearrange the terms inside the first bracket and write them as a factor of $|\nabla \psi|^2$. For that, we shall start by working out the first three terms inside the $\nabla \psi$ bracket

\begin{equation*}
    (1-\mu_0 \sigma)\frac{\nabla F^2}{2 \mu_0 R^2} -\frac{\rho}{2R^2} \nabla \left( \frac{F_v}{\rho}\right)^2 +\rho \nabla \left( \frac{F_v \Phi'}{\rho} \right)= (1-\mu_0 \sigma)\frac{F \nabla F}{\mu_0 R^2} -\frac{F_v}{R^2}\nabla \left( \frac{F_v}{\rho}\right) + \rho \Phi' \nabla \left( \frac{F_v}{\rho} \right) + F_v \nabla \Phi'.
\end{equation*}

The two terms in the middle can be grouped using the relation \ref{potential2} for $\Phi'$, leading to

\begin{equation*}
    (1-\mu_0 \sigma)\frac{F \nabla F}{\mu_0 R^2}- \frac{F \chi'}{R^2} \nabla \left( \frac{F_v}{\rho} \right) + F_v \nabla \Phi'.
\end{equation*}

The gradient $\nabla (F_v/\rho)$ can also be calculated using relation \ref{potential2} for the electric potential as

\begin{equation*}
    \nabla \left( \frac{F_v}{\rho} \right)=\nabla \left( \frac{F\chi'}{\rho}+R^2 \Phi' \right) = \frac{\chi'}{\rho} \nabla F+\frac{F}{\rho}  \nabla  \chi' - \frac{F \chi'}{\rho^2} \nabla \rho +\Phi' \nabla R^2 +R^2 \nabla \Phi'
\end{equation*}

and plugging it back into the previous expression yields

\begin{equation*}
    =(1-\mu_0 \sigma)\frac{F \nabla F}{\mu_0 R^2}-\cancelto{\frac{M_p^2}{\mu_0}}{\frac{\chi'^2}{\rho}}\cdot \frac{F}{R^2} \nabla F -\frac{\chi' F^2}{\rho R^2} \nabla \chi' +\frac{F^2 \chi'^2}{\rho^2 R^2}\nabla \rho - \frac{F \chi' \Phi'}{R^2}\nabla R^2 - F\chi'\nabla \Phi'+ F_v \nabla \Phi'=
\end{equation*}

\begin{equation}
    =\frac{(1-\mu_0\sigma-M_p^2)}{\mu_0 R^2} F \nabla F - \frac{\chi' F^2}{\rho R^2} \nabla \chi' + \frac{F^2 \chi'^2}{\rho^2 R^2}\nabla \rho - \frac{F \chi' \Phi'}{R^2} \nabla R^2 + \rho R^2 \Phi' \nabla \Phi'
    \label{result5}
\end{equation}

where in the last step we used \ref{potential2} again. The last step, is to develop $\nabla F$ by using definition \ref{F3} for $F$:

\begin{equation*}
    \nabla F= \nabla \left( \frac{K + \mu_0 R^2 \chi' \Phi'}{1-\mu_0\sigma-M_p^2}\right)=
\end{equation*}

\begin{equation*}
    =\frac{(1-\mu_0\sigma-M_p^2)\nabla(K+\mu_0 R^2 \chi' \Phi')-\cancelto{F(1-\mu_0\sigma-M_p^2)}{(K+\mu_0 R^2 \chi \Phi')}\nabla (1-\mu_0\sigma-M_p^2)}{(1-\mu_0\sigma-M_p^2)^2}
\end{equation*}

\begin{equation*}
    \nabla F= \frac{\textcolor{blue}{\nabla(K+\mu_0 R^2 \chi' \Phi')}-F\textcolor{red}{\nabla (1-\mu_0\sigma-M_p^2)}}{(1-\mu_0\sigma-M_p^2)}.
\end{equation*}

Let us develop the terms in blue and red before continuing

\begin{equation*}
    \textcolor{blue}{\nabla(K+\mu_0 R^2 \chi' \Phi')}=\nabla K +\mu_0 \chi' \Phi' \nabla R^2 + \mu_0 R^2 \chi' \nabla \Phi' + \mu_0 R^2 \Phi' \nabla \chi'
\end{equation*}

\begin{equation*}
    \textcolor{red}{\nabla (1-\mu_0\sigma-M_p^2)}=\nabla \left(\frac{\mu_0 \chi'^2}{\rho}\right)-\mu_0\nabla\sigma=-\mu_0 \nabla\left( \frac{\chi'^2}{\rho}\right)-\mu_0\nabla\sigma=\frac{\mu_0 \chi'^2}{\rho^2}\nabla\rho -\mu_0\frac{2 \chi' \nabla \chi'}{\rho}-\mu_0\nabla\sigma.
\end{equation*}

Substitution yields

\begin{equation*}
    \nabla F= \frac{\nabla K +\mu_0 \chi' \Phi' \nabla R^2 +\mu_0 R^2 \chi'\nabla \Phi'+\mu_0R^2 \Phi' \nabla \chi' -F \frac{\mu_0\chi'^2}{\rho^2}\nabla \rho +\mu_0 F \frac{2 \chi' \nabla \chi'}{\rho}+F\mu_0\nabla\sigma}{(1-\mu_0 \sigma-M_p^2)}.
\end{equation*}

Thus, we can rewrite as

\begin{equation*}
    (1-\mu_0\sigma-M_p^2)F\nabla F= F\nabla K+\mu_0 \chi' \Phi' F \nabla R^2 + \mu_0 F \left( \frac{2 \chi'}{\rho}F +R^2 \Phi'\right) \nabla \chi' + F\mu_0 R^2 \chi' \nabla \Phi' -\mu_0 \frac{\chi'^2 F^2}{\rho^2} \nabla \rho+\mu_0F^2\nabla\sigma.
\end{equation*}

Plugging this into \ref{result5} yields

\begin{equation*}
\begin{aligned}
    \frac{1}{\mu_0 R^2} \left[  F \nabla K +\cancel{\mu_0\chi'\Phi' F \nabla R^2}+\mu_0 F \left( \frac{2 \chi'}{\rho}F + \textcolor{blue}{R^2 \Phi'}\right) \nabla \chi' + F \mu_0 R^2 \chi' \nabla \Phi' \right.\\ \left. - \bcancel{\mu_0 \frac{\chi'^2 F^2}{\rho^2}\nabla \rho} -\mu_0\frac{\chi'F^2}{\rho}\nabla \chi'+\bcancel{\mu_0\frac{\chi'^2 F^2}{\rho^2} \nabla \rho} -\cancel{\mu_0\chi' \Phi' F \nabla R^2} + \mu_0 \rho R^4 \Phi' \nabla \Phi'+ \mu_0F^2\nabla\sigma \right] =
\end{aligned}
\end{equation*}

and expanding the blue term according to \ref{potential2} we obtain

\begin{equation*}
\begin{aligned}
    =\frac{1}{\mu_0 R^2} \left( F\nabla K +\frac{\mu_0 F F_v}{\rho} \nabla \chi' -\cancel{\mu_0\frac{F^2 \chi'}{\rho} \nabla \chi'} +\cancel{2\mu_0 \frac{F^2 \chi'}{\rho}\nabla \chi'}-\cancel{\mu_0\frac{F^2 \chi'}{\rho} \nabla \chi'} \right. \\ \left. +\mu_0 R^2 \cancelto{F_v}{(F\chi' + \rho R^2 \Phi')} \nabla \Phi'  + \mu_0F^2\nabla\sigma \right)=
\end{aligned}
\end{equation*}

\begin{equation*}
    =\frac{1}{\mu_0 R^2}\left( F\nabla K +\mu_0 \frac{F F_v}{\rho} \nabla \chi' + \mu_0 R^2 F_v  \nabla \Phi'+ \mu_0F^2\nabla\sigma \right).
\end{equation*}

If we remember now that this expression was multiplied by $\nabla \psi$, three terms can already be expressed as a factor of $|\nabla \psi|^2$ since they involve gradients of the flux functions

\begin{equation*}
    \nabla \psi \cdot (...)=  |\nabla \psi|^2 \left(\frac{F K'}{\mu_0 R^2}+ \frac{F F_v}{\rho R^2} \chi'' + F_v \Phi''\right) + \nabla \psi \cdot \frac{F^2}{R^2}\nabla \sigma.
\end{equation*}

Using this result, one can return to the Grad-Shafranov equation and rewrite equation \ref{result4} as

\begin{equation}
\begin{aligned}
    \nabla \psi \cdot \left( - \rho \nabla \left( \frac{1}{\rho} \left(\frac{3}{2}p_\parallel + p_\perp\right) \right) +\nabla p_{\perp} +\sigma \nabla\left(\frac{B^2}{2}\right) +\frac{|\nabla \psi|^2}{R^2}\nabla \sigma +\frac{F^2}{R^2}\nabla \sigma  \right)
    \\+| \nabla \psi|^2 \left( \frac{1}{\mu_0} \nabla \cdot \left( (1-\mu_0\sigma -M_p^2 ) \frac{\nabla \psi}{R^2}\right)+ \rho H'  + \frac{\chi' \chi''}{\rho R^2} |\nabla \psi|^2 +\frac{F K'}{\mu_0 R^2}+ \frac{F F_v}{\rho R^2} \chi'' + F_v \Phi'' \right)
    =0.
    \label{result6}
\end{aligned}
\end{equation}

Now we are left to treat the terms regarding the anisotropy:

\begin{equation*}
    \nabla \psi \cdot \left(- \rho \nabla \left( \frac{1}{\rho} \left(\frac{3}{2}p_\parallel + p_\perp\right) \right) +\nabla p_{\perp} +\sigma \nabla\left(\frac{B^2}{2}\right) +B^2\nabla \sigma \right)
\end{equation*}

where we used definition \ref{magneticfield} of $\vec{B}$ to group the last two terms inside the $\nabla \psi$ bracket. Now, using the product rule for differentiation and the definition of $\sigma$ we can rearrange the last three terms as

\begin{equation*}
    \nabla \psi \cdot \left( - \rho \nabla   \left(\frac{3}{2}\frac{p_\parallel}{\rho} +\frac{p_\perp}{\rho}\right)  + \nabla p_\perp +\nabla (\sigma B^2) - \sigma \nabla \left(\frac{B^2 }{2}\right) \right)= \nabla \psi \cdot \left(  - \rho \nabla   \left(\frac{3}{2}\frac{p_\parallel}{\rho} +\frac{p_\perp}{\rho}\right)  + \nabla p_\parallel - \frac{\sigma}{2} \nabla B^2 \right)=
\end{equation*}

\begin{equation*}
     =\nabla \psi \cdot \left(\nabla p_\parallel -\frac{\sigma}{2} \frac{\nabla B}{B} - \rho \nabla \left( \frac{3}{2}\frac{p_\parallel}{\rho} + \frac{p_\perp}{\rho}\right)\right)= 
\end{equation*}

and substituting $\sigma$ everywhere and expanding the gradients

\begin{equation*}
    =\nabla \psi \cdot\left(\nabla p_\parallel - \frac{p_\parallel}{B} \nabla B+\frac{p_\perp}{B} \nabla B -\frac{3}{2}\nabla p_\parallel +\frac{3}{2}p_\parallel \frac{\nabla \rho}{\rho} - \nabla p_\perp +p_\perp \frac{\nabla \rho}{\rho}\right)=
\end{equation*}

\begin{equation}
    =-\nabla \psi \cdot \left(\frac{1}{2} \nabla p_\parallel + p_\parallel \frac{\nabla B}{B} - \frac{3}{2} p_\parallel \frac{\nabla \rho}{\rho} + \nabla p_\perp -p_\perp \frac{\nabla \rho}{\rho} - p_\perp \frac{\nabla B}{B}\right).
    \label{gradpsi}
\end{equation}

We return now to our two invariants $S_1$ and $S_2$, taking their gradients, one can rearrange them in a specific and convenient way as

\begin{equation*}
    \nabla S_1=\nabla \left(\frac{p_\perp}{\rho B}\right)=\frac{1}{\rho B}\nabla p_\perp - \frac{p_\perp}{B}\frac{\nabla \rho}{\rho^2}-\frac{p_\perp}{\rho}\frac{\nabla B}{B^2}
\end{equation*}

\begin{equation}
    \rho B \nabla S_1= \nabla p_\perp - p_\perp \frac{\nabla \rho}{\rho} -p_\perp \frac{\nabla B}{B}
    \label{s1_1}
\end{equation}

and

\begin{equation*}
    \nabla S_2= \nabla \left(\frac{p_\parallel B^2}{\rho^3}\right) = \frac{B^2}{\rho^3} \nabla p_\parallel +\frac{2p_\parallel B}{\rho^3}\nabla B - \frac{3p_\parallel B^2}{\rho^4} \nabla \rho
\end{equation*}

\begin{equation}
    \frac{1}{2} \frac{\rho^3}{B^2} \nabla S_2 = \frac{1}{2}\nabla p_\parallel + p_\parallel\frac{\nabla B}{B}-\frac{3}{2}p_\parallel \frac{\nabla \rho}{\rho}.
    \label{s2_2}
\end{equation}

Identifying the expressions \ref{s1_1} and \ref{s2_2} in \ref{gradpsi} finally leads to 

\begin{equation*}
    -\nabla \psi \cdot \left( \rho B \nabla S_1 + \frac{1}{2} \frac{\rho^3}{B^2}\nabla S_2\right)=  -\nabla \psi \cdot \left( \frac{p_\perp}{S_1} \nabla S_1 + \frac{p_\parallel}{2 S_2} \nabla S_2\right)=
\end{equation*}

\begin{equation*}
    =-|\nabla \psi|^2 \left( \frac{p_\perp}{S_1}S_1' +\frac{p_\parallel}{2 S_2} S_2'\right).
\end{equation*}

Thus, we can finally combine this with \ref{result6} to get

\begin{equation*}
    \frac{1}{\mu_0} \nabla \cdot \left( (1-\mu_0\sigma -M_p^2 ) \frac{\nabla \psi}{R^2}\right)+ \rho H'  + \frac{\chi' |\nabla \psi|^2 }{\rho R^2} \chi''  +\frac{F K'}{\mu_0 R^2}+ \frac{F F_v}{\rho R^2} \chi'' + F_v \Phi'' -\frac{p_\perp}{S_1}S_1' -\frac{p_\parallel}{2 S_2} S_2'=0
\end{equation*}

which can be recast into a more similar way to the expression \ref{gradshafranov2} by grouping the $\chi''$ terms and identifying $\vec{v}\cdot \vec{B}$ based on definitions \ref{magneticfield} and \ref{velocity1} and also remembering that $F=RB_\phi$ and $F_v=\rho R v_\phi$

\begin{equation}
    \boxed{\frac{1}{\mu_0} \nabla \cdot \left((1-\mu_0 \sigma -M_p^2)\frac{\nabla \psi}{R^2}\right)=-\frac{B_\phi }{\mu_0 R}K'(\psi) - \vec{v}\cdot \vec{B} \chi''(\psi)-\rho R v_\phi \Phi''(\psi) - \rho H'(\psi)+\frac{p_\perp}{S_1} S_1'(\psi) + \frac{p_\parallel}{2 S_2} S_2'(\psi)}.
    \label{gradshafranov3}
\end{equation}

This is the Grad-Shafranov equation with flows and anisotropy using the CGL closure. The differential operator is modified by the addition of $\mu_0 \sigma$ which, as before, can change the nature of the equation from elliptic to hyperbolic if $\mu_0\sigma+M_p^2>1$. On the right-hand side, all terms remain unchanged from the isotropic case \ref{gradshafranov2} except for the last two terms which change since the CGL closure was adopted. These two terms were not properly treated by Iacono \cite{Iacono} while Beskin \cite{Beskin} reached this same form but with a more complicated treatment of the other 4 terms related to the flows.

\begin{itemize}
    \item \textbf{Final summary}
\end{itemize}

Considering anisotropy, the GSB system becomes more complicated. For starters, there is now a total of 6 flux functions: $\chi(\psi), \Phi(\psi), K(\psi), H(\psi), S_1(\psi)$ and $S_2(\psi)$. The first two are identical to the isotropic case. However, $K$ is slightly modified and so are the Bernoulli and Grad-Shafranov equations.

\begin{equation*}
    \boxed{S_1(\psi)=\frac{p_\perp}{\rho B}} \; \; \; , \; \; \; \boxed{S_2(\psi)=\frac{p_\parallel B^2}{\rho^3}}
\end{equation*}

\begin{equation*}
    \boxed{K(\psi)=RB_\phi (1-\mu_0\sigma -M_p^2)-\mu_0R^2 \chi'(\psi) \Phi'(\psi)}
\end{equation*}

\begin{equation*}
    \boxed{ H(\psi)=\frac{\chi'^2(\psi)}{2\rho^2}B^2 -\frac{R^2 \Phi'^2(\psi)}{2} + \frac{1}{\rho}\left(\frac{3}{2}p_\parallel+p_\perp \right) }
\end{equation*}

Since these equations need to be implemented in FLIPEC, I followed the same procedure as Fernandez-Torija in \cite{Torija2} to write them in curvilinear coordinates. Here I present the GSB system in curvilinear coordinates for completeness:

\begin{equation}
    \text{Electric potential:    }\Phi '= \frac{B^3}{\rho} \chi ' - v^3
\end{equation}

\begin{equation}
    \text{Flux function K:    }K= -(1-\mu_0 \sigma)B_3 + \mu_0 \chi ' v_3
\end{equation}

\begin{equation}
    \text{Bernoulli:   } H=\frac{\chi'^2 }{2R^2\rho^2 }\textbf{B}\cdot \textbf{B} - \frac{R^2 \Phi'^2}{2}+\frac{1}{\rho} \left(\frac{3}{2}p_\parallel + p_\perp\right)
    \label{bernoulli_cgl}
\end{equation}

Grad-Shafranov: 

\begin{equation}
    \left(\frac{R^2}{\sqrt{\textrm{g}}}\right) \frac{\partial}{\partial u_i} \left( (1-\mu_0\sigma-M_p^2)  \frac{\sqrt{\textrm{g}}}{R^2} \textrm{g}^{ij} \frac{\partial \psi}{\partial u_j}\right) +\mu_0 \rho R^2 \left( H'-\rho B S_1'-\frac{\rho^3}{2B^2}S_2'-v_3 \Phi'' + \frac{\textbf{v}\cdot \textbf{B}}{\rho} \chi'' \right)-B_3 K'=0.
    \label{gradshafranovanisotropic}
\end{equation}

Once $\chi'(\psi)$, $\Phi'(\psi)$, $S_1(\psi)$, $S_2(\psi)$, $K(\psi)$ and $H(\psi)$ are prescribed, the first two equations are used to obtain $B_3$ and $v_3$, typically with the following substitution from relations \ref{F3} and \ref{F_v3}

\begin{equation}
    B_3=-\frac{K+\mu_0\chi' \Phi'}{1-\mu_0\sigma-\frac{\mu_0 \chi'^2}{\rho}} \; \; \; , \; \; \; v_3= -\frac{\chi' K /\rho + (1-\mu_0 \sigma)\Phi'}{1-\mu_0\sigma-\frac{\mu_0 \chi'^2}{\rho}}.
\end{equation}

Then Bernoulli's equation is used to find $\rho$, which is finally used to calculate $\psi$ with the Grad-Shafranov equation.

Finally, I would like to explicitly write the differential operator in the Grad-Shafranov equation, where the real difference with cylindrical coordinates lies:

\begin{equation*}
    \left(\frac{R^2}{\sqrt{\textrm{g}}}\right) \frac{\partial}{\partial u_i} \left( (1-\mu_0\sigma-M_p^2)  \frac{\sqrt{\textrm{g}}}{R^2} \textrm{g}^{ij} \frac{\partial \psi}{\partial u_j}\right) = 
\end{equation*}

\begin{equation*}
    =\left( \frac{R^2}{\sqrt{\textrm{g}}}\right) \frac{\partial}{\partial u_1} \left( (1-\mu_0\sigma-M_p^2) \frac{\sqrt{\textrm{g}}}{R^2} \left[\textrm{g}^{11}\frac{\partial \psi}{\partial u_1} + \textrm{g}^{12} \frac{\partial \psi}{\partial u_2}\right] \right) + \left( \frac{R^2}{\sqrt{\textrm{g}}}\right) \frac{\partial}{\partial u_2}\left( (1-\mu_0\sigma-M_p^2) \frac{\sqrt{\textrm{g}}}{R^2} \left[\textrm{g}^{21}\frac{\partial \psi}{\partial u_1} + \textrm{g}^{22} \frac{\partial \psi}{\partial u_2}\right] \right)
\end{equation*}

where $\sqrt{\textrm{g}}$, $\textrm{g}^{11}$, $\textrm{g}^{12}=\textrm{g}^{21}$ and $\textrm{g}^{22}$ need to be calculated and depend on the geometry.

\section{Implementation of anisotropy on FLIPEC}

In experimental situations, anisotropy is expected to arise during heating of the plasma \cite{Hole2}. NBI heating injects particles more or less parallel to the toroidal field, so it is expected to increase $p_\parallel$. This would imply $p_\parallel>p_\perp$ and thus $\sigma>0$. On the other hand, microwave heating like ECRH or ICRH resonates with the gyromotion of the particles, so it is expected to increase $p_\perp$. This other scenario would imply on the contrary $p_\parallel<p_\perp$ and thus $\sigma<0$.

In literature, high levels of anisotropy are reported from equilibrium reconstructions codes \cite{Hole2}. Hole reported levels of $p_\perp/p_\parallel=1.7$ using the TRANSP code for discharges NBI heated discharges in MAST \cite{Hole1}. On the other hand, Zwingmann reported $p_\perp/p_\parallel=2.5$ using the EFIT code for ICRH heated discharges in JET \cite{Zwingmann}.

From an experimental point of view, there is no real way of measuring this anisotropy, since pressure is always assumed isotropic by the diagnostic systems. For this reason, it is hard to compare reconstructed values with anything in order to judge their validity. For this reason, our approach will be different from the predominant in the literature: we will perform a parametric study of anisotropy. Instead of trying to reconstruct anisotropy profiles from an equilibrium using a model, we will change the amount of anisotropy as a parameter and study the effects it might have on the equilibrium.

As discussed in section 2.4, the prescription of another set of auxiliary functions is necessary to help the user handle the input to the program. The original idea was to use parallel and perpendicular pressure profiles as input but, as we said, there is regretfully no experimentally available data. Hence, anisotropy will be an additional input auxiliary function. Table \ref{table:4} shows the auxiliary functions which serve as input and their physical meaning.

\begin{table}[H]
\centering
\begin{tabular}{||c l ||} 
 \hline
 \footnotesize{Auxiliary functions} & \footnotesize{Physical meaning} \\ [0.5ex] 
 \hline\hline
 \footnotesize{$P(\psi)$} & \footnotesize{Isotropic pressure}  \\ 
 \footnotesize{$B_0(\psi)$} & \footnotesize{Toroidal component of the magnetic field} \\
 \footnotesize{$D(\psi)$} & \footnotesize{Density} \\
 \footnotesize{$M_{t}^{c_s}(\psi)$} & \footnotesize{Toroidal sonic Mach number} \\
 \footnotesize{$M_{p}^{c_s}(\psi)$} & \footnotesize{Poloidal sonic Mach number} \\ 
 \footnotesize{$\tilde{\sigma}(\psi)$} & \footnotesize{Normalized anisotropy} \\[1ex] 
 \hline
\end{tabular}
\caption{Physical meaning of the auxiliary functions}
\label{table:4}
\end{table}

The normalized anisotropy is simply given by $\tilde{\sigma}=\mu_0 \sigma$ and it is a dimensionless quantity suitable for numerical study. The isotropic pressure will be assumed to be the average between the parallel and perpendicular pressures. This way we give a prescription of the flux functions in terms of the auxiliary ones, similar to the original isotropic case. This prescription is presented in table \ref{table:5}. 

\begin{table}[H]
\centering
\begin{tabular}{||c l ||} 
 \hline
 \footnotesize{Flux function} & \footnotesize{Definition} \\ [0.5ex] 
 \hline\hline
 \footnotesize{$\chi'(\psi)$} & \footnotesize{$\sqrt{\gamma P(\psi) D(\psi)}\left(\frac{M_p^{c_s}(\psi)}{B_0(\psi)}\right)$}  \\ 
 \footnotesize{$\Phi'(\psi)$} & \footnotesize{$\sqrt{\gamma \frac{P(\psi)}{D(\psi)}}\left(\frac{M_t^{c_s}(\psi)-M_p^{c_s}(\psi)}{R_0}\right)$} \\
 \footnotesize{$K(\psi)$} & \footnotesize{$R_0 B_0(\psi)$} \\
 \footnotesize{$S_1(\psi)$} & \footnotesize{$\frac{1}{D(\psi) B_0(\psi)}\left(P(\psi)-\frac{\tilde{\sigma}(\psi)B_0^2(\psi)}{2\mu_0}\right)$} \\
 \footnotesize{$S_2(\psi)$} & \footnotesize{$\frac{B_0^2(\psi)}{D^3(\psi)}\left(P(\psi)+\frac{\tilde{\sigma}(\psi)B_0^2(\psi)}{2\mu_0}\right)$} \\
 \footnotesize{$H(\psi)$} & \footnotesize{$\gamma \frac{P(\psi)}{D(\psi)} \left( M_p^{c_s}(\psi)M_t^{c_s}(\psi)-\frac{(M_t^{c_s}(\psi))^2}{2}\right)+B_0(\psi)S_1(\psi)+\frac{3}{2}\frac{D^2(\psi)}{B_0^2(\psi)}S_2(\psi)$} \\[1ex] 
 \hline
\end{tabular}
\caption{Prescription of the flux functions}
\label{table:5}
\end{table}

The first three flux functions have the same prescription as in \ref{table:2}. Then, the prescription for $S_1$ and $S_2$ simply comes from their definitions \ref{s1} and \ref{s2}. Lastly, the only changes in Bernoulli's function are regarding the closure.

In order to carry out the parametric study systematically, the following functional forms are chosen for the anisotropy profiles

\begin{equation}
    \tilde{\sigma}(\psi)=\tilde{\sigma}_0 \left(1-\left(\frac{\psi}{\psi_b}\right)^{\alpha}\right)^{\beta} \; \; \;  \text{and} \; \; \; \tilde{\sigma}(\psi)= \Tilde{\sigma}_0 exp\left(- \frac{(\psi-\psi_0)^2}{2\Delta^2}\right)
    \label{anisotropyprofile}
\end{equation}

where, for the first profile, $\psi_b$ corresponds to the value of the stream function at the boundary, $\alpha$ and $\beta$ are simply parameters which let us adjust the shape of the profile and $\tilde{\sigma}_0$ corresponds to the maximum anisotropy which will always be located at the center. For the second profile, $\psi_0$ represents the position where the heating is focused and $\Delta$ represents the standard deviation or width of the heating profile. These profiles are depicted in figure \ref{fig:x2} and correspond to different types of heating. NBI and ICRH would use the first profile in \ref{anisotropyprofile} while ECRH is modelled with the second profile.

\begin{multicols}{2}

\begin{figure} [H]
    \centering
    \includegraphics[width=0.5\textwidth]{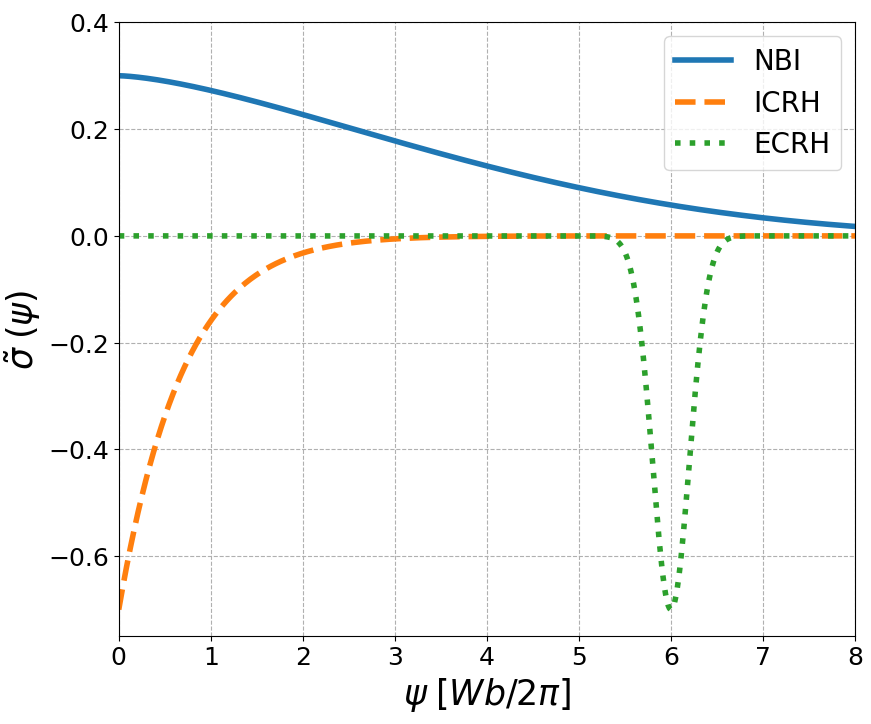}
    \caption{Example of normalized anisotropy profiles for testing}
    \label{fig:x2}
\end{figure}

\columnbreak

Notice that, since the normalized anisotropy appears inside the differential operator, and it should not change the properties of the differential equation, there is an upper limit of $\tilde{\sigma}<1$ imposed mathematically. Anisotropy will appear when the plasma is heated. We will distinguish two different scenarios. Firstly, the \textbf{paramagnetic} case is given when $\tilde{\sigma}_0>0$ or, in other words, the parallel pressure is greater than the perpendicular one ($p_\parallel>p_\perp$) \cite{poulipoulis}. This scenario corresponds to NBI heating, for example. Thanks to our discussion with V. Tribaldos, we know this type of heating is not the most efficient and has a wide cross-section, thus, we search for wide profiles with relatively low values of the quotient $p_\parallel/p_\perp$. Secondly,  the \textbf{diamagnetic} case is given when $\tilde{\sigma}_0<0$ or the perpendicular pressure is greater than the parallel one ($p_\perp>p_\parallel$) \cite{poulipoulis}. This scenario corresponds to ICRH heating. Again, thanks to our discussion with V. Tribaldos, we know this type of heating is more efficient and has a smaller cross-section, thus, we search for steeper profiles with relatively high values of the quotient $p_\perp/p_\parallel$.

\end{multicols}

In order to determine realistic values of $\tilde{\sigma}_0$, its expression can be expanded as

\begin{equation*}
    \tilde{\sigma}_0= \frac{\mu_0 p_{\parallel_0}}{B_0^2}-\frac{\mu_0 p_{\perp_0}}{B_0^2} = \frac{1}{2} (\beta_\parallel-\beta_\perp).
\end{equation*}

Here, all the $-0$ sub-indices represent the value of the quantities at the center of the plasma and $\beta$ represents the plasma $\beta$ for the parallel and perpendicular directions. In the paramagnetic case ($\sigma>0$) we approximate $\beta_\perp \approx \beta$, leading to

\begin{equation*}
    \tilde{\sigma}_0 \approx \frac{\beta}{2} \left(\frac{p_\parallel}{p_\perp}-1\right)
\end{equation*}

and in the diamagnetic case ($\sigma<0$), the same reasoning will lead to

\begin{equation*}
    \tilde{\sigma}_0 \approx \frac{\beta}{2} \left(1-\frac{p_\perp}{p_\parallel}\right).
\end{equation*}

So essentially, after choosing a realistic value of the plasma $\beta$, we can simply vary the value of the corresponding quotient in each scenario to study its influence on the MHD equilibrium. This way, we can use the values reported in the literature for easy comparison.

Lastly, as this is a first approach to introducing anisotropy effects on the code, \textbf{only cases with toroidal flow will be considered}. Mathematically, this corresponds to $\chi=0$. The first consequence, is that calculating the density from Bernoulli's function becomes trivial. If we recover definition \ref{bernoulli_cgl} and rewrite in terms of the invariants $S_1$ and $S_2$, we find:

\begin{equation}
    H=-\frac{R^2\Phi'^2}{2} + \frac{3}{2}\frac{\rho^2 S_2}{B^2}+S_1 B \; \; \; \xrightarrow{} \; \; \; \rho=\sqrt{\frac{2B^2}{3S_2(\psi)}\left(H(\psi)+\frac{R^2\Phi'^2(\psi)}{2}-S_1(\psi)B\right)}\;.
\end{equation}

This density value, along with the input flux functions, shall allow us to iteratively solve the Grad-Shafranov equation \ref{gradshafranovanisotropic}.

There was not enough time during this Master Thesis to finish the implementation of the anisotropic equations and start running simulations. Hence, this work will be continued in the future, but there are regretfully no results to be displayed here.

\end{footnotesize}
\cleardoublepage 
\chapter{Conclusion and future work}
\begin{footnotesize}

During this Master Thesis, I expanded the numerical code FLIPEC by preparing a module that calculates the initial solution and also including a new profile for the toroidal flow. I have used this free-plasma-boundary solver to study ideal MHD equilibria in the KSTAR tokamak with toroidal flow under different conditions. This has allowed me to shed light over some effects that toroidal flows have on the equilibrium, which had not been studied theoretically before due to the absence of a code like FLIPEC.

To begin, it has been observed that toroidal flow pushes the plasma radially outward and leads to a loss in both volume and plasma current. I was able to observe the Shafranov shift and how the pressure stops being a flux function under the presence of plasma flows, both important theoretical predictions. I have found that the loss in plasma current and volume caused by the toroidal flows depends linearly on the Mach number, and that $V$ and $I_p$ are linearly related. Moreover, it has been found that the regime where the centrifugal force plays a significant role in modifying the equilibrium starts at $M_t^{c_s}=0.2$ for KSTAR. Nevertheless, previous FLIPEC results showed instead that this regime starts closer to $M_t^{c_s}=0.4$ for the ITER baseline configuration \cite{Torija1}. Thus, the same study should be conducted with different tokamaks in order to see how the trends and regimes might or might not change depending on the machine characteristics. 

The X-point's position has also been studied. Using Ampere's law, we predicted and then observed that the vertical position depends linearly on $M_t^{c_s}$. On the other hand, I expanded a simple model for the toroidal force balance to include the centrifugal force. This model proved useful in predicting the radial displacement of the plasma and the X-point, which is proportional to the density $\rho$ and depends quadratically on the flow speed $M_t^{c_s}$ (as other authors have reported \cite{stephane}).

In parallel to this, the effect of controlling the value of the plasma current was explored. I found that current control helps preserve both the plasma volume and the vertical position of the X-point. However, it can lead to a larger radial displacement of the X-point for strong flows. 

Different toroidal rotation profiles were used with and without current control. It was found that the main effect of changing the profile is to decrease the effective density that contributes to the centrifugal force. In term, this leads to the same effects in all profiles, but with a reduced strength when decreasing the effective rotating density.

Lastly, the new rotation reversal profile has been studied on a more fundamental level. I observed that the 0-flow point leads to bunching and spacing of the pressure surfaces, which affects the radial force balance by changing the profile of the pressure gradient and the magnetic pressure. This is also related to an increase in the vertical field and a reduced centrifugal force, which in term reduce the displacement of the X-point and the plasma as a whole. 

Regarding pressure anisotropy, theoretical work has been carried out to find a curvilinear form for the anisotropic Grad-Shafranov equation retaining plasma flows by using the CGL or double adiabatic closure. The implementation of this equation on FLIPEC has been planned and started, but we were not able to finish it and produce preliminary results during the Master Thesis.

This Master Thesis, while taking into account experimental situations, is a purely theoretical work. Future work should focus on bridging the gap between theory and experiment. For that reason, real toroidal rotation profiles should be used for new simulations to then be compared with experimental results. Furthermore, it would be interesting to see how the results obtained during this project hold for different machines. Thus, the same study should be conducted for other tokamaks apart from KSTAR.

Using the rotation reversal profile, it became evident that the study of equilibria should be tied to the study of stability. For this reason, work should be done towards coupling FLIPEC with other codes capable of analyzing the stability of a given equilibrium, like COBRA.

The implementation of anisotropy needs to be finished and properly tested before carrying out any significant studies. Once this is done, I believe FLIPEC could be used to study the effect of pressure anisotropy on different heating scenarios and help to compare the results obtained by equilibrium reconstructions and experiments.

\end{footnotesize}
\cleardoublepage 

\cleardoublepage 
\markboth{Bibliography}{}

\begin{footnotesize}

\bibliographystyle{fusionep}
\bibliography{biblio}

\end{footnotesize}
\appendix

\chapter{Appendix}
\begin{footnotesize}
\section{Useful vector identities}

A number of useful vector identities used throughout the work are listed here.

\vspace{5pt}

Quadruple vector product:

\begin{equation}
    (\vec{A}\times \vec{B})\times(\vec{C} \times \vec{D})=(\vec{A}\cdot (\vec{B}\times \vec{D}))\cdot \vec{C} - (\vec{A} \cdot (\vec{B} \times \vec{C}))\cdot \vec{D}.
    \label{cuadruple}
\end{equation}

Circular shift of the triple product:

\begin{equation}
    \vec{A} \cdot (\vec{B}\times \vec{C})= \vec{C} \cdot (\vec{A} \times \vec{B}) = \vec{B} \cdot (\vec{C} \times \vec{A}).
    \label{circularshift}
\end{equation}

Directional derivative in cylindrical coordinates:

\begin{equation}
\begin{aligned}
    (\vec{A} \cdot \nabla) \vec{B}=\left(A_R \frac{\partial B_R}{\partial R} +\frac{A_\phi}{R} \frac{\partial B_R}{\partial \phi} +A_Z \frac{\partial B_R}{\partial Z} - \frac{A_\phi B_\phi}{R}\right)\vec{u}_R \\ + \left(A_R\frac{\partial B_\phi}{\partial R} +\frac{A_\phi}{R} \frac{\partial B_\phi}{\partial \phi} +A_Z \frac{\partial B_\phi}{\partial Z} +\frac{A_\phi B_R}{R} \right)\vec{u}_\phi\\ +\left( A_R \frac{\partial B_Z}{\partial R} + \frac{A_\phi}{R}\frac{\partial B_Z}{\partial \phi} + A_Z \frac{\partial B_Z}{\partial Z}\right) \vec{u}_Z.
    \label{directionalderivative}
\end{aligned}
\end{equation}

Directional derivative of the same vector:

\begin{equation}
    (\vec{A} \cdot \nabla) \vec{A} = \nabla \left(\frac{A^2}{2}\right)-\vec{A}\times (\nabla \times \vec{A}).
    \label{directionalderivative2}
\end{equation}

Curl of a vector product:

\begin{equation}
    \nabla \times (\vec{A} \times \vec{B})= \vec{A}(\nabla \cdot \vec{B}) -\vec{B}  (\nabla \cdot \vec{A}) + (\vec{B} \cdot \nabla) \vec{A} - (\vec{A}\cdot \nabla) \vec{B}.
    \label{curl}
\end{equation}

Triple vector products:

\begin{equation}
    \vec{A}\times (\vec{B} \times \vec{C})= (\vec{A}\cdot \vec{C}) \vec{B} -(\vec{A}\cdot \vec{B} ) \vec{C}
    \label{tripleproduct1}
\end{equation}

\begin{equation}
    (\vec{A}\times \vec{B}) \times \vec{C}= (\vec{A}\cdot \vec{C}) \vec{B} -(\vec{B}\cdot \vec{C} ) \vec{A}.
    \label{tripleproduct2}
\end{equation}

\section{KSTAR simulation data}

The following charts show the results of the different simulations from section 3.5 and 3.6.

\begin{center}
\begin{minipage}[t]{.45\textwidth}
\begin{table}[H]
\centering
\resizebox{0.97\columnwidth}{!}{%
\begin{tabular}{||c c c c c ||} 
 \hline
 &&&&\\
 Profile & $M_{t}^{c_s}$ & X-point $[m]$ & $I_p \;[A]$ & V $[m^3]$  \\ [0.5ex] 
 \hline\hline
 1 (gf) & 0 & $(1.4035,-0.8687)$ & 664328.31 & 11.81 \\ 
 1 (gf) & 0.1 & $(1.4049,-0.8663)$ & 662958.72 & 11.78 \\
 1 (gf) & 0.19 & $(1.4095,-0.8599)$ & 661945.69 & 11.73 \\
 1 (gf) & 0.32 & $(1.4168,-0.8472)$ & 646249.45 & 11.13 \\
 1 (gf) & 0.4 & $(1.4235,-0.8396)$ & 639080.52 & 10.91 \\
 1 (gf) & 0.5 & $(1.4403,-0.8296)$ & 628895.93 & 10.54 \\
 1 (gf) & 0.6 & $(1.4528,-0.8187)$ & 618302.47 & 10.13\\
 1 (gf) & 0.7 & $(1.4756,-0.8069)$ & 606299.43 & 9.56 \\
 1 (gf) & 0.75 & $(1.4900,-0.8027)$ &  600909.80 & 9.25 \\
  2 (qf) & 0.4 & $(1.4155,-0.8482)$ & 644503.90 & 11.08 \\
  2 (qf) & 0.7 & $(1.4467,-0.8158)$ & 613237.31 & 9.96 \\
  3 (gp) & 0.7 & $(1.4214,-0.8491)$ & 648177.98 & 11.32 \\[1ex] 
 \hline
\end{tabular}%
}
\caption{\footnotesize{Simulations without current control}}
\label{table:6}
\end{table}
\end{minipage}%
\begin{minipage}[t]{.49\textwidth}
\begin{table}[H]
\centering
\resizebox{0.98\columnwidth}{!}{%
\begin{tabular}{||c c c c c c||} 
 \hline
 &&&&&\\
 Profile & $M_{t}^{c_s}$ & X-point $[m]$ & $I_p\; [A]$ & V $[m^3]$ &  $C_{I_p}$ \\ [0.5ex] 
 \hline\hline
 1 (gf) & 0 & $(1.4035,-0.8687)$ & 664328.50 & 11.81 & - \\ 
 1 (gf) & 0.1 & $(1.4049,-0.8663)$ & 662958.72 & 11.78 & -\\
 1 (gf) &0.19 & $(1.4095,-0.8599)$ & 661945.69 & 11.73 & -\\
 1 (gf) & 0.32 & $(1.4101,-0.8681)$ & 662500.23 & 11.63 & 1\\
 1 (gf) & 0.4 & $(1.4220,-0.8623)$ & 660100.42 & 11.54 & 1.2\\
 1 (gf) & 0.5 & $(1.4366,-0.8611)$ & 660353.71 & 11.52 & 1.5 \\
 1 (gf) & 0.6 & $(1.4579,-0.8597)$ & 660570.48 & 11.40 & 1.5\\
 1 (gf) & 0.7 & $(1.4939,-0.8572)$ & 659300.57 & 11.13 & 1.5\\
 1 (gf) & 0.75 & $(1.5193,-0.8534)$ &  657880.00 & 10.86 & 2\\
 2 (qf) & 0.4 & $(1.4103,-0.8651)$ & 658627.00 & 11.48 & 0.8\\
 2 (qf) & 0.7 & $(1.4466,-0.8599)$ & 659016.69 & 11.29 & 1.2\\
  3 (gp) & 0.7 & $(1.4178,-0.8667)$ & 662257.55 & 11.76 & 1\\[1ex]
 \hline
\end{tabular}%
}
\caption{\footnotesize{Simulations with current control}}
\label{table:7}
\end{table}
\end{minipage}

\end{center}

\begin{table}[H]
\centering
\resizebox{0.6\columnwidth}{!}{%
\begin{tabular}{||c c c c c c||} 
 \hline
 &&&&&\\
 $M_{t}^{c_s}$ & $c$ & Transition region $[m]$ & X-point $[m]$ & $I_p \;[A]$ & V $[m^3]$  \\ [0.5ex] 
 \hline\hline
 0.6 & 100 & 0.0567 & $(1.4503,-0.8198)$ & 619741.31 & 10.17 \\
 0.6 & 80 & 0.0638 & $(1.4495,-0.8199)$ & 619810.28 & 10.18 \\
 0.6 & 60 & 0.0921 & $(1.4482,-0.8199)$ & 619627.51 & 10.26 \\
 0.6 & 40 & 0.1417 & $(1.4446,-0.8233)$ & 621053.58 & 10.30 \\
 0.6 & 30 & 0.1843 & $(1.4407,-0.8236)$ & 622128.55 & 10.34 \\
 0.6 & 20 & 0.3047 & $(1.4305,-0.8262)$ & 625208.02 & 10.47 \\[1ex] 
 \hline
\end{tabular}%
}
\caption{\footnotesize{Simulations with the rotation reversal profile ($\psi_0=0.075$).}}
\label{table:8}
\end{table}

\begin{table}[H]
\centering
\resizebox{0.45\columnwidth}{!}{%
\begin{tabular}{||c c c c c ||} 
 \hline
 &&&&\\
 $M_{t}^{c_s}$ & $\psi_0$ & X-point $[m]$ & $I_p\; [A]$ & V $[m^3]$   \\ [0.5ex] 
 \hline\hline
 0.6 & 0.05 & $(1.4456,-0.8227)$ & 621503.13 & 10.26 \\
 0.6 & 0.06 & $(1.4491,-0.8235)$ & 621147.57 & 10.27 \\
 0.6 & 0.075 & $(1.4446,-0.8233)$ & 621053.58 & 10.30 \\
 0.6 & 0.09 & $(1.4431,-0.8238)$ & 621484.77 & 10.34 \\
 0.6 & 0.1 & $(1.4435,-0.8240)$ & 621598.01 & 10.37 \\
 0.6 & 0.12 & $(1.4421,-0.8244)$ & 620918.46 & 10.44 \\[1ex] 
 \hline
\end{tabular}%
}
\caption{\footnotesize{Simulations with the rotation reversal profile ($c=40$).}}
\label{table:9}
\end{table}

\end{footnotesize}

\cleardoublepage 
\let\Oldparindent\parindent
\setlength{\parindent}{0pt}
\addtolength{\parskip}{\baselineskip}
\pagestyle{empty}
\vspace*{2\baselineskip}
{\bf\Huge Acknowledgements}

First and foremost, I would like to thank my supervisor, Dr. Luis Raúl Sánchez, in the development of this work. I specially appreciate the trust he put in me as a scientist capable of carrying out a Master Thesis remotely, and how he let me make my own creative decisions as to where the work should be directed towards. He always showed a brilliant predisposition to teach me whenever I got stuck and was always helpful in providing relevant advice and finding useful literature. He has taught me a lot of what it means to be a diligent physicist. Lastly, his support in helping me find a PhD position has been priceless.

Special thanks go to the team in Carlos III as well. To Gonzalo Fernández-Torija for developing the code FLIPEC and having the patience to show me how to use it. To Jose Miguel Reynolds for showing me how to code in Fortran and teaching me many valuable things about computer science. To Víctor Tribaldos for our long and engaging conversations about heating systems in tokamaks and pressure anisotropy profiles.

My French supervisor Stephane Heuraux also deserves mention. He was kind enough to take an interest in my work, look out for consistency and make valuable and useful suggestions and contributions. I would also like to thank Remy Guirlet for taking some time to discuss pressure anisotropy with me during our stay in CEA Cadarache. 

I also want to thank my FUSION-EP friends, for being part of the journey and sharing the experience. To Víctor and Nacho for hearing me explain my results over and over and their endless support, company and friendship during the second year of the Master.

I cannot forget about everyone who was there before FUSION-EP. My great friends back in Madrid Jorge, Pablo, Noel and Qiheng, who always support my adventures as a physicist and push me to not give up and keep running forward. To Javi, for being the best boss one could ever hope for and being my mentor and cornerman for all these years. To Carlos for being my first supervisor who believed in me and let me contribute to my first scientific work with him.

I would have never made it if it was not for my family. The most important people in my life. I owe my education and my whole self to them. I hope to have made them very proud with this work so they can see all their efforts were not wasted on me.

Lastly, I would like to thank all the people I met and shared these past two years with, in both Ghent and Nancy. Particularly, the most special person I met during the Master, Marta, deserves a special mention for her caring support and patience.

\raggedbottom
\vspace{100pt}

\cleardoublepage 
\vspace*{2\baselineskip}
{\bf\Huge Declaration in lieu of oath}

I am aware that plagiarism is not consistent with academic and
research ethics. I declare in lieu of oath that all the work presented
in this report, which is not cited in the text or by references, is my
own work.

\vspace{2cm}

\newlength{\studentnamesize}
\settowidth{\studentnamesize}{\getstudentname}
\addtolength{\studentnamesize}{10mm}
Madrid, Spain, June 8$^{th}$ 2024. \hfill \parbox[t]{\studentnamesize}{\raggedleft \hrulefill \\
\getstudentname \hspace*{5mm}}

\vspace*{5cm}
{\bf\Huge Copyright Agreement}

I hereby grant the FUSION-EP consortium the non-exclusive right to publish this work.

I declare that this work is free of copyright claims of third parties.

\vspace{2cm}

Madrid, Spain, June 8$^{th}$ 2024.\hfill \parbox[t]{\studentnamesize}{\raggedleft \hrulefill \\
\getstudentname \hspace*{5mm}}

\setlength{\parindent}{\Oldparindent}

\end{document}